\documentclass[acmsmall]{acmart}
\AtBeginDocument{%
  }

\setcopyright{none}
\renewcommand\footnotetextcopyrightpermission[1]{}

\usepackage{hyperref}
\usepackage{url}
\usepackage[utf8]{inputenc} 
\usepackage[T1]{fontenc}    
\usepackage{hyperref}       
\usepackage{url}            
\usepackage{booktabs}       
\usepackage{amsfonts}       
\usepackage{nicefrac}       
\usepackage{microtype}      
\usepackage{xcolor}         
\usepackage{amsmath}
\usepackage{amsthm}
\usepackage{thmtools}
\usepackage{algorithm}
\usepackage{algpseudocode}
\usepackage{comment}
\usepackage{todonotes}
\usepackage{enumitem}
\usepackage{csquotes}
\usepackage{graphicx}
\usepackage{subcaption}
\usepackage[capitalise]{cleveref}

\usepackage{stmaryrd}
\usetikzlibrary{arrows.meta,decorations.markings}

\newcommand{\im}{\operatorname{Im}}
\newcommand{\RMSE}{\operatorname{RMSE}}
\newcommand{\sens}{\operatorname{sens}}
\newcommand{\RMaxSE}{\operatorname{RMaxSE}}
\providecommand{\N}{\mathbb{N}}
\providecommand{\R}{\mathbb{R}}
\providecommand{\norm}[1]{\lVert #1\rVert}
\providecommand{\ind}{\mathbf{1}}
\providecommand{\diag}{\operatorname{diag}}
\newcommand{\Mcount}{M_{\mathrm{count}}}
\newcommand{\MaxSE}{\mathrm{MaxSE}}
\newcommand{\dbl}{\mathfrak{D}}
\newcommand{\Minf}{\mathcal{M}_\infty}
\newcommand{\Mkb}{\mathcal{M}_{k,b}}
\colorlet{ctrcolor}{blue!70!black}
\colorlet{aggcolor}{orange!85!black}

\usepackage{tikz}               
\usetikzlibrary{calc,arrows.meta,decorations.pathreplacing}
\usetikzlibrary{shapes,positioning,fit}
\usepackage{pgfplots}
\pgfplotsset{compat=1.18}

\newtheorem{theorem}{Theorem}
\newtheorem{lemma}[theorem]{Lemma}
\newtheorem{corollary}[theorem]{Corollary}
\newtheorem{proposition}[theorem]{Proposition}
\newtheorem{definition}{Definition}

\makeatletter

\def\theHALG@line{alg.\thealgorithm.\arabic{ALG@line}}
\makeatother

\definecolor{joelcolor}{rgb}{0.0,0.13,0.55}

\begin{document}

\title{Continual Counting on Unbounded Streams with User-Level Differential Privacy}

\author{Joel Daniel Andersson}
\email{joel.andersson@ist.ac.at}
\affiliation{%
  \institution{Institute of Science and Technology Austria}
  \country{Austria}
}

\author{Pavel Arkhipov}
\email{pavel.arkhipov@ist.ac.at}
\affiliation{%
  \institution{Institute of Science and Technology Austria}
  \country{Austria}
}

\author{Ben Jacobsen}
\email{bjacobsen3@wisc.edu}
\affiliation{%
  \institution{University of Wisconsin--Madison}
  \country{USA}
}

\author{Nikita Kalinin}
\email{nikita.kalinin@ist.ac.at}
\affiliation{%
  \institution{Institute of Science and Technology Austria}
  \country{Austria}
}

\author{Lena Wurzinger}
\email{lena.wurzinger@ist.ac.at}
\affiliation{%
  \institution{Institute of Science and Technology Austria}
  \country{Austria}
}

\renewcommand{\shortauthors}{Andersson et al.}

\begin{abstract}
Private continual counting is a fundamental problem in differential privacy, where the goal is to release accurate running counts of a stream of sensitive bits while preserving privacy. We study this problem on unbounded streams under user-level differential privacy. In this setting, the stream length is not known in advance, and each user may contribute multiple bits over time, with privacy protecting all their contributions jointly. We adapt the infinite lower-triangular Toeplitz factorizations of Jacobsen and Fawaz (NeurIPS 2025) to the multiple-participation setting and derive bounds on their error. We further represent the doubling trick of Chan et al. (2011) as an infinite matrix factorization and show that a carefully tuned variant achieves asymptotically optimal error among matrix factorization mechanisms under multiple participation. Finally, we prove lower bounds for both general matrix factorization mechanisms and lower-triangular Toeplitz factorizations. In particular, we show that getting the optimal leading constant on unbounded streams under multiple participation comes at an unavoidable cost in accuracy at short horizons, compared to factorizations designed specifically for those horizons.
\end{abstract}




\maketitle
\fancyfoot[RO,LE]{}

\makeatletter
\let\originalfirstpagestyle\ps@firstpagestyle
\def\ps@firstpagestyle{%
  \originalfirstpagestyle
  \fancyfoot[RO,LE]{}%
}
\makeatother

\section{Introduction}

Many problems in data analytics require continually estimating aggregate statistics over a stream of data.
However, when streams contain sensitive information, this can lead to significant privacy violations: the difference between two consecutive releases can implicitly single out the contribution of data from a single individual.
This issue motivates the study of streaming algorithms that satisfy \emph{differential privacy}~\citep{dwork2006calibrating}, a rigorous definition of data privacy that limits how much information an algorithm can leak about its input data.
Specifically, such algorithms must protect privacy under \emph{continual observation}~\citep{dwork2010differential}, when an adversary observes the entire sequence of released outputs.

One of the most fundamental problems in this setting is \emph{continual counting}, the problem of releasing accurate running sums of a stream of sensitive data while preserving privacy. 
Continual counting serves as a key building block for more complex problems in privacy-preserving data analysis, such as continual histograms~\cite{upadhyay2019sublinear,epasto2023differentially,cardoso2022differentially,henzinger2023differentially}, graph problems including triangle counting~\cite{fichtenberger2021differentially,raskhodnikova2024fully}, connectivity~\cite{raskhodnikova2024fully}, and minimum cut~\cite{fichtenberger2021differentially}, as well as distinct element counting~\cite{jain2023counting,andersson2026improved}.

Classic approaches to continual counting, such as the binary tree mechanism of~\citet{dwork2010differential} and~\citet{chan2011private}, are based on two simplifying assumptions. First, they assume that their input is \emph{bounded}: although new data points arrive one-at-a-time, they assume that the total input size is known in advance. Second, their privacy guarantees hold at the \emph{event level}, meaning that individual data points are protected, but users who contribute multiple data points might not be.

Subsequent works have studied relaxations of each assumption separately.
The doubling trick of~\citet{chan2011private} (which they call the hybrid mechanism) and the infinite Toeplitz factorizations
of~\citet{jacobsen2026private} guarantee privacy even when the input
stream is unbounded, but only at the event level.
Conversely, the factorization-based methods of ~\citet{choquette2022multi, choquette2023amplified} and \citet{kalinin2025back,kalinin2026matrix} provide user-level privacy guarantees, meaning that privacy protections extend to all data points contributed by a single user.
A key technical insight from these works is that it is often possible to exploit structure in participation patterns (i.e.\ the time steps at which each individual contributes their data points) to achieve improved performance.
However, all of these approaches require bounded input sizes.

Our work is motivated by the observation that in practice, both assumptions can be violated simultaneously: 
for example, an online platform may wish to maintain running counts of clicks or purchases indefinitely, and a federated learning system may continue training as new users join or existing users generate new data.
The only prior work to study this combined setting is ~\citet{dong2023continual}. However, the algorithms in that paper permit almost completely unrestricted participation patterns, which leads to excessive error in contexts like private machine learning where additional structure is available.
We therefore undertake the first systematic study of continual counting of unbounded streams under user-level differential privacy with the more standard constraint of \emph{b-min-separated participation}~\citep{choquette2023amplified}, where each user may participate at most $k$ times with consecutive participations separated by at least $b$ time steps.

\subsection{Problem Statement}\label{sec:problem-statement}

We begin by recalling the definition of approximate
differential privacy. A randomized mechanism $\mathcal{M}$ is
$(\varepsilon,\delta)$-differentially private if, for every pair
of datasets $D,D'$ that differ on one person's data and every measurable set of
outputs $S$,
\begin{equation*}
\Pr[\mathcal{M}(D)\in S]
\le
e^\varepsilon \Pr[\mathcal{M}(D')\in S] + \delta.
\end{equation*}

In continual counting, a mechanism observes an unbounded stream
of bits $x=(x_1,x_2,\ldots)\in\{0,1\}^{\mathbb{N}}$
and releases an estimate of the running sum after each update.
We represent this task by the infinite \emph{prefix-sum matrix}
$M_{\mathrm{count}}$, defined as
\begin{equation}\label{eq:prefix-sum-matrix}
M_{\mathrm{count}} =
\begin{pmatrix}
1 & 0 & 0 & \cdots \\
1 & 1 & 0 & \cdots \\
1 & 1 & 1 & \ddots \\
\vdots & \vdots & \vdots & \ddots
\end{pmatrix},
\hspace{1.5cm}
(M_{\mathrm{count}})_{ij} =
\begin{cases}
1, & j \le i,\\
0, & j > i.
\end{cases}
\end{equation}
Thus, $M_{\mathrm{count}}x$ gives the sequence of prefix sums
of the stream.
We remark that the assumption that each $x_i \in \{0, 1\}$ is primarily for ease of presentation; our results are easy to generalize to $x$ drawn from any bounded subset of $\mathbb{R}^d$.

We study user-level differential privacy with multiple
participation, where each user may contribute at several
positions in the stream and privacy must be guaranteed for all their
contributions jointly. Following Choquette-Choo
et al.~\cite{choquette2023amplified}, we consider
\emph{$b$-min-separated participation}, where each user may
participate at most $k$ times, with consecutive participations
separated by at least $b$ time steps. Spacing out contributions from the same user allows them to be mixed with contributions from other users, which can lead to smaller error.
Two streams $x$ and $x'$ are neighboring if they differ
only in the contributions of a single user, while keeping
the participation pattern fixed. We require differential
privacy for every participation pattern satisfying these
constraints and for the sequence of outputs up to any
finite time step.

Since the stream is unbounded, we evaluate the error over
the first $n$ releases, for any $n\geq 1$. For a continual
counting mechanism $\mathcal{M}$, we define its
\emph{root mean squared error (RMSE)} as
\begin{equation}
    \mathrm{RMSE}_n(\mathcal{M},x)
    := \left(
        \frac{1}{n}\,
        \mathbb{E}\left[
            \|(\mathcal{M}(x)-M_{\mathrm{count}}x)_{:n}\|_2^2
        \right]
    \right)^{1/2},
\end{equation}
where the subscript \enquote{$:\!n$} denotes the first $n$ coordinates
and the expectation is over the randomness of the mechanism.

The best known error bounds for private continual counting
on bounded streams are achieved by matrix factorization
mechanisms, originally introduced by Li et al.~\cite{li2015matrix}.
We consider infinite factorizations $M_{\mathrm{count}}=LR$, where $R$ is called the \emph{strategy
matrix} and $L$ is called the \emph{reconstruction matrix}. We define
the sensitivity under multiple participation as
\begin{equation*}
    \mathrm{sens}_{k,b}(R)
    := \sup_{x\sim x'}\|Rx-Rx'\|_2.
\end{equation*}
The mechanism computes the strategy queries $Rx$, adds
independent Gaussian noise with variance
$\sigma^2\mathrm{sens}_{k,b}(R)^2$, and reconstructs
the prefix sums using $L$, where $\sigma>0$ is a noise
multiplier determined by the privacy parameters.
Since $\sigma$ is common to all factorizations for a fixed
privacy guarantee, we set $\sigma=1$ when comparing
factorizations. The resulting normalized RMSE is
\begin{equation}
\label{eq:rmse}
    \mathrm{RMSE}_n(L,R)
    = \frac{1}{\sqrt{n}}\|L_{:n}\|_F
      \cdot \mathrm{sens}_{k,b}(R),
\end{equation}
where $L_{:n}$ denotes the first $n$ rows of $L$.

Our goal is to find infinite matrix factorizations with
finite sensitivity and small RMSE at every time step.
We study both lower-triangular Toeplitz factorizations and
factorizations arising from the doubling trick, and prove
lower bounds for factorization mechanisms on
unbounded streams.

\subsection{Contributions}

We analyze the infinite lower-triangular Toeplitz factorizations
of Jacobsen and Fawaz~\cite{jacobsen2026private} under
$b$-min-separated participation and derive asymptotic expressions
for their sensitivity and RMSE in terms of the participation
parameters $k$ and $b$ and the finite time $n$
(see \cref{theorem_rmse}).
An important part of our analysis is to identify conditions
under which the strategy coefficients are non-negative and
non-increasing, allowing us to characterize the sensitivity
under multiple participation.
For fixed participation parameters, these factorizations
achieve RMSE that grows polylogarithmically with time.
In contrast, we show that the Banded Inverse Square Root (BISR)
factorization of Kalinin et al.~\cite{kalinin2025back}, which achieves
asymptotically optimal error in the bounded multiple-participation
setting, incurs RMSE that grows polynomially with time
on unbounded streams for any fixed bandwidth and
participation parameters
(\cref{thm:banded_inverse_square_root_comparison}).

Our second contribution is to design an improved version of the doubling trick of
~\citet{chan2011private} which is adapted to the multiple-participation
setting.
The original doubling trick has two main problems.
The first is that it achieves suboptimal asymptotic error, even under single participation.
We solve this by carefully adjusting the allocation of the privacy budget across time, allowing us to match the exact leading constant of the optimal bounded mechanism.
Secondly, adapting the doubling trick to multiple participation through generic methods yields $\Theta(k \ln n)$ error at small horizons with $n < kb$, whereas optimal bounded factorizations achieve error $\Theta(\sqrt{\tfrac{n}{b}} \ln n + \tfrac{n}{b})$.
We propose a new `calibrated' doubling trick that achieves $\Theta(\sqrt{k}\ln n + \sqrt{\tfrac{kn}{b}})$ error at short horizons instead, and prove lower bounds showing that this is optimal: $\Omega(\sqrt{k}\ln n + \sqrt{\tfrac{kn}{b}})$ error is necessary for any unbounded mechanism which achieves the optimal leading constant (\cref{thm:general-lower-bound,thm:dt-short}).
Finally, we prove lower bounds on the RMSE of both general
infinite matrix factorizations and infinite lower-triangular
Toeplitz factorizations. Our lower bounds show that the
tuned doubling trick is asymptotically optimal among matrix
factorization mechanisms, whereas no infinite lower-triangular
Toeplitz factorization can achieve $O(\ln n)$ RMSE (\cref{lem:single_participation_lower_bound}), resolving an open problem for single participation posed by Jacobsen and
Fawaz~\cite{jacobsen2026private}.

\section{Related Work}

The doubling trick for private continual counting was introduced by Chan et al.~\cite{chan2011private}, who called it the \emph{hybrid mechanism}, as a technique for extending continual counting mechanisms from bounded to unbounded streams. Their construction partitions the stream into intervals of exponentially increasing lengths and runs a bounded mechanism on each interval. At each time step, the estimate is obtained by combining the estimate from the current interval with the noisy sums of all completed intervals. The privacy budget is divided equally between the bounded mechanisms and the release of the interval sums. We represent this construction as an infinite matrix factorization, revisit the allocation of the privacy budget, and adapt it to multiple participation.

An alternative approach to continual counting on unbounded streams was introduced by Jacobsen and Fawaz~\cite{jacobsen2026private}, who construct infinite lower-triangular Toeplitz factorizations under single participation. Their construction achieves near-optimal asymptotic error, but they left open whether such factorizations can achieve the optimal logarithmic error rate. We give a negative answer to this question and extend the analysis of their factorizations to multiple participation.

Dong et al.~\cite{dong2023continual} studied continual observation on unbounded streams under pure user-level differential privacy for several problems, including counting. Their counting mechanism dynamically adjusts a threshold on the number of contributions counted per user and provides error guarantees that depend on the maximum number of contributions made by any user up to the current time step. 
Because they privately estimate the participation pattern, their mechanism's RMSE is suboptimal by a $\mathrm{polylog}(k)$ factor when $k$ is known. Moreover, their construction is based on the binary tree mechanism~\citep{dwork2010differential}, which does not achieve the optimal asymptotic rate,
even when adapted to use Gaussian noise. In contrast, we develop matrix factorization mechanisms under structured multiple participation that achieve asymptotically optimal error, including the leading constant.  

Matrix factorization mechanisms under multiple participation have previously been studied for bounded streams in the context of differentially private machine learning~\cite{choquette2022multi,choquette2023amplified,mckenna2024scaling,kalinin2024,kalinin2025back,kalinin2026beyond} and continual mean estimation~\cite{kalinin2026matrix}. Kalinin and Lampert~\cite{kalinin2024} derived an explicit expression for the sensitivity of lower-triangular Toeplitz matrices with non-negative and non-increasing coefficients, which we use in our analysis of infinite Toeplitz factorizations. Kalinin et al.~\cite{kalinin2025back} introduced the Banded Inverse Square Root (BISR) factorization and proved its asymptotic optimality in the multi-epoch (multiple-participation) setting. We show that, for fixed participation parameters and bandwidth, the RMSE error of BISR on unbounded streams grows polynomially rather than polylogarithmically with time. Nevertheless, we use BISR as a building block in our doubling construction to improve the error at finite horizons.

In independent concurrent work, Park~\cite{park2026timeinvariance} studies continual counting on unbounded streams under single participation. Park independently shows that infinite lower-triangular Toeplitz factorizations cannot achieve logarithmic error and that a carefully tuned doubling trick can attain the optimal leading constant. Park further characterizes the error rates achievable by Toeplitz factorizations and studies the error of estimating interval sums from the released running counts. In contrast, our work focuses on user-level differential privacy under multiple participation. We analyze how the number and temporal separation of user participations affect the error of infinite matrix factorizations and adapt the doubling trick to this setting.

\section{Preliminaries}

We recall the matrix factorization mechanism for private continual counting and the  
construction of infinite lower-triangular Toeplitz factorizations by Jacobsen and Fawaz~\cite{jacobsen2026private} using generating functions.

\subsection{Matrix Factorization Mechanism}\label{sec:preliminaries-mf}

The matrix factorization mechanism~\cite{li2015matrix} is a general framework for answering linear queries under differential privacy. Recall the prefix-sum matrix $M_{\mathrm{count}}$ defined in \cref{eq:prefix-sum-matrix}. For a stream of length $n$, we consider a factorization $[M_{\mathrm{count}}]_n=LR$ of its leading $n\times n$ submatrix, where $L\in\mathbb{R}^{n\times m}$ and $R\in\mathbb{R}^{m\times n}$ for some $m\geq n$.
The matrix $R$ is called the \emph{strategy matrix}, and $L$ the \emph{reconstruction matrix}. The mechanism first computes the strategy queries $Rx$, adds independent Gaussian noise, and then reconstructs the prefix sums using $L$. More precisely, it releases
\begin{equation*}
    \widehat{s}=L(Rx+z)=[M_{\mathrm{count}}]_n x+Lz,
    \qquad
    z\sim\mathcal{N}(0,\mathrm{sens}^2_{k,b}(R)\cdot \sigma^2 I_m),
\end{equation*}
where $\mathrm{sens}_{k,b}(R)$ is the sensitivity
under multiple participation and $\sigma>0$ is a noise
multiplier determined by the desired privacy guarantee.
Although the noise added to the strategy queries is
independent, the reconstructed noise $Lz$ is generally
correlated across releases.
Throughout, we will only consider matrices that are \emph{causal}, meaning that for all $t \geq 1$, the output $(L(Rx+z))_t$ can be computed using only the first $t$ inputs.

If the sensitivity $\mathrm{sens}_{k,b}(R)$ is finite,
calibrating the Gaussian noise to this sensitivity ensures
user-level differential privacy for every finite transcript,
independently of the stream length. 
In particular, for an infinite lower-triangular strategy
matrix $R$, we have
\begin{equation*}
    \mathrm{sens}_{k,b}(R)
    =\sup_{n\geq 1}\mathrm{sens}_{k,b}([R]_n),
\end{equation*}
where $[R]_n$ denotes the leading $n\times n$ submatrix of $R$.

Recall from \cref{eq:rmse} that, setting $\sigma=1$, the RMSE of a matrix factorization mechanism over the first $n$ releases is given by
\begin{equation*}
    \mathrm{RMSE}_n(L,R)
    =\frac{1}{\sqrt{n}}\|L_{:n}\|_F
    \cdot\mathrm{sens}_{k,b}(R).
\end{equation*}

To evaluate this expression, we need an efficient way to compute
the sensitivity of $R$.
Under single participation, the sensitivity of $R$ is simply the supremum of the $\ell_2$-norms of its columns. In contrast, computing sensitivity under multiple participation is NP-hard for general strategy matrices, even for scalar contributions~\cite{choquette2022multi}. However, for lower-triangular Toeplitz matrices with non-negative and non-increasing diagonal coefficients, Kalinin and Lampert~\cite{kalinin2024} derived an explicit expression for the sensitivity under $b$-min-separated participation, which we recall below.

\begin{theorem}[Sensitivity of lower-triangular Toeplitz
matrices under $b$-min-separation~\cite{kalinin2024}]
\label{thm:b-sensitivity}
Let $[R]_{n}\in\mathbb{R}^{n\times n}$ be a lower-triangular
Toeplitz matrix with non-negative, non-increasing
diagonal coefficients
$r_0\ge r_1\ge\cdots\ge r_{n-1}\ge 0$.
Then its sensitivity under $b$-min-separated participation
with at most $k$ participations per user is
\begin{align}
\mathrm{sens}_{k,b}([R]_{n})
=
\sqrt{
\sum_{i=0}^{n-1}
\left[
\sum_{j=0}^{\min(k-1,\lfloor i/b\rfloor)}
r_{i-jb}
\right]^2
}.
\label{eq:sens_toeplitz}
\end{align}
\end{theorem}

A key step in our analysis of the infinite Toeplitz factorizations of Jacobsen and Fawaz~\cite{jacobsen2026private} is therefore to identify when the strategy coefficients satisfy the conditions of this theorem, allowing us to derive error bounds under multiple participation.

\subsection{Infinite Toeplitz Factorizations}

An infinite lower-triangular Toeplitz matrix with diagonal coefficients $a_0,a_1,\ldots$ can be represented by its generating function $\sum_{j=0}^{\infty}a_jz^j$. A useful property of lower-triangular Toeplitz matrices is that their matrix product corresponds to the product of their generating functions. Since the prefix-sum matrix $M_{\mathrm{count}}$ has generating function $\sum_{j=0}^\infty z^j =1/(1-z)$, we can construct a factorization $M_{\mathrm{count}}=LR$ by choosing a generating function $f(z)$ for $R$ and setting the generating function of $L$ to $1/((1-z)f(z))$, provided that $f(0)\neq 0$.

A natural choice is the square root factorization, in which
both $L$ and $R$ have generating function $1/\sqrt{1-z}$.
For bounded streams, this factorization  is asymptotically optimal under single participation, down to the leading
constant~\cite{fichtenberger2022constant,henzinger2023almost}.
However, its infinite extension has infinite sensitivity.
Indeed, the Taylor coefficients of $1/\sqrt{1-z}$ satisfy $r_j=\frac{1}{4^j}\binom{2j}{j}
    \sim\frac{1}{\sqrt{\pi j}}$,
and hence $\sum_{j=0}^{\infty}r_j^2=\infty$. 

To obtain finite sensitivity while keeping the error small,
Jacobsen and Fawaz~\cite{jacobsen2026private} modify the
generating function of the square root factorization by
introducing logarithmic factors. Following their construction,
we consider the generating function
\begin{equation}
    f(z)
    =\frac{1}{\sqrt{1-z}}
    \left(\frac{1}{z}\ln\frac{1}{1-z}\right)^\gamma
    \left(\frac{2}{z}\ln\left(\frac{1}{z}\ln\frac{1}{1-z}\right)\right)^\delta,
    \label{eq_iterated_log_function}
\end{equation}
where $\gamma\leq-1/2$ and $\delta\in\mathbb{R}$. The function is defined at zero by continuity, with $f(0)=1$. Let $a_0,a_1,\ldots$ denote its Taylor coefficients.
We define $R$ as the infinite lower-triangular Toeplitz matrix with diagonal coefficients $a_j$, and $L$ as the infinite lower-triangular Toeplitz matrix generated by the Taylor coefficients of $1/((1-z)f(z))$. By construction, we have $LR=M_{\mathrm{count}}$. Moreover, since both matrices are lower triangular, for every $n\in\mathbb{N}$,
    $[L]_n[R]_n=[M_{\mathrm{count}}]_n$.

Unlike the square root factorization, this construction
has finite sensitivity for suitable choices of $\gamma$
and $\delta$. These parameters control the trade-off
between the sensitivity of the strategy matrix and the
growth of the error over time. In the following section,
we characterize the parameter choices that yield finite
sensitivity and derive the corresponding RMSE bounds
under multiple participation.

\section{Main Results}\label{sec:results}

\subsection{Infinite Toeplitz Factorizations under Multiple Participation}\label{sec_toeplitz_analysis}

We analyze the infinite lower-triangular Toeplitz factorization $LR = M_{\mathrm{count}}$ defined by the generating function $f$ of $R$ in \cref{eq_iterated_log_function}.
Recall that $a_j$ is the coefficient of $z^j$ in the Taylor series of $f$. We will make frequent use of the following asymptotic expansion ~\citep{flajolet1990singularity,jacobsen2026private}; as $j \to \infty$ we have
\begin{equation}
    a_j = \frac{2^\delta}{\sqrt{\pi j}} (\ln j)^\gamma (\ln \ln j)^\delta (1 + o(1)).
    \label{eq_coefficient_asymptotic}
\end{equation}

\paragraph{Conditions for finite sensitivity.}
Each column of $R$ consists of the same coefficients $a_0, a_1, \ldots$, shifted down. If we flip a single entry in the input vector $x$, $Rx$ gets shifted by the norm of one column of $R$. Then the change in $Rx$ from $k$ participations is bounded by the triangle inequality:
\begin{equation}
    \sens_{k, b}(R) \leq k \|R_{:, 1}\|_2,
    \qquad \|R_{:, 1}\|_2^2 = \sum_{j=0}^\infty a_j^2.
\end{equation}
By \cref{eq_coefficient_asymptotic}, the sum converges exactly when $\gamma < -1/2$, or when $\gamma = -1/2$ and $\delta < -1/2$. These are therefore the choices of parameters for which $\sens_{k, b}(R)$ is finite.

\paragraph{Sensitivity and RMSE under multiple participation.}
The normalized RMSE through the first $n$ releases is the product of $\|[L]_n\|_F / \sqrt n$ and $\sens_{k, b}(R)$ (\cref{eq:rmse}). We begin with the first factor.

\begin{restatable}{lemma}{frobeniusnormlemma}
\label{lem_L_F}
Fix $\gamma \leq -1/2$ and $\delta \in \mathbb{R}$. As $n \to \infty$,
\begin{equation}
    \frac{\|[L]_n\|_F}{\sqrt n}
    = \frac{(\ln n)^{1/2 - \gamma}}{2^\delta \sqrt{(1 - 2\gamma)\pi} (\ln \ln n)^\delta} (1 + o(1)).
\end{equation}
\end{restatable}

Now consider $\sens_{k, b}(R)$. The ideal case is when $a_0 \geq a_1 \geq \cdots \geq 0$, so that the sensitivity equals the norm of the sum of $k$ columns exactly $b$ steps apart~\cite{kalinin2024} (\cref{thm:b-sensitivity}). In general, the factorizations we consider might only satisfy a weaker version of this property: we show that for every fixed $\gamma$ and $\delta$, the coefficients are positive and decreasing after some finite index.

\begin{restatable}{lemma}{lemeventualmonotonicity}
\label{lem_eventual_monotonicity}
Fix $\gamma \leq -1/2$ and $\delta \in \mathbb{R}$. As $j \to \infty$,
\begin{equation}
    a_j - a_{j - 1} = -\frac{2^{\delta - 1}}{\sqrt{\pi}\, j^{3/2}} (\ln j)^\gamma (\ln \ln j)^\delta (1 + o(1)).
    \label{eq_difference_asymptotic}
\end{equation}
Thus, there is an integer $J \geq 0$, depending on $\gamma$ and $\delta$, such that $a_j > 0$ and $a_{j + 1} \leq a_j$ for every $j \geq J$.
\end{restatable}

Even if $J>0$ so that the coefficient sequence fails to be fully monotonic, we show that the eventual monotonicity of $a_j$ and equation \eqref{eq_coefficient_asymptotic} are sufficient to characterize $\sens_{k, b}(R)$ asymptotically.

\begin{restatable}{theorem}{rmsetheorem}
\label{theorem_rmse}
Fix $\gamma < -1/2$ and $\delta \in \mathbb{R}$, or $\gamma = -1/2$ and $\delta < -1/2$. Let $A(m) = \sum_{j=m}^\infty a_j^2$. As $m \to \infty$,
\begin{equation}
    A(m) \sim \frac{2^{2\delta}}{\pi}
    \begin{cases}
        \displaystyle\frac{(\ln m)^{2\gamma + 1} (\ln \ln m)^{2\delta}}{-2\gamma - 1},
            & \gamma < -1/2,\\[5pt]
        \displaystyle\frac{(\ln \ln m)^{2\delta + 1}}{-2\delta - 1},
            & \gamma = -1/2.
    \end{cases}
    \label{eq:column-tail}
\end{equation}
For positive integers $k, b$ with $kb \to \infty$, the sensitivity of $R$ satisfies
\begin{equation}
    \sens_{k, b}(R) = \left(k \|R_{:, 1}\|_2^2 + k^2 A(kb)\right)^{1/2}(1 + o(1)).
    \label{eq:sensitivity_asymptotic}
\end{equation}
Consequently, as both $n \to \infty$ and $kb \to \infty$,
\begin{equation}
    \RMSE_n(L, R)
    = \frac{(\ln n)^{1/2 - \gamma}}{2^\delta \sqrt{(1 - 2\gamma)\pi} (\ln \ln n)^\delta}
    \left(k \|R_{:, 1}\|_2^2 + k^2 A(kb)\right)^{1/2}(1 + o(1)).
\end{equation}
\end{restatable}

We remark that the term $\|R_{:,1}\|_2^2$ in \cref{theorem_rmse} is a finite constant that depends only on $\gamma$ and $\delta$.

\paragraph{Characterizing coefficient monotonicity.}
While eventual positivity and monotonicity of $a_j$ suffice for
the asymptotic analysis in \cref{theorem_rmse}, a more
precise characterization of these properties allows us
to compute or bound the sensitivity for given participation
parameters $k$ and $b$. Having a non-asymptotic upper bound on the sensitivity is necessary to guarantee privacy in practice.

\begin{figure}[t]
    \centering
    \includegraphics[width=0.7\textwidth]
        {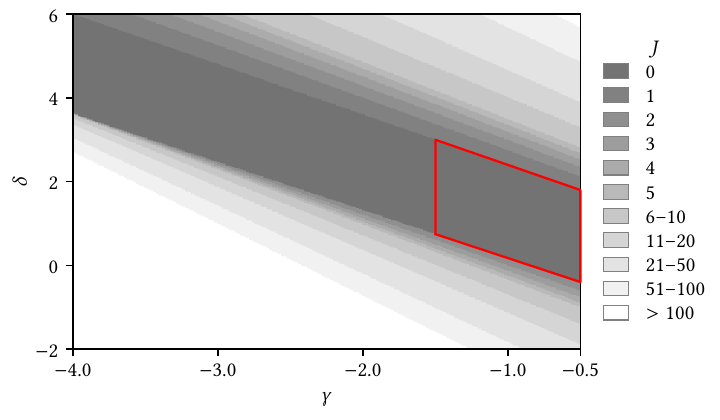}
    \caption{
    The behavior of $J$ as a function of $\gamma, \delta$. We plot the smallest $0 \leq J \leq 1000$ such that $a_J, \ldots, a_{1000}$ are positive and non-increasing. The coefficients $a_0, \ldots, a_{1000}$ are computed numerically. The red boundary outlines the region for which \cref{lem_exact_J0} proves that \emph{all} coefficients are positive and non-increasing. 
    }
    \label{fig_coefficient_plane}
\end{figure}

Let $J$ be the smallest index such that $a_j > 0$ and $a_{j + 1} \leq a_j$ for every $j \geq J$. 
\Cref{fig_coefficient_plane} illustrates approximate values of $J$, based on the coefficients $a_0$ through $a_{1000}$.
Of particular interest is the case $J=0$, since
\cref{thm:b-sensitivity} then gives an exact expression for $\sens_{k,b}(R)$. We derive sufficient conditions on the parameters $\gamma$ and $\delta$ that guarantee $J=0$.

\begin{restatable}{lemma}{lemexactJZero}
\label{lem_exact_J0}
Suppose $-3/2 \leq \gamma \leq -1/2$. Then $J = 0$ if and only if $a_0 \geq a_1 \geq a_2$. Equivalently, $J = 0$ if and only if
\begin{equation}
    \frac{13 - 60\gamma - \sqrt{3769 - 360\gamma}}{50}
    \leq \delta \leq \frac{6}{5}(1 - \gamma).
    \label{eq_exact_J0_region}
\end{equation}
\end{restatable}

Among the choices with finite sensitivity, $\gamma = -1/2$ gives the smallest power of $\ln n$ in \cref{lem_L_F}. However, when $\gamma = -1/2$, finite sensitivity requires $\delta < -1/2$, and \cref{lem_exact_J0} rules out $J = 0$ for every such $\delta$. We can still determine exactly which choices give $J = 2$.

\begin{restatable}{lemma}{lemexactJTwo}\label{lem_exact_J2}
Suppose $\gamma = -1/2$ and $\delta < -1/2$. Then $J \geq 2$. Moreover, $J = 2$ if and only if $\delta_* \leq \delta < -1/2$, where $\delta_* \approx -0.606$ is the unique root of $625\delta^3 + 150\delta^2 - 3034\delta - 1755 = 0$ in $(-1, -1/2)$.
\end{restatable}

For $J>0$, we can bound $\sens_{k, b}(R)$ by constructing a majorizing sequence $\bar a_j$ for $a_j$. For $j \geq J$ we define $\bar a_j = a_j$; starting at $\bar a_J = a_J$, we compute the earlier entries backwards by setting $\bar a_j = \max\{|a_j|, \bar a_{j + 1}\}$. Let $\bar R$ be the lower-triangular Toeplitz matrix with coefficients $\bar a_j$. Each entry of $\bar R$ bounds the absolute value of the corresponding entry of $R$, and \cref{thm:b-sensitivity} applies to $\bar R$. Thus
\begin{equation}
    \left\|\sum_{i=0}^{k - 1} R_{:, 1 + ib}\right\|_2
    \leq \sens_{k, b}(R)
    \leq \left\|\sum_{i=0}^{k - 1} \bar R_{:, 1 + ib}\right\|_2.
    \label{eq:sensitivity-envelope}
\end{equation}

In particular, for the parameter choices covered by
\cref{lem_exact_J2}, the upper bound is obtained by
modifying at most the first two coefficients of $R$.

\subsection{Numerical computation of sensitivity.}
Next, we show that a rigorous guarantee on the value of $J$ can be used to numerically compute (bounds on) the sensitivity of the strategy matrix for fixed parameters. 
We will initially assume that $J=0$ and later extend our analysis to $J > 0$.

In the unbounded setting with single participation, we have $\lVert R_{:, 1} \rVert_2 = \lVert f \rVert_2$ by Parseval's theorem~\citep{jacobsen2026private}. In the multiple-participation setting, \autoref{thm:b-sensitivity} can be interpreted to say that when $J = 0$,
$\mathrm{sens}_{k,b}(R) = \lVert f \cdot P_{k,b}\rVert_2$,
where $P_{k,b}(z) = 1 + z^{b} + z^{2b} + \ldots + z^{(k-1)b}$. Equivalently,
\begin{equation}\label{eq:multi-parseval}
    \sens^2_{k,b}(R) = \frac{1}{2\pi} \int_{0}^{2\pi} | f(e^{i\theta})|^2 |P_{k,b}(e^{i\theta})|^2~d\theta.
\end{equation}
So, to understand how sensitivity differs in the multiple-participation setting, we need to understand the quantity $|P_{k,b}(e^{i\theta})|^2$, which we will denote as $Q_{k,b}(\theta)$. To begin, we compute:
\begin{align}
    Q_{k,b}(\theta)
    = \left( \sum_{j=0}^{k-1} e^{ijb\theta} \right) \left( \sum_{\ell=0}^{k-1} e^{-i\ell b\theta} \right)
    = k + 2 \sum_{r=1}^{k-1} (k-r) \cos(rb\theta). \label{eq:fourier-repr}
\end{align}

This representation is promising because it suggests decomposing \eqref{eq:multi-parseval} into a sum of $k$ simpler integrals. 
The main difficulty is that the term $|f(e^{i\theta})|^2$ diverges to $+\infty$ as $\theta \to 0$, which can make direct numerical integration unstable.
We therefore need to treat the case of very small $\theta$ separately.

To that end, we observe that $\lim_{\theta\to0} Q_{k,b}(\theta) = k^2$. Adding and subtracting $k^2$ (and using that the integrand is symmetric around $\theta=\pi$), it follows that
\begin{equation}
    \mathrm{sens}^2_{k,b}(R) = k^2 \lVert f \rVert_2^2 + \frac{1}{\pi}\int_0^{\pi} |f(e^{i\theta})|^2 (Q_{k,b}(\theta)-k^2)~d\theta.
\end{equation}
That is, we can express the sensitivity of $R$ under multiple participation as a sum of the na\"ive group privacy bound of $k^2 \lVert f \rVert_2^2$ and a correction term.
Moreover, we have that $Q_{k,b} \leq k^2$ by the triangle inequality applied to $|\sum_{j=0}^{k-1} e^{ijb\theta}|$. So, the integrand in the correction term is strictly non-positive. 
It follows that we can upper bound the sensitivity by choosing a slightly smaller interval to integrate over which avoids the singularity of $f$.
Concretely, let $S > 0$, and define
\begin{align}
    I_S \coloneq \frac{1}{\pi}\int_{e^{-S}}^{\pi} |f(e^{i\theta})|^2 (Q_{k,b}(\theta)-k^2)~d\theta 
    &= \frac{k-k^2}{\pi} \int_{e^{-S}}^\pi |f(e^{i\theta})|^2~d\theta \\
    &\qquad+ \frac{2}{\pi}
    \sum_{r=1}^{k-1} (k-r) \int_{e^{-S}}^{\pi} |f(e^{i\theta})|^2 \cos(rb\theta)~d\theta.\label{eq:numerical-correction}
\end{align}
Then $\sens^2_{k,b}(R) \leq k^2 \lVert f \rVert_2^2 + I_S$.
In \autoref{lem:numerical-error}, we show that $S$ can be chosen so that the relative error from this truncation is negligible.
So, to compute the multiple-participation sensitivity of $R$, it is sufficient to compute its single-participation sensitivity $\lVert f \rVert_2$ and to evaluate the $k-1$ integrals on the right-hand side of \eqref{eq:numerical-correction}.
Both quantities can be computed to high precision with the techniques described in the arXiv version of \citet{jacobsen2026private}; the primary technical modification we require is the use of an oscillatory quadrature adapted to the frequency of the $\cos(rb\theta)$ terms.

It remains to account for the case where $J > 0$. In that case, let $\tilde f(z) = f(z) + q(z)$, where $q(z)$ is a degree $J-1$ polynomial such that the Taylor coefficients of $\tilde f$ are non-negative and non-increasing and majorize those of $f$. It then follows that
\begin{equation}\label{eq:toeplitz-sens-ub}
    \sens^2_{k,b}(R) \leq \lVert \tilde f P_{k, b} \rVert_2^2 = \lVert f P_{k,b} \rVert_2^2 + 2\,\text{Re}\langle f P_{k,b}, qP_{k,b} \rangle + \lVert q P_{k, b} \rVert_2^2.
\end{equation}
The term $\lVert f P_{k, b} \rVert_2^2$ can be recognized as the integral discussed above. Meanwhile, since $q$ and $P_{k,b}$ are both finite polynomials, their product is as well, and so the remaining term $2\,\text{Re}\langle fP_{k,b}, qP_{k,b}\rangle+ \lVert q P_{k, b} \rVert_2^2$ can be computed exactly without any further numerical integration.

\subsection{Comparison with the banded inverse square root factorization.}

We now consider the banded inverse square root (BISR)
factorization of \citet{kalinin2025back}, which achieves
asymptotically optimal error under multiple participation
in the bounded setting. Like the Toeplitz factorizations
studied above, BISR modifies the square root factorization
to reduce sensitivity.
However, rather than introducing logarithmic factors into
its generating function, BISR truncates the coefficients
of the inverse square root before taking its inverse.

The generating function of the inverse square
root matrix $\Mcount^{-1/2}$ is given by the generalized binomial theorem:
\begin{equation}
    \sqrt{1-z}
    =
    1+\sum_{j=1}^\infty
    (-1)^j\binom{1/2}{j}z^j.
    \label{eq:inverse_square_root_generating_function}
\end{equation}
For a positive integer $p$, referred to as the
\emph{bandwidth}, the BISR right factor matrix $C^{(p)}$
is the lower-triangular Toeplitz matrix with generating
function
\begin{equation}
    \left[
        1+\sum_{j=1}^{p-1}
        (-1)^j\binom{1/2}{j}z^j
    \right]^{-1}.
\end{equation}
The corresponding left factor is
$B^{(p)}=M_{\mathrm{count}}(C^{(p)})^{-1}$.

For any fixed bandwidth, the infinite extension of BISR
has finite sensitivity under multiple participation and
thus defines a valid mechanism for unbounded streams.
However, as the following theorem shows, its asymptotic
error is substantially larger than that of the infinite
Toeplitz factorizations studied above.

\begin{restatable}[Banded inverse square root for unbounded streams]
{theorem}{bandedinversesquarerootcomparison}
\label{thm:banded_inverse_square_root_comparison}
Fix the participation parameters $k$ and $b$, and let
$p\geq 2$ be a bandwidth independent of $n$.
As $n\to\infty$, the infinite BISR factorization satisfies
\begin{equation}
    \RMSE_n(B^{(p)},C^{(p)})
    =
    \Theta\left( \sqrt{\frac{nk \log p}{p}}\right) +O\left(\sqrt{\frac{nk}{b}}\right).
\end{equation}
\end{restatable}

Thus, for any fixed participation parameters $k$ and $b$,
and any bandwidth $p$ independent of the horizon $n$,
the RMSE of the infinite BISR factorization grows as
$\Theta_{k,p}(\sqrt{n})$, in contrast to the polylogarithmic
growth achieved by the factorizations in
\cref{theorem_rmse}.

\subsection{The Doubling Trick as an Infinite Factorization}\label{sec:results-doubling}

The doubling trick for extending continual counting mechanisms from bounded to unbounded streams was introduced by Chan, Shi, and Song~\cite{chan2011private}, who called it the \emph{hybrid mechanism}. The construction partitions the stream into intervals of exponentially increasing lengths and runs an independent bounded mechanism on each interval. When an interval ends, its sum is released with independent noise. The estimate at each time step is obtained by adding the noisy sums of all preceding intervals to the estimate from the current interval. 

To formalize this construction, we partition the stream into intervals
\begin{equation*}
    I^\ell=[2^{\ell-1},2^\ell-1],
    \qquad \ell=1,2,\ldots,
\end{equation*}
of length $n_\ell=2^{\ell-1}$. We refer to the index $\ell=\lfloor\log_2 t\rfloor+1$ of the interval containing step $t$ as its \emph{level}. At step $t$, there are only $\ell-1=O(\log t)$ preceding intervals, so computing their cumulative sum amounts to a continual counting problem on a much shorter (but still unbounded) stream.

Under single participation, each input affects only the bounded mechanism on its interval and the release of the corresponding interval sum, and so the overall privacy guarantee is given by the composition of those two releases. More generally, we allocate a share $1-\lambda_\ell$ of the privacy budget to the bounded mechanism on $I^\ell$ and the remaining share $\lambda_\ell$ to the release of its sum, where $\lambda_\ell\in(0,\frac12]$ is referred to as the \emph{budget split}. In our Gaussian setting, allocating a share $\lambda$ of the privacy budget to a mechanism amounts to using noise with variance $\sigma^2/\lambda$. The original doubling trick of~\citet{chan2011private} used the fixed split $\lambda_\ell=\frac12$.

In what follows we present a novel interpretation of the doubling trick as an infinite matrix factorization and propose several algorithmic improvements over the original formulation in both single and multiple-participation settings.
For a complete account with formal proofs, see \Cref{sec:doubling}.

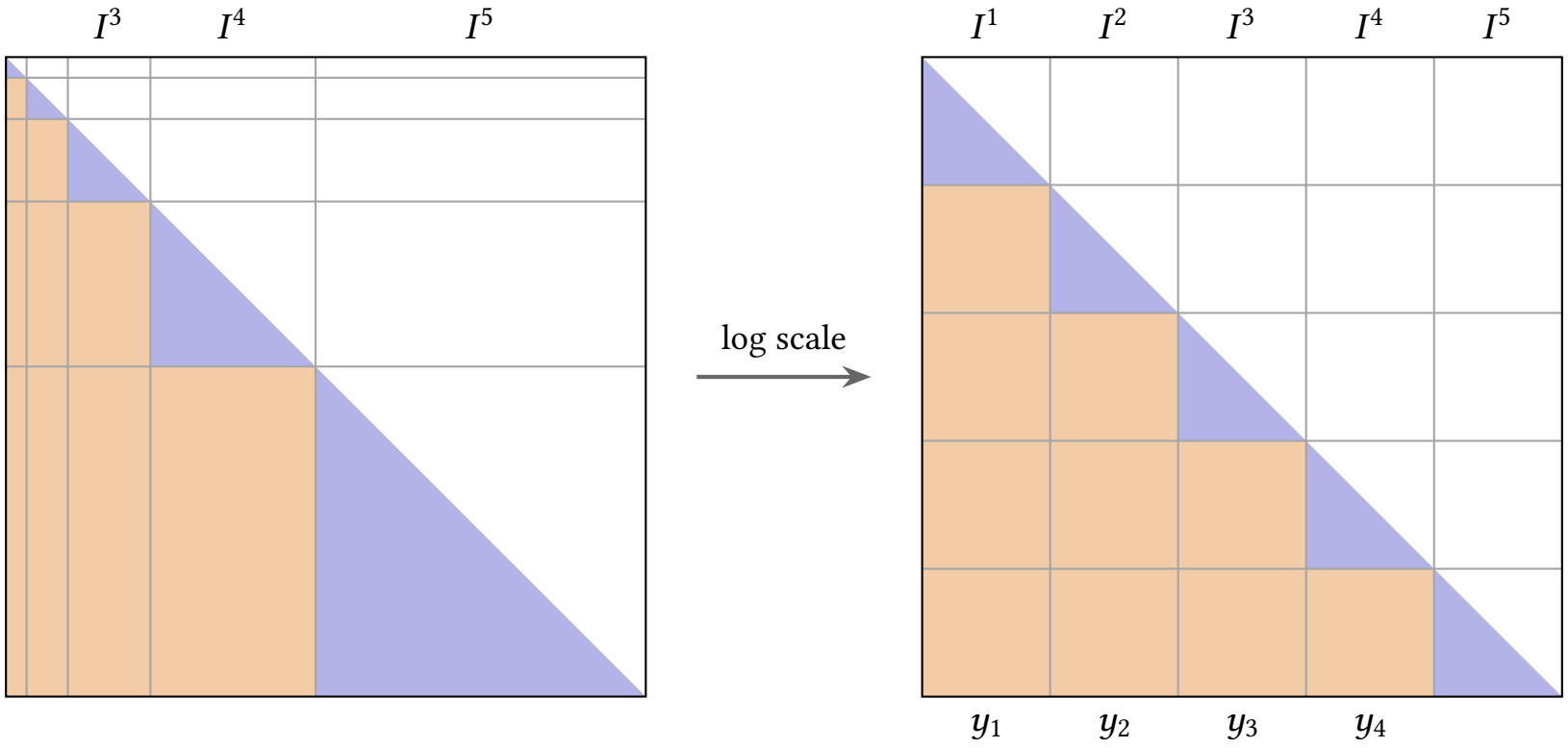
\begin{figure}[t]
    \centering
    \begin{tikzpicture}
        \def\K{5}
        \pgfmathtruncatemacro{\Km}{\K-1}
        \pgfmathtruncatemacro{\N}{2^\K-1}
        \pgfmathsetmacro{\cs}{4.4/\N} 
        \def\us{0.88}                   
        \begin{scope}[x=\cs cm,y=-\cs cm]
            \foreach \l in {1,...,\K} {
                \pgfmathtruncatemacro{\a}{2^(\l-1)-1} 
                \pgfmathtruncatemacro{\b}{2^\l-1}     
                \fill[ctrcolor!30] (\a,\a) -- (\a,\b) -- (\b,\b) -- cycle;
                \fill[aggcolor!35] (0,\a) rectangle (\a,\b);
                \ifnum\l>2
                    \node[above] at ({(\a+\b)/2},0) {\scriptsize $I^{\l}$};
                \fi
            }
            \foreach \l in {2,...,\K} {
                \pgfmathtruncatemacro{\a}{2^(\l-1)-1}
                \draw[gray!70] (\a,0) -- (\a,\N);
                \draw[gray!70] (0,\a) -- (\N,\a);
            }
            \draw (0,0) rectangle (\N,\N);
        \end{scope}
        \draw[-{Stealth[length=2mm]},thick,gray!80!black]
            (4.75,-2.2) -- node[above,black] {\scriptsize log scale} (5.95,-2.2);
        \begin{scope}[shift={(6.3,0)},x=\us cm,y=-\us cm]
            \foreach \l in {1,...,\K} {
                \pgfmathtruncatemacro{\a}{\l-1}
                \fill[ctrcolor!30] (\a,\a) -- (\a,\l) -- (\l,\l) -- cycle;
                \fill[aggcolor!35] (0,\a) rectangle (\a,\l);
                \node[above] at ({\l-0.5},0) {\scriptsize $I^{\l}$};
            }
            \foreach \j in {1,...,\Km} {
                \node[below] at ({\j-0.5},\K) {\scriptsize $y_{\j}$};
                \draw[gray!70] (\j,0) -- (\j,\K);
                \draw[gray!70] (0,\j) -- (\K,\j);
            }
            \draw (0,0) rectangle (\K,\K);
        \end{scope}
    \end{tikzpicture}
    \caption{Left: the decomposition of $[\Mcount]_{31}$ along the intervals $I^1,\dots,I^5$, with the interval boundaries in gray.
    The counters estimate the diagonal blocks $[\Mcount]_{n_\ell}$ (blue), and the aggregator estimates the rest of the matrix, $P_+\Mcount P^\top$ (orange).
    Right: the same matrix with both axes on a logarithmic scale, so that each interval has the same width.
    The orange part is now the prefix-sum matrix of the interval totals $y_1,\dots,y_4$, shifted down by one interval.
    At a step of $I^\ell$, the aggregator therefore only counts $\ell-1$ totals.}
    \label{fig:dt-decomposition}
\end{figure}

\paragraph{Lifting bounded factorizations.}
The key observation, from which everything else follows, is that the doubling trick can be viewed as a non-Toeplitz infinite factorization of $\Mcount$.
This factorization decomposes the sum at each time step into the prefix sum within the current interval and the totals of the earlier intervals (\Cref{fig:dt-decomposition}):
\begin{equation}\label{eq:doubling-clean}
    \Mcount=\bigoplus_{\ell\in\N}[\Mcount]_{n_\ell}+P_+\Mcount P^\top,
\end{equation}
where $P^\top$ maps the stream to its interval totals $y_\ell=\sum_{t\in I^\ell}x_t$, and $P_+$ copies a value of level $\ell$ to all steps of $I^{\ell+1}$.
Now, let $L_\ell R_\ell=[\Mcount]_{n_\ell}$ be bounded factorizations for the intervals, and let $GH=\Mcount$ be an unbounded factorization for the stream of totals.
From now on, we call the former \emph{counters}, and the latter an \emph{aggregator}.
The \emph{doubling construction} is then the following factorization (\cref{lem:doubling})
\begin{equation}\label{eq:doubling-const}
    \mathfrak D\bigl[(L_\ell,R_\ell)_\ell;\,(G,H)\bigr]
    :=\Bigl(\Bigl[\,\textstyle\bigoplus_\ell L_\ell\quad P_+G\,\Bigr],\
    \begin{bmatrix}\bigoplus_\ell R_\ell\\ HP^\top\end{bmatrix}\Bigr).
\end{equation}
In words, the doubling construction factors each copy of $\Mcount$ on the right-hand side of \eqref{eq:doubling-clean}, the bounded ones by the counters and the unbounded one by the aggregator.
The hybrid mechanism of~\cite{chan2011private} uses the simplest aggregator, input perturbation $(\Mcount,I)$, which adds independent noise to each total, together with the fixed split $\lambda_\ell=\frac12$.
We show that both choices can be improved.

Without loss of generality, we assume that 
$\sens(R_\ell)=1$ and $\sens(H)\leq1$.
Let $\lambda=(\lambda_\ell)_\ell$ be a non-increasing sequence with values in $(0,\frac12]$.
We allocate a $1-\lambda_\ell$ share of the privacy budget to the counter for $I^\ell$, and the remaining $\lambda_\ell$ share to the coordinates of the aggregator released at the end of $I^\ell$ (\cref{lem:scaling}).
Plugging the rescaled counters and aggregator into \eqref{eq:doubling-const} gives the \emph{doubling factorization} $(L_\infty,R_\infty)$.
It is causal with $\sens(R_\infty)\leq1$, and for a step $t\in I^\ell$ at position $p=t-2^{\ell-1}+1$ (\cref{lem:dbl-fact}),
\begin{equation}\label{eq:doubling-trick-err}
    \bigl\|(L_\infty)_{t,:}\bigr\|_2^2
    \leq\frac{\|(L_\ell)_{p,:}\|_2^2}{1-\lambda_\ell}+\frac{\|G_{\ell-1,:}\|_2^2}{\lambda_\ell}.
\end{equation}
For a fixed choice of counters and aggregator, the rule of thumb for choosing the budget split is therefore to balance the two terms in \eqref{eq:doubling-trick-err}.

\paragraph{Single participation.}
For the counters, we use the normalized truncations of the square-root factorization of $\Mcount$~\cite{fichtenberger2022constant,henzinger2023almost}.
\begin{theorem}[Doubling trick under single participation]\label{thm:dt-single}
    Let $(L_\infty,R_\infty)$ be the doubling factorization with square-root counters.
    Under single participation,
    \begin{enumerate}[label=(\alph*)]
        \item with input perturbation as aggregator and $\lambda_\ell=\frac1{2\sqrt\ell}$,
        \begin{equation*}
            \RMSE_n(L_\infty,R_\infty)\leq\frac{\ln n}{\pi}+O\bigl(\sqrt{\log n}\bigr);
        \end{equation*}
        \item with the doubling factorization of~(a) as aggregator and $\lambda_\ell=\frac{\log_2(\ell+1)}{2\ell}$,
        \begin{equation*}
            \RMSE_n(L_\infty,R_\infty)\leq\frac{\ln n}{\pi}+O(\log\log n).
        \end{equation*}
    \end{enumerate}
\end{theorem}
The proof is in \cref{sec:accuracy} (\cref{cor:sqrt}), where we bound the root maximum squared error, an upper bound on $\RMSE_n$.
Every factorization of $\Mcount$ has $\RMSE_n(L,R)\geq\frac{\ln n}{\pi}$ at every horizon $n$~\cite{henzinger2023almost}, so both mechanisms have the optimal leading constant, the same as the square-root factorization designed for horizon $n$. In contrast, using a fixed $\lambda_\ell=1/2$ as in \citep{chan2011private} is suboptimal by a factor of $\sqrt{2}$.

Balancing the two terms in \eqref{eq:doubling-trick-err} shows that, up to a constant factor, the lower-order term is the error of privately counting $K\approx\log_2 n$ interval totals with the aggregator at full budget (\cref{lem:rates}).
Input perturbation has error of order $\sqrt K$ on $K$ totals, which gives the term $O(\sqrt{\log n})$ in~(a).
A better aggregator gives a smaller term.
For~(b), we observe that the doubling factorization of~(a) is itself an aggregator with sensitivity $1$, and that it counts $K$ totals with error $O(\log K)$.
Using it as the aggregator, which amounts to applying the doubling trick a second time to the stream of totals, gives the term $O(\log\log n)$ in~(b).
Applying the trick a third time does not improve the order of our bound on this term, since every aggregator has error at least $\frac{\ln K}{\pi}$ on $K$ totals.

\paragraph{Multiple participation.}
We now turn to $b$-min-separated participation with at most $k$ participations per user.
The simplest extension of the single-participation results is group privacy (\Cref{lem:gp}), which multiplies all errors by $k$.
This is in fact already optimal at long horizons (\Cref{thm:general-lower-bound}).
\begin{theorem}[Doubling trick under multiple participation]\label{thm:dt-kb}
    The factorization mechanism of the doubling factorization of \cref{thm:dt-single}(b), with $k$ times the noise, is private under $b$-min-separated participation with at most $k$ participations per user. Moreover,
    \begin{equation*}
        \RMSE_n(L_\infty,R_\infty)\leq k\Bigl(\frac{\ln n}{\pi}+O(\log\log n)\Bigr),
    \end{equation*}
    where the constant in the $O$-term does not depend on $k$ and $b$.
\end{theorem}

Relying solely on group privacy is problematic at shorter horizons, however. If $n\leq kb$, a single user can participate at most $m:=\lceil n/b\rceil$ times.
In this setting, the best bounded factorization for horizon $n$ has error $\Theta(\sqrt m\log n+m)$, attained by BISR~\cite{kalinin2025back} with a bandwidth of order $b\log b$ (\cref{thm:bisr-optimal}).
Meanwhile, na\"ively applying group privacy leads to at least $\frac{k\ln n}{\pi}$ error at every horizon.
Calibrating the noise to $\sens_{k,b}(R_\infty)$ instead of $k$ does not help either: intuitively, the longer intervals where $n_\ell \gg kb$ determine the sensitivity, and they approach the group privacy bound of $k$.
In other words, early outputs still have to pay for participations that can take place in the distant future.

We solve this problem by returning to input perturbation as the aggregator and rescaling the blocks of the doubling factorization once more, this time scaling each counter and each interval total by its \emph{per-participation sensitivity}
\begin{equation*}
    \tau(M):=\max_{m'\in[k]}\sqrt{\frac k{m'}}\,\sens_{m',b}(M).
\end{equation*}
Scaling a block by $\tau(M)$ divides its strategy matrix $M$ (the counter $R_\ell$, or the all-ones row giving $y_\ell$) by $\tau(M)$, which multiplies its noise by $\tau(M)$ and charges each participation at most a $1/k$-share of the block's budget, whatever the number of participations in the block.
After this rescaling, each participation of a user uses at most a $1/k$-share of the budget, no matter how the participations are spread over the intervals (\cref{lem:shares}).
For an interval total, $\tau^2=k\min\{k,\lceil n_\ell/b\rceil\}$, so the noise on a total only accounts for the participations that fit into its interval.
Calibrating each total separately is possible because input perturbation releases every total independently, whereas the aggregator of \cref{thm:dt-single}(b) correlates these releases.
On the levels up to $kb$, we also switch to the banded inverse square root (BISR) factorization of~\cite{kalinin2025back} with bandwidth $O(b \log b)$ as counters, and to the constant split $\lambda_\ell=\frac12$.
Later levels use square-root counters and the split of \cref{thm:dt-single}(a).
We call the result the \emph{calibrated doubling factorization}.
\begin{theorem}[Short horizons]\label{thm:dt-short}
    The factorization mechanism of the calibrated doubling factorization is private under $b$-min-separated participation with at most $k$ participations per user, and the following hold.
    \begin{enumerate}[label=(\alph*)]
        \item For all $2\leq n\leq kb$, with $m=\lceil n/b\rceil$ and an absolute constant,
        \begin{equation*}
            \RMSE_n=O\bigl(\sqrt k(\log n+\sqrt m)\bigr).
        \end{equation*}
        \item For all $n$ beyond a threshold that depends only on $k$ and $b$, with an absolute constant in the $O$-term,
        \begin{equation*}
            \RMSE_n\leq k \Bigl(\frac{\ln n}{\pi}+O\bigl(\sqrt{\log n}\bigr)\Bigr).
        \end{equation*}
    \end{enumerate}
\end{theorem}
The proof is in \cref{sec:calibration} (\cref{thm:short-upper}) and pseudocode is given for it in \Cref{alg:calibrated}.
At short horizons, calibration therefore beats group privacy by a factor of order $\sqrt k$ in the leading term, and asymptotically it has the same leading constant.
The BISR counters and the constant split only affect the term in $m$.
The bound in~(a) is still a factor of order $\sqrt{k/m}$ above the bounded optimum.
By \Cref{thm:general-lower-bound}, this factor is necessary: every infinite factorization whose error is asymptotically $\frac{k\ln n}{\pi}$ has $\RMSE_n=\Omega(\sqrt k(\log n+\sqrt m))$ for all $3\leq n\leq kb$.

\subsection{Lower Bounds}\label{sec:lower_bounds}
We complement our upper bounds with lower bounds for general
matrix factorizations and infinite lower-triangular Toeplitz
factorizations. Our first result proves the asymptotic
optimality of our doubling construction under multiple
participation and shows that attaining the optimal leading
constant comes at an unavoidable cost in accuracy at short
horizons.
\begin{restatable}[Lower bounds under multiple participation]
{theorem}{generallowerboundtheorem}
\label{thm:general-lower-bound}
Let $LR=\Mcount$ be an infinite factorization with
row-finite $L$. Under $b$-min-separated participation
with at most $k$ participations per user, for every
$n\geq 4kb$, we have
\begin{equation}
    \RMSE_n(L,R)
    \geq k\left(\frac{\ln n}{\pi}
    -O(\ln(2kb))\right).
\end{equation}
Moreover, if $\;\liminf_{n\to\infty}
    \frac{\RMSE_n(L,R)}{k\ln n}
    = \frac{1}{\pi},$
then, for every $3\leq n\leq kb$, with
$m:=\lceil n/b\rceil$, we have
\begin{equation}
    \RMSE_n(L,R)
    \geq \frac{\sqrt{k}}{4\pi}
    \left(\ln n+\sqrt{m}\right).
\end{equation}
\end{restatable}
The first part of \cref{thm:general-lower-bound} shows that,
for fixed $k$ and $b$, the doubling factorization of
\cref{thm:dt-kb} achieves asymptotically optimal RMSE,
down to the leading constant.
The second part shows that the error guarantees of the
calibrated doubling factorization (\cref{thm:dt-short})
at short horizons are optimal up to constant factors among
infinite factorizations that attain this leading constant.

While lower-triangular Toeplitz factorizations achieve
asymptotically optimal error under single participation
in the bounded setting~\cite{fichtenberger2022constant,henzinger2023almost},
it remained open whether the same holds in the unbounded
setting. In particular, Jacobsen and Fawaz~\cite{jacobsen2026private}
posed the following open question.

\medskip
\noindent
\textbf{Open Question 1 (Jacobsen and Fawaz).}
Do there exist infinite lower-triangular Toeplitz
matrices $L$ and $R$ satisfying
\begin{equation}
    LR=M_{\mathrm{count}},
    \qquad
    \lim_{n\to\infty}\|[R]_n\|_{1\to 2}<\infty,
    \qquad
    \|[L]_n\|_{2\to\infty}^2=\Theta(\log^2 n)?
\end{equation}
Here, $\|\cdot\|_{1\to 2}$ denotes the maximum
$\ell_2$-norm of a column, and $\|\cdot\|_{2\to\infty}$
denotes the maximum $\ell_2$-norm of a row.
The question thus asks whether an infinite lower-triangular
Toeplitz factorization can simultaneously have finite
sensitivity and achieve the optimal logarithmic error rate
under single participation.

\medskip
We answer this question in the negative and, moreover,
show that infinite lower-triangular Toeplitz factorizations
cannot achieve $O(\log n)$ RMSE.
Our proof relies on the following lemma about generating functions.

\begin{restatable}{lemma}{singleparticipationlowerboundlemma}
\label{lem:single_participation_lower_bound}
Let $a(x)=\sum_{j\geq 0}a_jx^j$ and
$b(x)=\sum_{j\geq 0}b_jx^j$ be formal power series
with real coefficients satisfying
$\sum_{j\geq 0}a_j^2<\infty$ and
$a(x)b(x)=(1-x)^{-1}$.
Then
\begin{equation}
    \limsup_{n\to\infty}
    \frac{1}{(\log n)^2}\sum_{j=0}^n b_j^2
    =\infty.
\end{equation}
\end{restatable}
Since the squared norm of the $n$th row of $L$ is the
sum of the squares of its first $n$ diagonal coefficients,
\cref{lem:single_participation_lower_bound} answers
Open Question~1 in the negative.
Moreover, the lemma implies that logarithmic error cannot
be attained even when considering the mean squared
error rather than the maximum squared error.
\begin{restatable}{corollary}{toeplitzsinglecorollary}
\label{cor:toeplitz-single}
Let $LR=\Mcount$ be an infinite lower-triangular Toeplitz
factorization with $\sens_{1,1}(R)<\infty$.
Then, under single participation,
\begin{equation}
    \limsup_{n\to\infty}
    \frac{\RMSE_n(L,R)}{\log n}=\infty.
\end{equation}
\end{restatable}
The corollary follows from
\cref{lem:single_participation_lower_bound} and the
monotonicity of the row norms of $L$, which allows us
to transfer the lower bound on the maximum squared
error to the mean squared error.

We can extend this result to multiple participation.
By the sensitivity lower bound of
Kalinin et al.~\cite[Lemma~6]{kalinin2025back}
and the fact that all columns of an infinite
lower-triangular Toeplitz matrix have the same norm,
    $\sens_{k,b}(R)^2
    \geq \frac{1}{4}\sum_{i=0}^{k-1}
    \|R_{:,1+ib}\|_2^2
    = \frac{k}{4}\sens_{1,1}(R)^2$.
Combining this inequality with \cref{cor:toeplitz-single}
and \cref{eq:rmse} yields
\begin{equation}
    \limsup_{n\to\infty}
    \frac{\RMSE_n(L,R)}{\sqrt{k}\log n}=\infty
\end{equation}
under $b$-min-separated participation with at most $k$
participations per user.
Thus, for fixed $k$ and $b$, infinite lower-triangular
Toeplitz factorizations cannot attain the optimal
$O(k\log n)$ RMSE achieved by the doubling construction
of \cref{thm:dt-kb}.

\section{Numerical Experiments}\label{sec:eval}

\begin{figure}
    \centering
    \includegraphics[width=0.9\linewidth]{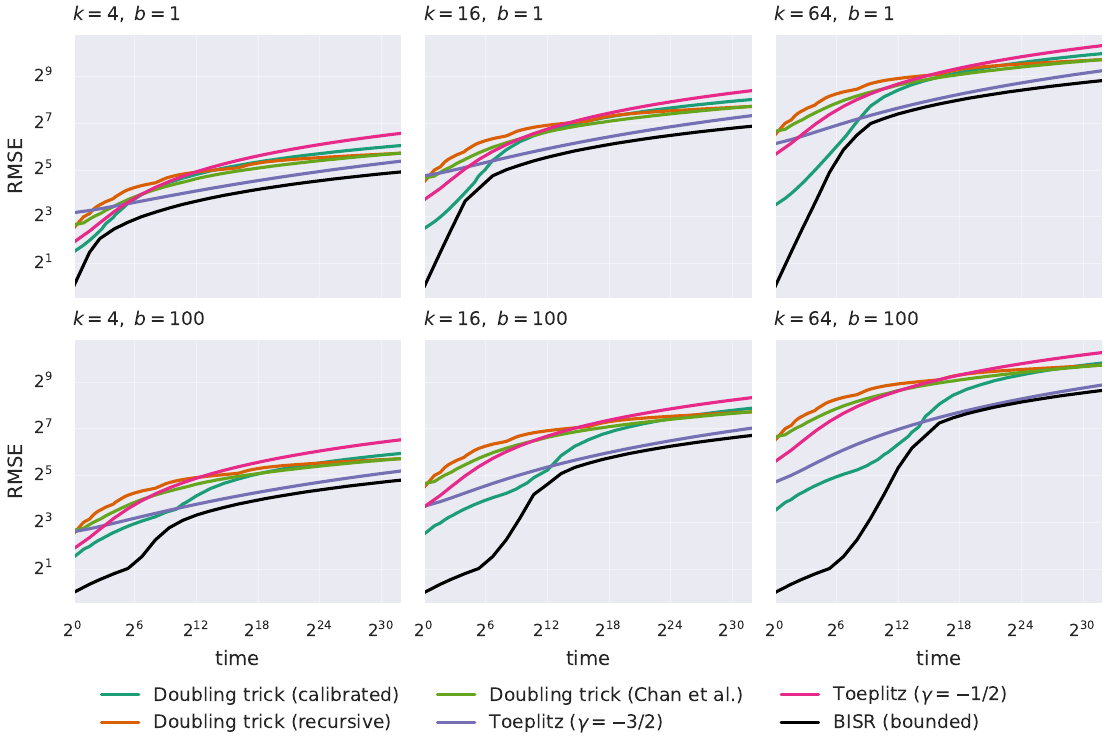}
    \caption{Visualizes the RMSE obtained by different unbounded mechanisms while varying $k, b$. For each time step $t$, the solid black line represents the RMSE obtained by the optimal bounded BISR factorization~\citep{kalinin2025back} with bandwidth calibrated to the exact input size $t$.
    The gap between the black line and other curves can therefore be interpreted as the `price of unboundedness.' 
    We remark that for $t \gg kb$, the optimal bandwith parameter converges to $t$, making the BISR factorization equivalent to the square-root factorization~\citep{henzinger2023almost,fichtenberger2022constant}.
    }
    \label{fig:rmse-comparison}
\end{figure}

We complement our theoretical analysis with a numerical evaluation of the RMSE obtained by the mechanisms we consider as a function of input size. We compare different parameterizations of the infinite Toeplitz factorization against several variants of the doubling trick: the original doubling trick of~\citet{chan2011private} instantiated with the bounded square root factorization~\citep{fichtenberger2022constant,henzinger2023almost}, our calibrated doubling trick from \Cref{sec:results-doubling}, and the recursive doubling trick obtained by using the calibrated doubling trick as an aggregator (see \Cref{sec:eval-details} for further details).

Overall, our numerical results are consistent with our theoretical bounds. When $n < kb$, the bounded BISR factorization obtains $O(\sqrt{m}\ln n + m)$ error, where $m \coloneq \lceil n / b \rceil$, while the non-calibrated doubling tricks have error $O(k \ln n)$. The calibrated doubling trick instead obtains $O(\sqrt{k}\ln n + \sqrt{km})$, making it the best-performing unbounded mechanism in this regime.

For $kb < n < 2^{32}$, we observe that the Toeplitz factorization with $\gamma=-3/2$ consistently obtains the best performance. Although this factorization is asymptotically suboptimal, it enjoys favorable constant factors because it avoids the need to split the privacy budget as in the doubling trick, and our analysis in \Cref{sec_toeplitz_analysis} shows that its multiple-participation sensitivity is significantly lower than a na\"ive group privacy bound would suggest. More generally, we observe that unbounded mechanisms with stronger asymptotic error rates often compensate with higher error early on: the recursive doubling trick obtains higher error than the calibrated doubling trick for $n \lesssim 2^{30}$ despite a lower order error term of only $O(\ln \ln t)$, rather than $O(\sqrt{\ln t})$, and the Toeplitz factorization with $\gamma=-1/2$ has consistently higher error than $\gamma=-3/2$ outside of very small inputs.

\section*{Ethics and Privacy Statement}

Our work contributes to the development of privacy-preserving
methods for data analysis, aiming to improve utility
while protecting individual privacy. However, misuse or
incorrect application of our results may lead to unintended
privacy violations. We therefore encourage the responsible
use of our methods in practical applications.

\section*{AI Disclosure}
\begin{itemize}
  
\item We used AI for text editing to improve the quality of the
writing, as well as for code assistance and mathematical proofreading.

\item In \cref{sec_toeplitz_analysis}, all lemmas and theorems were proved and drafted by AI. We used GPT-5.6 Sol, GPT-6 Astra, GPT-6.2 Astra, and GPT-6.2 Sol. For \cref{lem_exact_J0} and \cref{lem_exact_J2}, we went through several versions of the statements and balanced the strengths of the statements with compactness and readability of the proofs. The authors verified the formulas stated as ``direct expansion'' using Wolfram Mathematica. The code used to produce \cref{fig_coefficient_plane} and \cref{fig:angle-bounds} is written by AI.
The authors independently produced analogous plots in Wolfram Mathematica and visually checked that the plots coincide.

\item The idea of using complex integration and Parseval's identity
to prove Lemma~\ref{lem:single_participation_lower_bound}
was suggested by GPT-5.5. The proof was written by the authors.

\item The proof ideas behind \Cref{thm:general-lower-bound}
were developed through interactions with Claude Opus 5.5.
We also used AI to draft parts of its proof, including
supporting lemmas and the surrounding exposition.
We used AI to produce figures.
\end{itemize}

The authors take full responsibility for the content of
the paper.

\bibliographystyle{ACM-Reference-Format}
\bibliography{lit}

\appendix

\section{Extended Preliminaries}\label{sec:auxiliary}

This section fixes additional notation of the appendix and collects results from the literature that later proofs rely on.
Where we use a result in a slightly different form than stated in the literature, we include a short proof.
\subsection{Notation}\label{sec:notation}

\paragraph{Conventions.}
$\N=\{1,2,\dots\}$ and $[n]=\{1,\dots,n\}$.
We write $\ln$ for the natural and $\log_2$ for the binary logarithm; a plain $\log$ is the natural logarithm, and inside asymptotic notation its base does not matter.
Asymptotic notation refers to the horizon tending to infinity, with all other parameters, including $k$ and $b$, fixed, unless stated otherwise.
For a matrix $M$, $\norm{M}_{1\to2}$ and $\norm{M}_{1\to1}$ are its largest column $\ell_2$-norm and $\ell_1$-norm, $\norm{M}_{2\to\infty}$ is its largest row $\ell_2$-norm, $\norm{M}_F$ is its Frobenius norm, and $\norm{M}_*$ is its trace norm, the sum of its singular values.
We write $M_{t,:}$ for its $t$-th row and $M_{:,t}$ for its $t$-th column, and, as in \cref{sec:preliminaries-mf}, $[M]_n$ for its leading principal $n\times n$ submatrix and $M_{:n}$ for its first $n$ rows; $M_{:,:n}$ denotes its first $n$ columns.
The vector $e_t$ is the $t$-th unit vector, for $S\subseteq\N$, $\ind_S$ is the indicator vector of $S$, and $\ind[\cdot]$ is $1$ if its argument holds and $0$ otherwise.

\paragraph{Toeplitz matrices.}
For a sequence $(c_j)_{j\geq0}$, the \emph{LTToep} matrix with coefficients $c_j$ is the lower-triangular Toeplitz matrix with entries $c_{t-t'}$ for $t\geq t'$ and $0$ otherwise, finite or infinite.
Column $t$ of its $n\times n$ truncation has the entries $c_0,\dots,c_{n-t}$ below $t-1$ zeros.
Hence, if the coefficients are non-negative, the first column has the largest $\ell_1$-norm and $\ell_2$-norm, and the last row, with entries $c_{n-1},\dots,c_0$, has the largest $\ell_2$-norm:
\begin{equation}\label{eq:toeplitz-norms}
    \norm{C}_{1\to1}=\sum_{j<n}c_j,
    \qquad
    \norm{C}_{1\to2}^2=\norm{C}_{2\to\infty}^2=\sum_{j<n}c_j^2 .
\end{equation}
Products and inverses of LTToep matrices are LTToep, with the coefficients given by the products and the inverses of the generating functions $\sum_jc_jz^j$.

\paragraph{Error measures.}
Next to the mean squared error $\mathrm{MeanSE}_n$ of \cref{sec:problem-statement}, we use the \emph{maximum squared error}
\begin{equation*}
    \MaxSE_n(\mathcal M,x):=\max_{t\leq n}\mathbb E\bigl[(\mathcal M(x)-\Mcount x)_t^2\bigr]\geq\mathrm{MeanSE}_n(\mathcal M,x).
\end{equation*}
For the factorization mechanism of \cref{sec:preliminaries-mf}, with $z\sim\mathcal N(0,\sigma^2\Delta^2I)$ and $\Delta=\sens_{k,b}(R)$, it is $\sigma^2\norm{L_{:n}}_{2\to\infty}^2\sens_{k,b}(R)^2$, and analogously to $\RMSE_n(L,R)$, we omit $\sigma$ and use the normalized error
\begin{equation*}
    \RMaxSE_n(L,R):=\norm{L_{:n}}_{2\to\infty}\,\sens_{k,b}(R)\;\geq\;\RMSE_n(L,R).
\end{equation*}
Both are invariant under rescaling $(L,R)\mapsto(cL,R/c)$, and both refer to the participation parameters $(k,b)$ in force, with $k=1$ for single participation.
For infinite factorizations, $L_{:n}$ are the first $n$ rows of $L$.

\paragraph{Participation and sensitivity.}
A stream is a sequence $x=(x_t)_{t\in\N}$ of reals, or a finite prefix of one.
We formalize the $b$-min-separated participation of \cref{sec:problem-statement} as follows.
Two streams $x,x'$ are \emph{$(k,b)$-neighbors}, written $x\simeq_{k,b}x'$, if $x-x'$ is supported on a set $\mathcal P\subseteq\N$ of \emph{participations} with $\lvert\mathcal P\rvert\leq k$, $\lvert t-t'\rvert\geq b$ for all distinct $t,t'\in\mathcal P$, and $\lvert x_t-x'_t\rvert\leq1$ for all $t$.
We call such a set $\mathcal P$ \emph{admissible}.
The sensitivity of a matrix $M$ with columns indexed by time is, as before, $\sens_{k,b}(M)=\sup_{x\simeq_{k,b}x'}\norm{M(x-x')}_2$, and we set $\sens_{0,b}(M):=0$.
\emph{Single participation} is the case $k=1$, in which $x-x'=\delta e_t$ with $\lvert\delta\rvert\leq1$, so that
\begin{equation*}
    \sens(M):=\sens_{1,b}(M)=\norm{M}_{1\to2}
    \qquad\text{for every }b.
\end{equation*}
The sensitivity $\sens_{m,b}(M)$ is non-decreasing in $m$.
For infinite matrices whose inner index sets are not aligned with time, we use this definition directly; for infinite lower-triangular matrices, it coincides with $\sup_n\sens_{k,b}([M]_n)$.
An interval of $n$ steps contains at most $\lceil n/b\rceil$ participations, since $m$ participations that are pairwise at least $b$ apart span at least $(m-1)b+1$ steps.
In particular, $\sens_{m,b}(M)=\sens_{\lceil n/b\rceil,b}(M)$ for every $m\geq\lceil n/b\rceil$ and every matrix $M$ with $n$ columns.

\subsection{The Gaussian Mechanism}

\begin{lemma}[Gaussian mechanism~\cite{bun2016concentrated,dong2022gaussian}]\label{lem:gauss}
    Let $\sens_{k,b}(R)\leq1$ and $\sigma>0$.
    Then $\mathcal M(x):=L(Rx+z)$ with $z\sim\mathcal N(0,\sigma^2I)$ satisfies every privacy guarantee of the Gaussian mechanism with noise multiplier $\sigma$ on a query of sensitivity $1$ under $(k,b)$-participation, e.g., $\frac1{2\sigma^2}$-zCDP~\cite{bun2016concentrated} and $\frac1\sigma$-GDP~\cite{dong2022gaussian}.
    We say that $\mathcal M$ is \emph{private with noise multiplier $\sigma$} under $(k,b)$-participation.
\end{lemma}
\begin{proof}
    For $(k,b)$-neighbors $x\simeq_{k,b}x'$, $Rx+z$ and $Rx'+z$ are Gaussians with the same covariance whose means are at distance $\norm{R(x-x')}_2\leq1$, which is the Gaussian mechanism on a query of sensitivity at most $1$.
    Releasing $L(Rx+z)$ is post-processing.
\end{proof}

\subsection{A Lower Bound for Counting}

\begin{lemma}[Henzinger et al. ~\cite{henzinger2023almost}]\label{lem:counting-lower}
    For every $n\in\N$, $\norm{[\Mcount]_n}_*\geq\frac{n\ln n}{\pi}$.
    Hence, for every factorization $LR=[\Mcount]_n$ of finite inner dimension,
    \begin{equation*}
        \norm{L}_{2\to\infty}\norm{R}_{1\to2}\;\geq\;\tfrac1{\sqrt n}\norm{L}_F\norm{R}_{1\to2}\;\geq\;\frac{\ln n}{\pi}.
    \end{equation*}
    That is, $\RMaxSE_n(L,R)\geq\RMSE_n(L,R)\geq\frac{\ln n}{\pi}$ under single participation.
\end{lemma}
The bound also applies to bounded mechanisms of a horizon $n\geq T$ and to unbounded mechanisms, at every horizon $T$.
If $LR=[\Mcount]_n$ with $n\geq T$, or $LR=\Mcount$ with a row-finite $L$, then $L_{:T}R_{:,:T}=[\Mcount]_T$, since $\Mcount$ is lower-triangular.
Restricting the inner dimension to the finitely many coordinates on which $L_{:T}$ is nonzero, this is a finite factorization, and its columns are restrictions of those of $R$, so $\RMSE_T(L,R)\geq\frac{\ln T}{\pi}$ under single participation.

\subsection{Sensitivity under \texorpdfstring{$b$}{b}-Min-Separation}

\paragraph{Random signs.}
The following bound uses that the neighboring relation allows changes of either sign; it is a variant of the probabilistic argument in~\cite[Lemma~6]{kalinin2025back}, which uses random subsets instead of random signs.
\begin{lemma}[Random signs]\label{lem:sign-avg}
    Let $R$ be a matrix with columns indexed by time, and let $\mathcal P$ be an admissible set of at most $k$ participations.
    Then $\sum_{t\in\mathcal P}\norm{R_{:,t}}_2^2\leq\sens_{k,b}(R)^2$.
    In particular, for $T\leq kb$ and $m:=\lceil T/b\rceil$,
    \begin{equation*}
        \norm{R_{:,:T}}_F^2\leq\min\{b,T\}\,\sens_{m,b}(R_{:,:T})^2 .
    \end{equation*}
\end{lemma}
\begin{proof}
    For independent uniform signs $\epsilon_t\in\{\pm1\}$, $u:=\sum_{t\in\mathcal P}\epsilon_te_t$ is the difference of two $(k,b)$-neighbors, and the cross terms vanish in expectation:
    $\sum_{t\in\mathcal P}\norm{R_{:,t}}_2^2=\mathbb E\norm{Ru}_2^2\leq\sens_{k,b}(R)^2$.
    For the second claim, the sets $\{q,q+b,q+2b,\dots\}\cap[1,T]$, $q\in[\min\{b,T\}]$, partition $[1,T]$ into admissible sets of at most $m$ participations; apply the first claim to each and sum.
\end{proof}

\paragraph{Monotone Toeplitz matrices.}
For LTToep matrices with non-negative, non-increasing coefficients, the worst case of the sensitivity is known exactly, and it admits a convenient upper bound.
\begin{lemma}[{\cite[Theorem~2]{kalinin2024}}]\label{lem:toeplitz-sens}
    Let $C$ be an $n\times n$ LTToep matrix with coefficients $c_0\geq c_1\geq\dots\geq c_{n-1}\geq0$, with columns $C_{:,t}$.
    For every $m\in\N$ with $(m-1)b<n$,
    \begin{equation*}
        \sens_{m,b}(C)=\Bigl\lVert\sum_{i=0}^{m-1}C_{:,1+ib}\Bigr\rVert_2,
    \end{equation*}
    and $\sens_{m,b}(C)=\sens_{\lceil n/b\rceil,b}(C)$ for $m\geq\lceil n/b\rceil$.
\end{lemma}
This is \cref{thm:b-sensitivity} with $m$ in place of $k$; the condition $(m-1)b<n$ says that all $m$ participations fit into $[1,n]$.

\begin{lemma}[{\cite[Lemma~1]{kalinin2026beyond}}]\label{lem:op-norms}
    Let $C$ be an $n\times n$ LTToep matrix with coefficients $c_0\geq c_1\geq\dots\geq c_{n-1}\geq0$.
    For every $m\in\N$ with $(m-1)b<n$,
    \begin{equation*}
        \sens_{m,b}(C)^2\leq m\norm{C}_{1\to2}^2+\frac mb\norm{C}_{1\to1}^2 .
    \end{equation*}
\end{lemma}
The lemma is stated for $m\leq n/b$ in~\cite{kalinin2026beyond}, but its proof only uses $(m-1)b\leq n-1$, i.e., that all $m$ participations fit into $[1,n]$.
The bound is linear in $m$: the cost of a participation, $\sens_{m,b}(C)^2/m$, is at most $\norm{C}_{1\to2}^2+\norm{C}_{1\to1}^2/b$, uniformly in $m$.

\subsection{Square-Root and Banded Inverse Square-Root Factorizations}

\paragraph{The square root.}
Let $r_j:=\binom{2j}{j}4^{-j}=\lvert\binom{-1/2}{j}\rvert$, the coefficients of $(1-z)^{-1/2}=\sum_jr_jz^j$.
Since $((1-z)^{-1/2})^2=(1-z)^{-1}$, the LTToep matrix with coefficients $r_j$ is the square root of $\Mcount$, and its $n\times n$ truncation is the square root of $[\Mcount]_n$~\cite{fichtenberger2022constant,henzinger2023almost}.
These are the coefficients $r_j$ in the proof of \cref{thm:banded_inverse_square_root_comparison}.
\begin{lemma}[Square-root coefficients]\label{lem:sqrt-coef}
    \leavevmode
    \begin{enumerate}[label=(\alph*)]
        \item $r_0=1$ and $r_{j+1}/r_j=\frac{2j+1}{2j+2}$, so the coefficients are positive and non-increasing.
        \item $\frac1{\sqrt{\pi(j+1)}}\leq r_j\leq\frac1{\sqrt{\pi j}}$ for $j\geq1$~\cite[Lemma~2.1]{dvijotham2024efficient}.
        \item For every $p\in\N$, $\sum_{j<p}r_j\leq1+2\sqrt{p/\pi}$ and $\sum_{j<p}r_j^2\leq1+\frac{1+\ln p}\pi$.
    \end{enumerate}
\end{lemma}
\begin{proof}
    (a) follows from $\binom{2j+2}{j+1}=\binom{2j}{j}\frac{(2j+1)(2j+2)}{(j+1)^2}$.
    (c) follows from (b) and $\sum_{j=1}^{p-1}j^{-1/2}\leq2\sqrt{p-1}$ and $\sum_{j=1}^{p-1}j^{-1}\leq1+\ln p$.
\end{proof}

\begin{lemma}[Square-root factorization]\label{lem:sqrt}
    Let $C$ be the square root of $[\Mcount]_n$, so that $(C,C)$ is the \emph{square-root factorization} of $[\Mcount]_n$, and let $S_n:=\sum_{j<n}r_j^2$.
    \begin{enumerate}[label=(\alph*)]
        \item $\norm{C}_{1\to2}^2=\norm{C}_{2\to\infty}^2=S_n$, and $\norm{C}_{1\to1}\leq3\sqrt n$.
        \item The normalized truncation $(\sqrt{S_n}C,\,C/\sqrt{S_n})$ has $\norm{\sqrt{S_n}C}_{2\to\infty}^2=S_n^2$, i.e., $\RMaxSE_n=S_n$ under single participation, and
        \begin{equation*}
            \frac{\ln n}{\pi}\leq S_n\leq\frac{\ln n}{\pi}+1+\frac1\pi.
        \end{equation*}
    \end{enumerate}
\end{lemma}
\begin{proof}
    \textbf{(a).}
    The coefficients are non-negative, so by \eqref{eq:toeplitz-norms}, both squared norms are $S_n$, and $\norm{C}_{1\to1}=\sum_{j<n}r_j\leq1+2\sqrt{n/\pi}\leq3\sqrt n$ by \cref{lem:sqrt-coef}(c).

    \textbf{(b).}
    The first claim follows from~(a).
    The lower bound on $S_n$ is \cref{lem:counting-lower}, and the upper bound is \cref{lem:sqrt-coef}(c).
\end{proof}

\paragraph{The banded inverse square root (BISR)}
The BISR factorization $B^{(p)}C^{(p)}=\Mcount$ with bandwidth $p\in\N$~\cite{kalinin2025back} keeps only the first $p$ diagonals of the inverse of the square root: $(C^{(p)})^{-1}$ is the LTToep matrix whose coefficients are those of $(1-z)^{1/2}=1-\sum_{j\geq1}\frac{r_j}{2j-1}z^j$ for $j<p$ and $0$ for $j\geq p$, and $B^{(p)}:=\Mcount(C^{(p)})^{-1}$.
All three matrices are LTToep, so $[B^{(p)}]_n[C^{(p)}]_n=[\Mcount]_n$.
\begin{lemma}[BISR coefficients]\label{lem:bisr}
    Let $p\geq2$, and let $(c_j)_{j\geq0}$ and $(\beta_j)_{j\geq0}$ be the coefficients of $C^{(p)}$ and of $B^{(p)}$.
    \begin{enumerate}[label=(\alph*)]
        \item $c_j=r_j$ for $j<p$~\cite[Lemma~12]{kalinin2025back}.
        \item $c_0\geq c_1\geq\dots\geq0$~\cite[Lemmas~8 and~12]{kalinin2025back}.
        \item $c_j\leq r_p\bigl(1+\frac1{4p}\bigr)^{-(j-p)}$ for $j\geq p$~\cite[Lemma~12, with $\alpha=1$ and $\beta=0$]{kalinin2025back}.
        \item $\beta_j=r_j$ for $j<p$ and $\beta_j=r_{p-1}$ for $j\geq p$ (proof of \cref{thm:banded_inverse_square_root_comparison}; see also~\cite[Lemma~11]{kalinin2025back}).
    \end{enumerate}
\end{lemma}
For $p\geq n$, the truncations $[C^{(p)}]_n=[B^{(p)}]_n$ are the square root of $[\Mcount]_n$, by~(a) and~(d).

\begin{corollary}[Norms of the BISR factors]\label{cor:bisr-norms}
    Let $n\geq p\geq2$, $C:=[C^{(p)}]_n$ and $B:=[B^{(p)}]_n$. Then
    \begin{equation*}
        \norm{C}_{1\to2}^2\leq1+\frac{6+\ln p}\pi,
        \qquad
        \norm{C}_{1\to1}\leq5\sqrt p,
        \qquad
        \norm{B}_{2\to\infty}^2\leq1+\frac{1+\ln p}\pi+\frac{n}{\pi(p-1)}.
    \end{equation*}
\end{corollary}
\begin{proof}
    All coefficients are non-negative, so \eqref{eq:toeplitz-norms} applies.
    Let $\gamma:=(1+\frac1{4p})^{-1}$, so that $\frac1{1-\gamma}=4p+1$, and note $r_p\leq1/\sqrt{\pi p}$ by \cref{lem:sqrt-coef}(b).
    By \cref{lem:bisr}(a) and~(c) and \cref{lem:sqrt-coef}(c),
    \begin{equation*}
        \norm{C}_{1\to2}^2\leq\sum_{j<p}r_j^2+r_p^2\sum_{i\geq0}\gamma^{2i}\leq1+\frac{1+\ln p}\pi+\frac{4p+1}{\pi p},
    \end{equation*}
    using $1-\gamma^2\geq1-\gamma$, and $\frac{4p+1}{p}\leq5$.
    Likewise, $\norm{C}_{1\to1}\leq\sum_{j<p}r_j+r_p\sum_{i\geq0}\gamma^i\leq1+2\sqrt{p/\pi}+\frac{4p+1}{\sqrt{\pi p}}\leq1+7\sqrt{p/\pi}\leq5\sqrt p$.
    By \cref{lem:bisr}(d), $\norm{B}_{2\to\infty}^2=\sum_{j<p}r_j^2+(n-p)r_{p-1}^2$, and $r_{p-1}^2\leq\frac1{\pi(p-1)}$.
\end{proof}

\begin{theorem}[{\cite[Theorem~3 and Corollary~1]{kalinin2025back}}]\label{thm:bisr-optimal}
    Let $n,b\in\N$ and $m:=\lceil n/b\rceil$.
    Under $(m,b)$-participation, every factorization $LR=[\Mcount]_n$ has $\RMSE_n(L,R)=\Omega(\sqrt m\log n+m)$, and the BISR factorization with a bandwidth $p=O(b\log b)$ attains $\RMSE_n=O(\sqrt m\log n+m)$.
\end{theorem}

\section{Infinite Lower Triangular Toeplitz Factorizations}

\frobeniusnormlemma*
\begin{proof}
Let $\ell_j$ be the coefficients on the $j$th diagonal of $L$, or equivalently, the $j$th Taylor coefficient of the generating function of $L$, which is 
\begin{equation}
    \frac{1}{(1-z)f(z)}
    =
    \frac{1}{\sqrt{1-z}}
    \left(
        \frac{1}{z}\log\left(\frac{1}{1-z}\right)
    \right)^{-\gamma}
    \left(\frac{2}{z}\log\left(\frac{1}{z}\log\frac{1}{1-z}\right)\right)^{-\delta}.
\end{equation}
The asymptotics for such $\ell_j$ is known; see \citet[Theorem~3B]{flajolet1990singularity}:
\begin{equation}
    \ell_j
    =
    \frac{2^{-\delta}(\log j)^{-\gamma}(\log\log j)^{-\delta}}{\sqrt{\pi j}}(1+o(1)).
\end{equation}
Each $\ell_j$ occurs $n-j$ times in $[L]_n$. Therefore,
\begin{equation} \label{eq_L_F_intermediate}
    \|[L]_n\|_F^2
    =
    \sum_{j=0}^{n-1}(n-j)\ell_j^2
    =
    n\sum_{j=0}^{n-1}\ell_j^2
    -
    \sum_{j=0}^{n-1}j\ell_j^2.
\end{equation}
The coefficient asymptotics and a comparison with the corresponding integrals give
\begin{equation}
    \sum_{j=0}^{n-1}\ell_j^2
    =
    \frac{2^{-2\delta}}{\pi}
    \int_3^n \frac{(\log x)^{-2\gamma}(\log\log x)^{-2\delta}}{x}\,dx\,(1+o(1))
    =
    \frac{2^{-2\delta}(\log n)^{1-2\gamma}(\log\log n)^{-2\delta}}
    {(1-2\gamma)\pi}(1+o(1))
\end{equation}
and
\begin{equation}
    \sum_{j=0}^{n-1}j\ell_j^2
    =
    \frac{2^{-2\delta}}{\pi}\int_3^n (\log x)^{-2\gamma}(\log\log x)^{-2\delta}\,dx\,(1+o(1))
    =
    \frac{2^{-2\delta}n(\log n)^{-2\gamma}(\log\log n)^{-2\delta}}{\pi}(1+o(1)).
\end{equation}
Observe that in \cref{eq_L_F_intermediate}, the first term on the right-hand side dominates. Taking the square root of the expression proves the claim.
\end{proof}

\lemeventualmonotonicity*
\begin{proof}
The coefficient of $z^j$ in the series of $(1-z)f(z)$ is $a_j-a_{j-1}$ for $j\geq1$. Multiplication by $1-z$ changes the power of $1-z$ in \cref{eq_iterated_log_function} from $-1/2$ to $1/2$. Then we still apply the formula of \citet[Theorem~3B]{flajolet1990singularity} and get
\begin{equation}
    [z^j](1-z)f(z)\sim
    \frac{2^\delta}{\Gamma(-1/2)}j^{-3/2}(\ln j)^\gamma(\ln\ln j)^\delta .
\end{equation}
Since $\Gamma(-1/2)=-2\sqrt\pi$, the differences $a_j-a_{j-1}$ are eventually negative. By \cref{eq_coefficient_asymptotic}, the coefficients themselves are eventually positive.
\end{proof}

\rmsetheorem*
\begin{proof}
Squaring \cref{eq_coefficient_asymptotic} and comparing the sum with an integral gives
\begin{equation}
    A(m)\sim\frac{2^{2\delta}}{\pi}
    \int_{\ln m}^\infty t^{2\gamma}(\ln t)^{2\delta}\,dt .
\end{equation}
For $2\gamma<-1$, the integral is asymptotic to $(\ln m)^{2\gamma+1}(\ln\ln m)^{2\delta}/(-2\gamma-1)$. For $2\gamma=-1$, we can substitute $s=\ln t$ and take the integral exactly. This gives \cref{eq:column-tail}.

\emph{Inner products of columns.}
Define $q_m=\sum_{j\geq0}a_j a_{j+m}$ as the inner product of columns at a fixed distance $m$ apart, and define $\bar q_m$ in the same way using the monotone envelope $\bar a_j=\max_{i\geq j}|a_i|$. We claim that
\begin{equation}
    q_m\sim\bar q_m\sim A(m).
    \label{eq:coefficient_autocorrelation}
\end{equation}
By \cref{lem_eventual_monotonicity}, $\bar a_j=a_j$ beyond a fixed index. Split the sums at $N=\lceil m\ln m\rceil$. For $j\geq N$, we have $j+m=j(1+O(1/\ln m))$, so \cref{eq_coefficient_asymptotic} gives $a_{j+m}/a_j=1+o(1)$ uniformly there. Thus the tail of each sum is asymptotic to $A(N)\sim A(m)$ by \cref{eq:column-tail}.

For $j<N$, the absolute contribution to either sum is at most $\bar a_m\sum_{j<N}\bar a_j$. A comparison with an integral in \cref{eq_coefficient_asymptotic} gives $\sum_{j<N}\bar a_j=O(\sqrt N(\ln N)^\gamma(\ln\ln N)^\delta)$. This contribution is therefore $O((\ln m)^{2\gamma+1/2}(\ln\ln m)^{2\delta})$, which is $o(A(m))$ in both cases of \cref{eq:column-tail}. This proves \cref{eq:coefficient_autocorrelation}.

\emph{From column inner products to sensitivity.}
The squared sensitivity is the supremum of $\|R(x - x')\|_2^2$ over neighboring streams $x, x'$. Suppose the streams differ at steps $t_1 < \cdots < t_s$, and write $u_i = x_{t_i} - x'_{t_i}$. There are at most $k$ such steps, consecutive steps are at least $b$ apart, and $|u_i| \leq 1$. The change $R(x - x')$ is the sum of the columns $R_{:, t_i}$ with weights $u_i$. Each column has squared norm $\|R_{:, 1}\|_2^2$, and the inner product of columns $t_i$ and $t_j$ is $q_{t_j - t_i}$ for $i < j$. Expanding the squared norm gives
\begin{equation}
    \|R(x - x')\|_2^2
    = \|R_{:, 1}\|_2^2 \sum_{i=1}^s u_i^2
      + 2 \sum_{1 \leq i < j \leq s} u_i u_j\, q_{t_j - t_i}.
\end{equation}

For a lower bound, take a change of $+1$ at each of the $k$ steps $1, 1 + b, \ldots, 1 + (k - 1)b$. The first sum contributes $k \|R_{:, 1}\|_2^2$. For each $1 \leq h < k$, exactly $k - h$ pairs of these steps are at distance $hb$, and each pair contributes $2 q_{hb}$.

For an upper bound, consider any allowed steps and changes. The first sum contributes at most $k \|R_{:, 1}\|_2^2$. Two steps $t_i$ and $t_{i + h}$ are separated by $h$ gaps of at least $b$ steps each, so $t_{i + h} - t_i \geq hb$. By the definition of the envelope, $|q_m| \leq \bar q_m$ for every $m$. Also $\bar q_m = \sum_{j \geq 0} \bar a_j \bar a_{j + m}$ is non-increasing in $m$, since the coefficients $\bar a_j$ are nonnegative and non-increasing. Thus each pair $(t_i, t_{i + h})$ contributes at most $2 \bar q_{hb}$, and there are at most $k - h$ such pairs. For vector changes with $\|u_i\|_2 \leq 1$, the diagonal terms contain $\|u_i\|_2^2$ and the pair terms contain $\langle u_i, u_j\rangle$. Both are at most one in absolute value by the Cauchy-Schwarz inequality. Choosing the same unit vector at all $k$ steps gives the same lower bound. Taking the supremum and combining the two bounds gives
\begin{equation}
    2 \sum_{h=1}^{k - 1} (k - h) q_{hb}
    \leq \sens_{k, b}(R)^2 - k \|R_{:, 1}\|_2^2
    \leq 2 \sum_{h=1}^{k - 1} (k - h) \bar q_{hb}.
    \label{eq:sensitivity-pair-bounds}
\end{equation}

We now show that replacing every $q_{hb}$ and $\bar q_{hb}$ in \cref{eq:sensitivity-pair-bounds} by $A(kb)$ yields a total error of $o(k^2 A(kb))$ in each sum. For small $h$, the distance $hb$ can stay bounded even as $kb \to \infty$. We can use a constant bound on each inner product if there are few enough such pairs. Consider first the indices $h < k A(kb)^2$. There are at most $k A(kb)^2$ such indices, and each has weight $2(k - h) \leq 2k$. Since $|q_{hb}| \leq \bar q_{hb} \leq \bar q_0$, the error per inner product is at most $\bar q_0 + A(kb)$. The total error on these indices is therefore $O(k^2 A(kb)^2)$, which is $o(k^2 A(kb))$ because $A(kb) \to 0$.

For the remaining indices, $kb\,A(kb)^2 \leq hb \leq kb$. To compare $A(hb)$ with $A(kb)$, observe that
\begin{equation}
    1 + \frac{2 \ln A(kb)}{\ln(kb)}
    \leq \frac{\ln(hb)}{\ln(kb)} \leq 1 .
\end{equation}
In both cases of \cref{eq:column-tail}, $|\ln A(kb)| = O(\ln \ln(kb))$, so the lower bound tends to one. Thus $\ln(hb) = (1 + o(1))\ln(kb)$ uniformly over this range of $h$. Taking logarithms gives $\ln \ln(hb) = \ln \ln(kb) + o(1)$ as well. The powers of $\ln(hb)$ and $\ln \ln(hb)$ in \cref{eq:column-tail} therefore give $A(hb)/A(kb) \to 1$ uniformly. Moreover, the lower bound $kb\,A(kb)^2$ on the distance tends to infinity, so \cref{eq:coefficient_autocorrelation} applies uniformly. It follows that replacing either $q_{hb}$ or $\bar q_{hb}$ by $A(kb)$ yields an error of $o(A(kb))$ per inner product throughout this range. The sum of the weights over all indices is $2 \sum_{h=1}^{k - 1} (k - h) = k(k - 1)$, so the total error on the remaining indices is $o(k^2 A(kb))$.

Both sums in \cref{eq:sensitivity-pair-bounds} therefore equal $k(k - 1)A(kb) + o(k^2 A(kb))$. Adding back the contribution from the individual columns gives
\begin{equation}
    \sens_{k, b}(R)^2
    = k \|R_{:, 1}\|_2^2 + k(k - 1)A(kb) + o(k^2 A(kb)).
\end{equation}
Replacing $k(k - 1)$ by $k^2$ adds $k A(kb) = o(k)$. Since $a_0 = 1$, we have $k \|R_{:, 1}\|_2^2 \geq k$. Thus the change is negligible compared with the contribution from the individual columns, even when $k$ stays bounded. This proves \cref{eq:sensitivity_asymptotic}. Finally, \cref{eq:rmse} expresses the RMSE as the product of $\sens_{k, b}(R)$ and $\|[L]_n\|_F/\sqrt n$. Taking the square root in \cref{eq:sensitivity_asymptotic} and substituting the estimate for $\|[L]_n\|_F/\sqrt n$ from \cref{lem_L_F} proves the theorem.
\end{proof}

\lemexactJZero*
\begin{proof}
The inequalities $a_1\leq a_0$ and $a_2\leq a_1$ are necessary for monotonicity. To prove they are sufficient, assume both hold. For now, we will assume \cref{eq_exact_J0_region} and show at the end that it holds if and only if $a_1\leq a_0$ and $a_2\leq a_1$. Denote $\alpha=-\gamma\in[1/2,3/2]$ and let $\delta_-(\alpha) = \frac{13 + 60\alpha - \sqrt{3769 + 360\alpha}}{50}$ be the lower endpoint of the interval in \cref{eq_exact_J0_region}.

\textbf{Express $a_j$ through integrals.}
Recall that $a_j$ are the Taylor series coefficients of the function 
\begin{equation}
    f(z)
    =\frac{1}{\sqrt{1-z}}
    \left(\frac{1}{z}\log\frac{1}{1-z}\right)^\gamma
    \left(\frac{2}{z}\log\left(\frac{1}{z}\log\frac{1}{1-z}\right)\right)^\delta,
\end{equation}
which we will treat as a complex function. Then we can express $a_j$ through contour integrals using Cauchy's formula. 

We have a square root, logarithms, and fractional powers in the expression, so we will need a branch cut to make the function well-defined. We will argue that $f$ is analytic on $\mathbb{C} \setminus [1, \infty)$.
Let us denote
\begin{equation}
    A(z)=\frac{1}{z}\log\frac{1}{1-z},\qquad
    B(z)=\frac{2}{z}\log A(z), \qquad \text{so} \quad 
    f(z) = 
    \frac{1}{\sqrt{1-z}}
    A(z)^\gamma
    B(z)^\delta
\end{equation}
with the convention $A(0)=B(0)=1$. The branch cut $\mathbb{C} \setminus [1, \infty)$ works as a principal branch cut for the square root in $\frac{1}{\sqrt{1-z}}$ and for the logarithm in $A(z)$. 
It remains to show that the same branch cut is enough to have $B(z)$ well-defined. 
One can observe that $A(.)$ maps $\mathbb{C}\setminus[1,\infty)$ into a subset of $\mathbb{C}\setminus (-\infty, 0]$, which corresponds to the principal branch cuts of logarithm and fractional powers. Therefore, $\log A(z)$ and $A(z)^\gamma$ are analytic on $\mathbb{C}\setminus[1,\infty)$. Finally, with this branch cut, $B(z)$ is never in $(-\infty, 0]$, so we also have the principal branch for the fractional power $B(z)^\delta$.

Now we can use Cauchy's formula with the integration contour $C$ from \cref{fig_contour} to express $a_j$:
\begin{equation}
    a_j = \frac{1}{2 \pi i} \oint_C \frac{f(z)}{z^{j+1}} dz.
\end{equation}

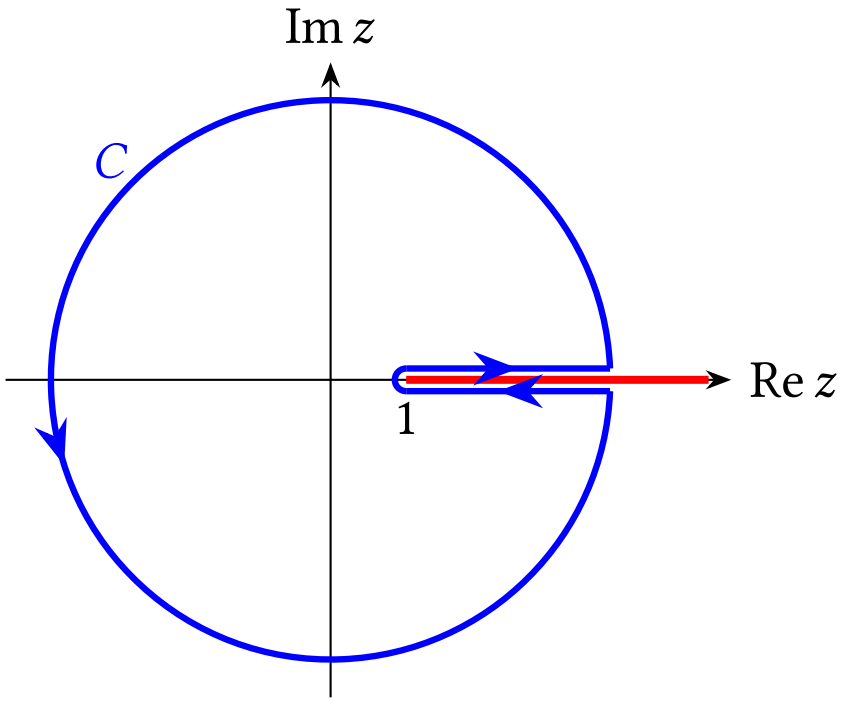
\begin{figure}[h]
        \centering
        \begin{tikzpicture}[
        scale=0.5,
    >=Stealth,
    contour/.style={
        blue,
        very thick,
        postaction={decorate},
        decoration={
            markings,
            mark=at position 0.55 with {\arrow{Stealth}}
        }
    }
]

\def\R{3.7}      
\def\eps{0.15}   
\def\rho{0.15}   

\pgfmathsetmacro{\alpha}{asin(\eps/\R)}
\pgfmathsetmacro{\beta}{asin(\eps/\rho)}
\pgfmathsetmacro{\xout}{sqrt(\R*\R-\eps*\eps)}
\pgfmathsetmacro{\xin}{1+sqrt(\rho*\rho-\eps*\eps)}

\draw[->,thin] (-4.3,0) -- (5.3,0)
    node[right] {$\operatorname{Re} z$};
\draw[->,thin] (0,-4.2) -- (0,4.2)
    node[above] {$\operatorname{Im} z$};

\draw[red,line width=1.5pt]
    (1,0) -- (5.0,0);

\node at (1,-0.5) {$1$};

\draw[contour]
    (\xin,\eps) -- (\xout,\eps);

\draw[contour]
    ({\R*cos(\alpha)},{\R*sin(\alpha)})
    arc[
        start angle=\alpha,
        end angle={360-\alpha},
        radius=\R
    ];

\draw[contour]
    (\xout,-\eps) -- (\xin,-\eps);

\draw[{
        blue,
        very thick,
    }]
    (\xin,-\eps)
    arc[
        start angle={-\beta},
        end angle={-360+\beta},
        radius=\rho
    ];
\node[blue] at (-2.9,2.9) {$C$};

\end{tikzpicture}
\caption{The integration contour (blue) and the branch cut (red).}
\label{fig_contour}
\end{figure}

We observe that, for $j \geq 1$, the integrals over the large circle and the small circle around $1$ in the contour both tend to zero as the big radius goes to infinity, and the small radius goes to zero.
Near $z=1$ we have $f(z)=O(|1-z|^{-1/2})$, so the integral over the small circle of radius $r$ is of order $\sqrt{r} \to 0$. As $|z|\to\infty$, both $|A(z)|$ and $|B(z)|$ are of order $(\log|z|)/|z|$, so
\begin{equation}
    f(z)=O\left(|z|^{\alpha-\delta-1/2}(\log|z|)^{\delta-\alpha}\right),
\end{equation}
which makes the integral over the big circle of order $R^{\alpha-\delta-j-1/2}(\log R)^{\delta-\alpha}$, where $R$ is the radius of the big circle. Recall that we have $1/2 \leq \alpha \leq 3/2$, $\delta \geq \delta_-(\alpha)$, and $j \geq 1$. One can check that $\delta_-(\alpha) > \alpha - 1$. Then the power in the expression $R^{\alpha-\delta-j-1/2}$ is negative, so the integral over the big circle also vanishes.

For $j \geq 1$, we now have 
\begin{equation}
    a_j = \frac{1}{2 \pi i} \left( \int_1^\infty \frac{f(x + 0 i)}{x^{j+1}} dx - \int_1^\infty \frac{f(x - 0 i)}{x^{j+1}} dx \right).
\end{equation}
One can verify that $f(x - 0 i) = \overline{f(x + 0 i)}$. Therefore, we have
\begin{equation}
    a_j=\int_1^\infty x^{-j-1}\rho(x)\,dx,\qquad \text{where} \quad
    \rho(x)=\frac{1}{\pi}\im f(x+i0),\qquad j\geq1.
    \label{eq_J0_moments}
\end{equation}

\textbf{The fact that $\rho(x)$ changes sign at most once from positive to negative is enough.}
Suppose $\rho$ is positive near $1$ and changes sign at most once. Let $d_n=a_n-a_{n+1}$ for $n\geq1$. We need to prove that all $d_n \geq 0$. Recall that we have $d_0 \geq 0$ and $d_1\geq0$ by assumption. If $\rho(x)$ is always nonnegative, then \cref{eq_J0_moments} gives $d_n>0$ for every $n \geq 1$, and we are done.

Otherwise, let $c \in (1, \infty)$ be the point where $\rho$ changes sign. Then we have 
\begin{equation}
\begin{split}
    d_n &=
    \int_1^{c} \underbrace{ x^{-n-1}(1-x^{-1})\rho(x)}_{\scriptstyle \ge \frac{1}{c^{n-1}} x^{-2}(1-x^{-1})\rho(x) }\,dx
    -
    \int_{c}^\infty \underbrace{ x^{-n-1}(1-x^{-1})|\rho(x)|}_{\scriptstyle \leq \frac{1}{c^{n-1}} x^{-2}(1-x^{-1})|\rho(x)| }\,dx \\
    &\geq \frac{1}{c^{n-1}} \left(
    \int_1^{c} x^{-2}(1-x^{-1})\rho(x)\,dx
    -
    \int_{c}^\infty x^{-2}(1-x^{-1})|\rho(x)|\,dx \right) \\
    &\ge \frac{d_1}{c^{n-1}} \geq 0,
\end{split}
\label{eq_J0_difference_split}
\end{equation}
as claimed.

\textbf{Indeed $\rho(x)$ changes sign at most once from positive to negative.}
It remains to show that $\rho(x)$ is positive near $x=1$ and can change sign at most once. Let the argument of the complex number $f(x + i0)$ be $\pi/2+\psi$: then $\rho(x)$ has the same sign as $\cos\psi$. We will show that $\psi$ stays in $(-\pi/2,\pi/2)$ up to $x=2$ and that if it leaves this interval later, it makes $\rho$ negative for all larger $x$.

For $x>1$, the argument of $1-z$ tends to $-\pi$ as $z$ approaches $x$ from above. Thus $A(x+i0)=(-\log(x-1)+i\pi)/x$. Then $\log A(x+i0)=u+i\theta$, where
\begin{equation}
    u=\frac12\log\bigl(\log^2(x-1)+\pi^2\bigr)-\log x,\qquad
    \theta=\frac{\pi}{2}+\arctan\frac{\log(x-1)}{\pi}.
\end{equation}
By the definition of $B$, we then have $B(x+i0)=2(u+i\theta)/x$, with argument $\phi=\pi/2-\arctan(u/\theta)$.

The factor $(1-z)^{-1/2}$ contributes a phase of $\pi/2$, so the phase of $f(x+i0)$ is $\pi/2+\psi$, where $\psi=-\alpha\theta+\delta\phi$. Recall that we defined $\rho(x)=\frac{1}{\pi}\im f(x+i0)$, so we have 
\begin{equation}
    \rho(x)
    = \frac{e^{-\alpha u}}{\pi\sqrt{x-1}}
      \left(\frac{2\sqrt{u^2+\theta^2}}{x}\right)^\delta \cos\psi.
\end{equation}
The factor in front of $\cos\psi$ is positive for $x>1$, so $\rho(x)$ has the same sign as $\cos\psi$.

The angles $\theta$ and $\phi$ depend only on $x$ and do not depend on the parameters $\gamma$ and $\delta$. We use the following bounds for $1<x\leq2$:
\begin{equation}
    \phi<\frac56\theta,\qquad
    \frac32\theta-\frac{103-\sqrt{4309}}{50}\phi<\frac{\pi}{2}.
    \label{eq_J0_angle_bounds_left}
\end{equation}
For $x\geq2$,
\begin{equation}
    1<\frac{d\phi}{d\theta}<\frac54,\qquad
    \frac{5\theta-\pi}{4}<\phi<\theta.
    \label{eq_J0_angle_bounds_right}
\end{equation}

These are inequalities for fixed one-dimensional functions, which admit elementary proofs. We include \cref{fig:angle-bounds} making these inequalities visual. Notice that in \cref{eq_J0_angle_bounds_right}, the right part follows by integrating the left part.

\begin{figure}[t]
    \centering
    \includegraphics[width=0.75\linewidth]{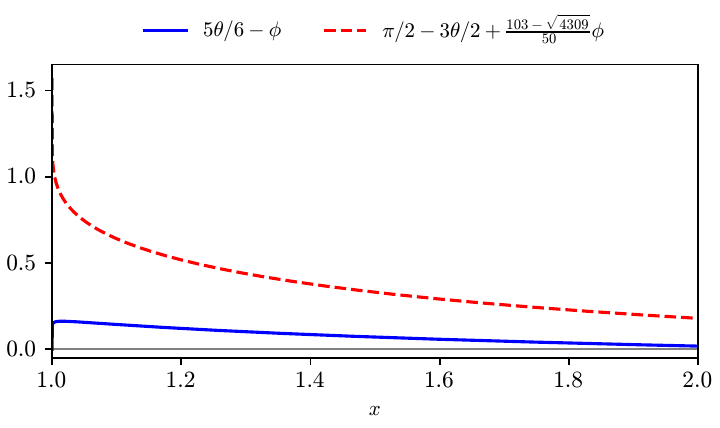}\par
    \includegraphics[width=0.75\linewidth]{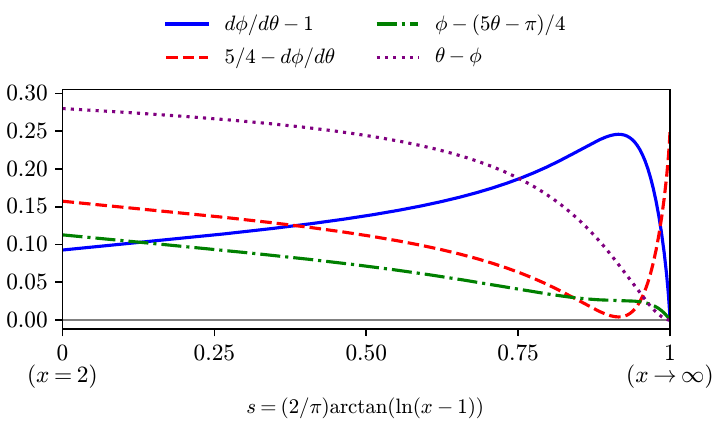}
    \caption{Plots illustrating \cref{eq_J0_angle_bounds_left} (top) and \cref{eq_J0_angle_bounds_right} (bottom). The plotted functions are positive, visually showing that the stated inequalities hold. In the bottom plot, the horizontal coordinate is $s = (2/\pi) \arctan(\ln(x - 1))$, which maps $[2, \infty)$ onto $[0, 1)$, so the entire range is visible.}
    \label{fig:angle-bounds}
\end{figure}

\emph{Positivity of $\rho(x)$ up to $x=2$.}
For $1<x\leq2$, the upper bound on $\delta$ and the left inequality $\phi<5\theta/6$ in \cref{eq_J0_angle_bounds_left} give $\psi<\theta\leq\pi/2$. For the lower bound, $\psi\geq-\alpha\theta+\delta_-(\alpha)\phi$. This last expression decreases with $\alpha$, since $\delta_-'(\alpha)<6/5$ and $\phi<5\theta/6$. At $\alpha=3/2$, it is greater than $-\pi/2$ by the right inequality in \cref{eq_J0_angle_bounds_left}. Thus $\rho(x)>0$ for $1<x\leq2$.

\emph{Possible sign changes of $\rho(x)$ after $x=2$.}
If $\delta<0$, the angle $\psi$ decreases for $x\geq2$. Indeed, $\theta$ increases with $x$, and $\phi$ increases with $\theta$ by the lower bound $1<d\phi/d\theta$ on the left of \cref{eq_J0_angle_bounds_right}. Since $\psi$ starts in $(-\pi/2,\pi/2)$ at $x=2$ and has limit $(\delta-\alpha)\pi>-\pi$, its cosine changes sign only if $\psi$ crosses $-\pi/2$, and that can happen at most once.

If $\delta\geq0$, then $\psi\geq-\alpha\theta>-3\pi/2$. The bound $\phi<\theta$ on the right of \cref{eq_J0_angle_bounds_right} gives $\psi<0$ when $\delta\leq\alpha$ and $\psi<(\delta-\alpha)\theta\leq(6+\alpha)\theta/5<3\pi/2$ when $\delta>\alpha$. The only possible zeros of $\cos\psi$ are therefore at $\psi=\pm\pi/2$.

At $\psi=\pi/2$ we must have $\delta>\alpha$, so the lower bound $1<d\phi/d\theta$ on the left of \cref{eq_J0_angle_bounds_right} gives $d\psi/d\theta=-\alpha+\delta\,d\phi/d\theta>0$. At $\psi=-\pi/2$, substituting $\delta=(\alpha\theta-\pi/2)/\phi$ gives
\begin{equation}
    \frac{d\psi}{d\theta}
    \leq\frac{(5/4)(\alpha\theta-\pi/2)-\alpha\phi}{\phi}
    <\frac{\pi(\alpha/4-5/8)}{\phi}<0.
\end{equation}
The first inequality uses the upper bound on $d\phi/d\theta$ on the left of \cref{eq_J0_angle_bounds_right}. The second uses the lower bound on $\phi$ on the right. Thus if $\psi$ leaves the interval $(-\pi/2,\pi/2)$, it does not come back. Therefore, $\rho$ is either positive throughout or positive up to a single sign change and negative afterwards.

\textbf{The final interval for $\delta$.}
A direct expansion of $f$ at zero gives $a_0=1$ and
\begin{equation}
    a_1=\frac{6-6\alpha+5\delta}{12},
    \qquad
    a_2-a_1=\frac{(-6\alpha+5\delta)^2+12\alpha-13\delta-36}{288}.
\end{equation}
The condition $a_1\leq a_0$ is a linear inequality on $\delta$ for a fixed $\alpha$ and gives 
\begin{equation}
    \delta\leq \frac{6}{5} (1+\alpha).
\end{equation}
The condition $a_2 \leq a_1$ is a quadratic inequality on $\delta$ for a fixed $\alpha$ and is equivalent to $\delta$ being between the two roots:
\begin{equation}
    \frac{13+60\alpha-\sqrt{3769+360\alpha}}{50}
    \leq \delta \leq
    \frac{13+60\alpha+\sqrt{3769+360\alpha}}{50}.
\end{equation}
Since $\frac{6}{5} (1+\alpha)$ always lies below the upper root for our range $1/2 \leq \alpha \leq 3/2$, we have
\begin{equation}
    \frac{13 + 60\alpha-\sqrt{3769+360\alpha}}{50}
    \leq\delta\leq\frac65(1-\gamma),
\end{equation}
as claimed.
\end{proof}

\lemexactJTwo*
\begin{proof}
At $\alpha = -\gamma = 1/2$, we have by direct expansion $288 a_2 = 25\delta^2 + 77\delta + 51$ and $288(a_2 - a_1) = 25\delta^2 - 43\delta - 21$, which is positive for every $\delta < -1/2$. Therefore, $J \geq 2$. 

Next, we show that if $J=2$, then we must have $-1 < \delta < -1/2$. Direct expansion to the third coefficient gives
\begin{equation}
    51840(a_3 - a_2) = 625\delta^3 + 150\delta^2 - 3034\delta - 1755.
    \label{eq:J2-first-coefficients}
\end{equation}
If $-2 \leq \delta \leq -1$, then $a_2 < 0$, since we have $288 a_2 = 25\delta^2 + 77\delta + 51 < 0$ on this range, and then $J \geq 3$. If $\delta \leq -2$, then it is straightforward to check that $a_3 < 0$, and then $J \geq 4$. Thus if $J = 2$, then we must have $-1 < \delta < -1/2$.

Suppose $-1 < \delta < -1/2$. We reuse some parts of the proof of the previous lemma. We still can express $a_j$ with contour integrals, and we still have \cref{eq_J0_moments}. In terms borrowed from the proof of \cref{lem_exact_J0}, we show that both angles $\theta$ and $\phi$ increase from $0$ to $\pi$. For $\theta$ this follows from its formula. On $1 < x \leq 2$, $\log^2(x - 1)$ decreases and $\log x$ increases, so $u$ decreases to $\log(\pi/2) > 0$. Thus $u/\theta$ decreases and $\phi = \pi/2 - \arctan(u/\theta)$ increases. On $x \geq 2$, \cref{eq_J0_angle_bounds_right} gives $d\phi/d\theta > 1$. 
In the limits, we have $u \to +\infty$ as $x$ approaches $1$ from above, and $u \to -\infty$ as $x \to \infty$ --- therefore the limit values for $\phi$ are indeed $0$ and $\pi$.

Since $\delta < 0$, the phase $\psi = -\theta/2 + \delta\phi$ decreases strictly from $0$ to $(\delta - 1/2)\pi \in (-3\pi/2, -\pi)$. Hence $\rho$, which has the sign of $\cos\psi$, changes sign exactly once, from positive to negative. Let $c > 1$ be the point where the sign change happens. We use \cref{eq_J0_difference_split}, which gives $a_n - a_{n + 1} > c^{2 - n}(a_2 - a_3)$ for every $n > 2$ (the difference is that now we bound $d_n$ through $d_2$ and not $d_1$). Since the coefficients $a_j$ are eventually positive by \cref{lem_eventual_monotonicity}, it follows that $J = 2$ exactly when $a_2 \geq a_3$ on this interval.

It remains to determine when $a_3 - a_2 \leq 0$. The right-hand side of \cref{eq:J2-first-coefficients} has negative derivative $1875\delta^2 + 300\delta - 3034$ on $(-1, -1/2)$. It is positive at $-0.6062$ and negative at $-0.6061$, so its unique root $\delta_*$ lies between these values. Thus $J = 2$ exactly for $\delta_* \leq \delta < -1/2$.
\end{proof}

\begin{lemma}[Numerical integration error bound]\label{lem:numerical-error}
    Fix $k, b, R$, and set $S = \ln(kb/2) + m$ for some $m > 0$. Define
    \begin{equation}
        \epsilon_S \coloneq \frac{1}{\pi}\int_0^{e^{-S}} |f(e^{i\theta})|^2 (Q_{k,b} - k^2)(\theta)~d\theta.
    \end{equation}
    Then $|\epsilon_S| \leq e^{-2m}k^2 \lVert f \rVert_2^2$.
\end{lemma}
\begin{proof}
    We begin by observing that $P_{k,b}(e^{i\theta})$ is a finite geometric series. Hence,
\begin{equation}
    P_{k,b}(e^{i\theta}) = \sum_{j=0}^{k-1} e^{ijb\theta} = \frac{1-e^{ikb\theta}}{1-e^{ib\theta}}.
\end{equation}
Then, since $|1-e^{ix}|^2 = (1-e^{-ix})(1-e^{ix}) = 2 - 2\cos x = 4 \sin^2(x/2)$, it follows that
\begin{equation}
    Q_{k,b}(\theta) = |P_{k,b}(e^{i\theta})|^2 = \left(\frac{\sin(kb\theta/2)}{\sin(b\theta/2)} \right)^2.
\end{equation}
Now, suppose that $\theta \leq 2/kb$, so that $kb\theta/2 \leq 1$. Since $\sin (x) \leq x$ for $x \geq 0$, we compute that
\begin{equation}
    \frac{Q_{k,b}(\theta)}{k^2} = \left( \frac{\sin(kb\theta/2)}{k\sin(b\theta/2)} \right)^2 \geq \left( \frac{\sin(kb\theta/2)}{kb\theta/2} \right)^2 \geq 1 - (kb\theta/2)^2,
\end{equation}
where the last inequality follows because $\sin(x) \geq x(1-x^2/6)$. Thus, $0 \geq Q_{k,b}(\theta) - k^2 \geq -k^2(kb\theta/2)^2$.

With our choice of $S$, we have $k^2(kb\theta/2)^2 \leq e^{-2m}k^2$ over $[0, e^{-S}]$, and hence 
\begin{equation}
    \left\lvert~\frac{1}{\pi}\int_{0}^{e^{-S}} |f(e^{i\theta})|^2 (Q_{k,b} - k^2) (\theta)~d\theta~\right\rvert \leq e^{-2m} \frac{k^2}{\pi}\int_0^{e^{-S}} |f(e^{i\theta})|^2~d\theta \leq e^{-2m} k^2 \lVert f \rVert_2^2,
\end{equation}
as desired.
\end{proof}

\bandedinversesquarerootcomparison*
\begin{proof}
We first find the sensitivity. For $N\geq kb$, the submatrix $[C^{(p)}]_N$ is exactly the $N\times N$ BISR matrix from \citet{kalinin2025back}, specialized to $\alpha=1$ and $\beta=0$. Indeed, inversion and taking the $[\;.\;]_N$-submatrix commute for lower-triangular Toeplitz matrices: $([C^{(p)}]_N)^{-1}=[(C^{(p)})^{-1}]_N$. The first $p$ diagonal coefficients of $C^{(p)}$ agree with those of the full square root and are therefore
\begin{equation}
    r_0=1,
    \qquad
    r_j
    =
    \frac{\binom{2j}{j}}{4^j}
    =
    \frac{1}{\sqrt{\pi j}}\left(1+O\left(\frac{1}{j}\right)\right),
    \qquad 1\leq j<p.
\end{equation}
Notice that $r_j$ in the formula above are positive for $0 \leq j < p$. Lemma~12 of \citet{kalinin2025back} shows that the remaining coefficients are non-negative, and their Lemma~8 shows that the entire sequence is non-increasing. Then, \cref{thm:b-sensitivity} is applicable. \Cref{fig:bisr_coefficient_profiles} illustrates the coefficient sequences for $(C^{(p)})^{-1}$, $C^{(p)}$, and $B^{(p)}$.

\begin{center}
    \begin{minipage}{\linewidth}
    \centering
    \includegraphics[width=\linewidth]{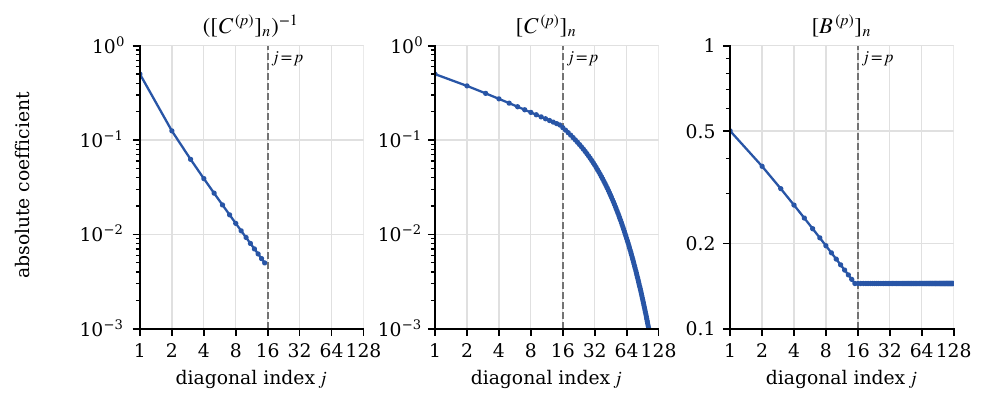}
    \captionof{figure}{Absolute values of the coefficients of the BISR matrices for $n=128$ and $p=16$. The coefficients in $(C^{(p)})^{-1}$ are zeros if the index of the diagonal is $j \geq p$. The coefficients of $C^{(p)}$ are positive and decreasing. The coefficients of $B^{(p)}$ after $j=p-1$ are constant.}
    \label{fig:bisr_coefficient_profiles}
    \end{minipage}
\end{center}

Moreover, \cref{thm:b-sensitivity} implies
\begin{equation}
    \sens_{k,b}(C^{(p)})^2
    =
    \lim_{N\to\infty}
    \sens_{k,b}([C^{(p)}]_N)^2.
\end{equation}
Equation~(79) in the proof of Theorem~4 of \citet{kalinin2025back} gives a bound for $\sens_{k,b}([C^{(p)}]_N)^2$ that does not depend on $N$. Therefore, for our infinite matrix, we also have
\begin{equation}
    \sens_{k,b}(C^{(p)})^2
    \leq
    k\left(2+\log p+\frac{54p}{b}\right).
\end{equation}

For a rough lower bound on the sensitivity, we can use
\begin{equation}
    \sens_{k,b}(C^{(p)})^2
    \geq
    k\|C^{(p)}_{:,1}\|_2^2
    \geq
    k\sum_{j=0}^{p-1}r_j^2
    =
    \Theta(k\log p).
\end{equation}
Here, we have used that the inner products between the columns of $C^{(p)}$ are non-negative.

Now let us analyze $\frac{1}{n}\|[B^{(p)}]_n\|_F^2$. Let $d_j$ be the $j$th diagonal coefficient of $(C^{(p)})^{-1}$. Recall the formula for $d_j$ given by \cref{eq:inverse_square_root_generating_function}. From it, one can verify that $d_0=1$, $d_j=0$ for $j\geq p$, and, for $1\leq j<p$,
\begin{equation}
    d_j
    =
    -\frac{r_j}{2j-1}
    =
    r_j-r_{j-1}.
\end{equation}
Since every diagonal coefficient of $M_{\mathrm{count}}$ is one, the $j$th diagonal coefficient of $B^{(p)}=M_{\mathrm{count}}(C^{(p)})^{-1}$ is
\begin{equation}
    \sum_{i=0}^{\min\{j,p-1\}}d_i
    =
    \begin{cases}
        r_j, & 0\leq j<p,\\
        r_{p-1}, & j\geq p,
    \end{cases}
\end{equation}
where the sum telescopes.

Therefore,
\begin{equation}
    \frac{1}{n}\|[B^{(p)}]_n\|_F^2
    =
    \sum_{j=0}^{p-2}\left(1-\frac{j}{n}\right)r_j^2
    +
    r_{p-1}^2
    \frac{(n-p+1)(n-p+2)}{2n}.
\end{equation}
Since $r_j^2=\Theta(1/(j+1))$, the first term is $\Theta(\log p)$. The second term is $O(n/p)$, and it is $\Omega(n/p)$ when $n\geq2p$. If $n<2p$, we have $n/p=O(1)$, and the first term dominates. So,
\begin{equation}
    \frac{1}{n}\|[B^{(p)}]_n\|_F^2
    =
    \Theta\left(\log p+\frac{n}{p}\right) = \Theta\left(\frac{n}{p}\right),
\end{equation}
since $p$ is independent of $n$, as $n\to\infty$. Combining this with the upper bound on the sensitivity
and using $\sqrt{a+b}\leq\sqrt{a}+\sqrt{b}$ gives
\begin{align}
    \RMSE_n(B^{(p)},C^{(p)})
    &=
    O\left(
        \sqrt{\frac{nk\log p}{p}+\frac{nk}{b}}
    \right)=
    O\left(\sqrt{\frac{nk\log p}{p}}\right)
    +O\left(\sqrt{\frac{nk}{b}}\right).
\end{align}
On the other hand, the lower bound on the sensitivity
gives
\begin{equation}
    \RMSE_n(B^{(p)},C^{(p)})
    =
    \Omega\left(\sqrt{\frac{nk\log p}{p}}\right).
\end{equation}
Combining the two bounds yields
\begin{equation}
    \RMSE_n(B^{(p)},C^{(p)})
    =
    \Theta\left(\sqrt{\frac{nk\log p}{p}}\right)
    +O\left(\sqrt{\frac{nk}{b}}\right),
\end{equation}
as claimed.
\end{proof}

\section{The Doubling Trick on Unbounded Streams}\label{sec:doubling}

This section treats the doubling trick in detail and proves the results of \cref{sec:results-doubling}.
The construction goes back to the hybrid mechanism of~\cite[Algorithm~4]{chan2011private}, which runs bounded mechanisms on intervals of doubling length and releases the interval totals with independent Laplace noise, with half of the privacy budget for each part.
It has since also been called the doubling trick, and we use that name.

We first write the doubling trick as a single infinite factorization of $\Mcount$ (\cref{sec:construction}).
It \emph{lifts} a family of bounded factorizations with the help of an unbounded factorization of the stream of interval totals, which we call the \emph{aggregator}.
Privacy then reduces to a sensitivity bound that splits into the contributions of the bounded mechanisms and of the noisy totals, and the error at each step is a row norm.
Under single participation, the doubling trick keeps the leading constant of any family of bounded mechanisms whose squared error is $O(\log^2n)$, and up to a constant, the lower-order term is the error of privately counting the roughly $\log_2 n$ interval totals (\cref{sec:accuracy}).
The hybrid mechanism uses input perturbation as the aggregator and a fixed split; a decaying split keeps the leading constant, and a better aggregator lowers the lower-order term.
Under $(k,b)$-participation, group privacy is asymptotically optimal (\cref{sec:kb}).
At horizons $n\leq kb$, we rescale each block by its per-participation sensitivity and use BISR counters and a constant split on the levels up to $kb$.
This gives error $O(\sqrt k(\log n+\sqrt{n/b}))$, and the leading constant $\frac{k\ln n}{\pi}$ is kept as $n\to\infty$ (\cref{sec:calibration}).

\subsection{Setup}\label{sec:setup}

Until \cref{sec:kb}, we consider single participation.

\paragraph{Factorizations, normalization, and budget profiles.}
A \emph{factorization} of $\Mcount$ (or of $[\Mcount]_n$) is a pair $(L,R)$ with $LR=\Mcount$ (or $LR=[\Mcount]_n$).
It is \emph{normalized} if $\sens(R)\leq1$.
Every factorization with $s:=\sens(R)>0$ can be normalized as $(sL,R/s)$, which does not change its factorization mechanism.
The \emph{budget profile} of $R$ is
\begin{equation*}
    B_R(t):=\norm{R_{:,t}}_2^2 .
\end{equation*}
A change of the input at position $t$ moves $Rx$ by at most $\sqrt{B_R(t)}$, so it uses a $B_R(t)$-share of the squared sensitivity.
In particular, $(L,R)$ is normalized if and only if $B_R\leq1$ pointwise.

\paragraph{The factorization mechanism and its error.}
The factorization mechanism of \cref{sec:preliminaries-mf} releases $L(Rx+z)$ with $z\sim\mathcal N(0,\sigma^2\Delta^2I)$ and $\Delta=\sens_{k,b}(R)$, and it does not change under rescaling $(L,R)\mapsto(cL,R/c)$.
For a normalized factorization, we use the noise $z\sim\mathcal N(0,\sigma^2I)$ instead, which calibrates to the upper bound $1$ on the sensitivity, and write $\mathcal M(x):=L(Rx+z)$.
For the factorizations below, this bound is attained or nearly attained, and calibrating to $\Delta$ itself can only reduce the error.
By \cref{lem:gauss}, the resulting mechanism is private with noise multiplier $\sigma$ under single participation, and under $(k,b)$-participation if $\sens_{k,b}(R)\leq1$.
For infinite factorizations, we apply \cref{lem:gauss} to every finite transcript, as in \cref{sec:preliminaries-mf}.
In all infinite factorizations below, $L$ is \emph{row-finite}: each row has finitely many nonzero entries.
The outputs up to any step $n$ are then a post-processing of finitely many coordinates of $Rx+z$, and restricting $R$ to these coordinates does not increase its sensitivity.
In addition, the right factors $R$ below are \emph{column-finite}, so that all products are well-defined, entrywise finite sums.

Since $\mathcal M(x)-\Mcount x=Lz$, the error of $\mathcal M$ does not depend on the data: at step $t$, it has variance $\sigma^2V_L(t)$, where
\begin{equation*}
    V_L(t):=\norm{L_{t,:}}_2^2
\end{equation*}
is the \emph{variance profile} of $L$; we set $V_L(0):=0$.
We write $E_L(n):=\max_{t\leq n}V_L(t)=\norm{L_{:n}}_{2\to\infty}^2$, and $E_L(0):=0$.
We measure errors by the normalized $\RMaxSE_n(L,R)$ of \cref{sec:notation}; for a normalized factorization, $\RMaxSE_n(L,R)\leq\sqrt{E_L(n)}$.
In \cref{sec:construction,sec:accuracy}, it refers to single participation.

\paragraph{Causality.}
In \cref{sec:preliminaries-mf}, a factorization is causal if its output at step $t$ can be computed from the first $t$ inputs.
The doubling construction needs a precise version of this notion that also fixes when each coordinate of $Rx$, an \emph{inner coordinate}, is computed.
We call a factorization $(L,R)$ \emph{causal} if there is a map $\theta$ from its inner index set to $\N$, the \emph{release time}, such that
\begin{equation*}
    R_{i,t}\neq0\ \Rightarrow\ t\leq\theta(i)
    \qquad\text{and}\qquad
    L_{t,i}\neq0\ \Rightarrow\ \theta(i)\leq t .
\end{equation*}
Then the coordinate $(Rx+z)_i$ can be computed at step $\theta(i)$, and $\mathcal M(x)_t=\sum_iL_{t,i}(Rx+z)_i$ at step $t$, so the factorization mechanism runs online.
Every factorization into lower-triangular matrices is causal, with $\theta(i)=i$.

\paragraph{Rescaling.}
To run a normalized factorization $(L,R)$ at a share $\beta\in(0,1]$ of the squared sensitivity, we rescale it to
\begin{equation*}
   (L, R)^\beta := (\beta^{-1/2} L, \beta^{1/2} R),
\end{equation*}
whose variance profile is $V_L / \beta$ and whose budget profile is $\beta B_R\leq\beta$.
A causal factorization can also be run at a share that decreases over time, by scaling each inner coordinate with the share at its release time.
For a causal factorization $A=(G,H)$ with release time $\theta$ and a sequence $\beta\in(0,1]^\N$, let $\Lambda_\beta$ be the diagonal matrix on the inner index set with the entries $\beta_{\theta(i)}$, and
\begin{equation*}
    A^\beta=(G^\beta,H^\beta):=\bigl(G\Lambda_\beta^{-1/2},\,\Lambda_\beta^{1/2}H\bigr).
\end{equation*}
This depends on the choice of $\theta$; for lower-triangular factorizations, we take $\theta(i)=i$.
For a constant sequence $\beta$, it is the rescaling above.
\begin{lemma}[Rescaling by release time]\label{lem:scaling}
    Let $A=(G,H)$ be a causal factorization of $\Mcount$ with release time $\theta$, and let $\beta\in(0,1]^\N$ be non-increasing.
    Then $A^\beta$ is a causal factorization of $\Mcount$ with release time $\theta$, and for every $\ell\in\N$,
    \begin{equation*}
        B_{H^\beta}(\ell)\leq\beta_\ell B_H(\ell)
        \qquad\text{and}\qquad
        V_{G^\beta}(\ell)\leq\frac{V_G(\ell)}{\beta_\ell}.
    \end{equation*}
    In particular, if $A$ is normalized, then $B_{H^\beta}\leq\beta$.
\end{lemma}
\begin{proof}
    Since $\Lambda_\beta$ is diagonal, $G^\beta H^\beta=GH=\Mcount$, and $G^\beta$ and $H^\beta$ have the same nonzero entries as $G$ and $H$, so $\theta$ is a release time for $A^\beta$.
    By causality, $H_{i,\ell}\neq0$ implies $\ell\leq\theta(i)$ and hence $\beta_{\theta(i)}\leq\beta_\ell$, and $G_{\ell,i}\neq0$ implies $\theta(i)\leq\ell$ and hence $\beta_{\theta(i)}\geq\beta_\ell$.
    Therefore,
    \begin{equation*}
        B_{H^\beta}(\ell)=\sum_i\beta_{\theta(i)}H_{i,\ell}^2\leq\beta_\ell B_H(\ell)
        \qquad\text{and}\qquad
        V_{G^\beta}(\ell)=\sum_i\frac{G_{\ell,i}^2}{\beta_{\theta(i)}}\leq\frac{V_G(\ell)}{\beta_\ell}.
        \qedhere
    \end{equation*}
\end{proof}
So a normalized causal factorization run at decreasing shares $\beta$ spends at most $\beta_\ell$ on input $\ell$, and its error at step $\ell$ is at most its error at full budget times $1/\beta_\ell$.

\paragraph{Input perturbation.}
The simplest factorization of $\Mcount$ is \emph{input perturbation} $(\Mcount,I)$, which releases every input with independent noise and sums the releases.
It is normalized and lower-triangular, with variance profile $V(i)=i$.
Its error grows polynomially in time, but it is a useful building block, and its rescaling has an explicit variance profile for every sequence of shares, monotone or not.
\begin{proposition}[Rescaled input perturbation]\label{prop:naive}
    For every $w\in(0,1]^\N$,
    \begin{equation*}
        (\Mcount,I)^w=\bigl(\Mcount\diag(w)^{-1/2},\,\diag(w)^{1/2}\bigr)
    \end{equation*}
    is a causal factorization of $\Mcount$ with budget profile $B(i)=w_i$ and variance profile $V(i)=\sum_{i'\leq i}1/w_{i'}$.
    More generally, its right factor satisfies $\norm{\diag(w)^{1/2}u}_2^2=\sum_iw_iu_i^2$ for every finitely supported $u$.
\end{proposition}
\begin{proof}
    With $\theta(i)=i$, we have $\Lambda_w=\diag(w)$, which gives the form of $(\Mcount,I)^w$, and both of its factors are lower-triangular.
    The right factor scales coordinate $i$ by $\sqrt{w_i}$, which gives the last claim and, for $u=e_i$, $B(i)=w_i$.
    Row $i$ of the left factor has the entries $w_{i'}^{-1/2}$ for $i'\leq i$ and zeros elsewhere, so
    \begin{equation*}
        V(i)=\sum_{i'\leq i}\frac1{w_{i'}}.
        \qedhere
    \end{equation*}
\end{proof}

\paragraph{Factorization families.}
\begin{definition}[Factorization family]\label{def:family}
    A \emph{factorization family} is a sequence $\mathcal F=\{(L^{(n)},R^{(n)})\}_{n\in\N}$ of factorizations $L^{(n)}R^{(n)}=[\Mcount]_n$ with $\sens(R^{(n)})=1$ whose maximum error
    \begin{equation*}
        E(n):=\norm{L^{(n)}}_{2\to\infty}^2 = \max_{t\in[n]} V^{(n)}(t),\qquad V^{(n)}:=V_{L^{(n)}},
    \end{equation*}
    is non-decreasing in $n$.
    Its \emph{bounded mechanism} of horizon $n$ is the factorization mechanism of $(L^{(n)},R^{(n)})$, with $\RMaxSE_n(L^{(n)},R^{(n)})=\sqrt{E(n)}$.
\end{definition}
The monotonicity of $E$ holds whenever the family consists of the normalized truncations $(s_n[L]_n,[R]_n/s_n)$, $s_n:=\sens([R]_n)$, of a single factorization $LR=\Mcount$ into lower-triangular matrices, such as the LTToep factorizations of \cref{sec:results}.
Indeed, then $[L]_n[R]_n=[\Mcount]_n$ and $E(n)=\norm{[L]_n}_{2\to\infty}^2\sens([R]_n)^2$.
As $n$ grows, $[L]_n$ only gains rows, and $\sens([R]_n)$ cannot decrease, since every column of $[R]_n$ is a restriction of the corresponding column of $[R]_{n+1}$.
Such families are also causal.

By \cref{lem:counting-lower}, every factorization family satisfies $E(n)\geq(\ln n/\pi)^2$.

\paragraph{The square-root family.}
The normalized truncations of the square-root factorization form the \emph{square-root family}, our main example.
By \cref{lem:sqrt}(b), it has $E(n)=S_n^2$ with $\frac{\ln n}{\pi}\leq S_n\leq\frac{\ln n}{\pi}+1+\frac1\pi$.

\subsection{The Doubling Construction}\label{sec:construction}

\paragraph{Levels and totals.}
For $\ell\in\N$ let
\begin{equation*}
    I^\ell:=[2^{\ell-1},2^\ell-1],
\end{equation*}
of length $n_\ell:=2^{\ell-1}$, with last step $T_\ell:=2^\ell-1$; with $T_0:=0$, we have $I^\ell=(T_{\ell-1},T_\ell]$.
These are the intervals of \cref{sec:results-doubling}; those of~\cite{chan2011private} are shifted by one step.
Every $t\in\N$ lies in $I^\ell$ for $\ell=\ell(t):=\lfloor\log_2 t\rfloor+1$, the number of binary digits of $t$, which we call its \emph{level}; its \emph{position} in $I^\ell$ is $p=t-T_{\ell-1}\in[n_\ell]$.
The \emph{interval totals} $y_\ell:=\sum_{t\in I^\ell}x_t$ form the \emph{block stream} $y=(y_\ell)_{\ell\in\N}$.
It is indexed by $\N$ like the input stream, so its levels are again grouped by the intervals $I^j$, and the recursive aggregator of \cref{thm:rec} is literally a second application of the construction.
We write $y=P^\top x$ for the matrix $P\in\{0,1\}^{\N\times\N}$ with $P_{t,\ell}=\ind[t\in I^\ell]$, and $P_+\in\{0,1\}^{\N\times\N}$ for the matrix with $(P_+)_{t,\ell}=\ind[t\in I^{\ell+1}]$, which copies a value of level $\ell$ to all steps of the next interval.

The prefix-sum matrix splits along the intervals into the prefix sums within an interval and the totals of the completed intervals (\cref{fig:dt-decomposition}):
\begin{equation}\label{eq:decomposition}
    \Mcount=\bigoplus_{\ell\in\N}[\Mcount]_{n_\ell}+P_+\Mcount P^\top .
\end{equation}
The first term corresponds to the diagonal blocks, and the second to the rest of the prefix-sum matrix: $(\Mcount P^\top x)_\ell$ is the total of the intervals up to $I^\ell$, and $(P_+\Mcount P^\top x)_t=(\Mcount y)_{\ell(t)-1}$ that of the intervals completed before step $t$.

Read by rows, \eqref{eq:decomposition} is the doubling trick: for a step $t\in I^\ell$ at position $p$, with $x_{I^\ell}$ the restriction of $x$ to $I^\ell$,
\begin{equation*}
    (\Mcount x)_t=\underbrace{(\Mcount y)_{\ell-1}}_{\text{completed intervals}}+\underbrace{([\Mcount]_{n_\ell}x_{I^\ell})_p}_{\text{active interval}},
\end{equation*}
where $(\Mcount y)_0:=0$.
The first term is again a prefix sum, but of the block stream, of which only $\ell-1=O(\log t)$ entries are complete at step $t$.
This is why even a factorization with polynomial error, such as input perturbation, suffices for it.

\begin{definition}[Doubling construction]\label{def:doubling}
    For every $\ell\in\N$, let $(L_\ell,R_\ell)$ be a factorization of $[\Mcount]_{n_\ell}$, and let $(G,H)$ be a factorization of $\Mcount$.
    Then the \emph{doubling construction} $\dbl\bigl[(L_\ell,R_\ell)_\ell;(G,H)\bigr]$ is the matrix pair
    \begin{equation*}
        L_D:=\Bigl[\,\textstyle\bigoplus_\ell L_\ell\quad P_+G\,\Bigr],
        \qquad
        R_D:=\begin{bmatrix}\bigoplus_\ell R_\ell\\[1mm] HP^\top\end{bmatrix}.
    \end{equation*}
\end{definition}
The upper block of $R_D$ feeds every interval to its own counter, and the lower block feeds the totals to the aggregator.
In $L_D$, the first block reconstructs the prefix sum within the current interval, and $P_+G$ adds the estimate for all completed intervals.
If $G$ is row-finite and $H$ is column-finite, then $L_D$ is row-finite and $R_D$ is column-finite, since $(P_+G)_{t,:}=G_{\ell(t)-1,:}$ and $(HP^\top)_{:,t}=H_{:,\ell(t)}$.

\begin{lemma}\label{lem:doubling}
    Let $(L_D,R_D)=\dbl[(L_\ell,R_\ell)_\ell;(G,H)]$, and let $t\in I^\ell$ have position $p$.
    \begin{enumerate}[label=(\alph*)]
        \item $L_DR_D=\Mcount$.
        \item $V_{L_D}(t)= V_{L_\ell}(p)+V_G(\ell-1)$.
        \item For every finitely supported $u$, with $u_{I^{\ell'}}$ its restriction to $I^{\ell'}$,
        \begin{equation*}
            \norm{R_Du}_2^2=\sum_{\ell'} \norm{R_{\ell'}u_{I^{\ell'}}}_2^2+\norm{HP^\top u}_2^2.
        \end{equation*}
        In particular, $B_{R_D}(t)=B_{R_\ell}(p)+B_H(\ell)$.
        \item If all $(L_\ell,R_\ell)$ and $(G,H)$ are causal, then so is $(L_D,R_D)$.
    \end{enumerate}
\end{lemma}
\begin{proof}
    \textbf{(a).} Multiplying out the blocks and using $GH=\Mcount$ and \eqref{eq:decomposition},
    \begin{equation*}
        L_DR_D=\bigoplus_\ell L_\ell R_\ell+P_+GHP^\top=\bigoplus_\ell [\Mcount]_{n_\ell}+P_+\Mcount P^\top=\Mcount.
    \end{equation*}
    \textbf{(b).} Row $t$ of the block-diagonal part $\bigoplus_{\ell'}L_{\ell'}$ is row $p$ of $L_\ell$, padded with zeros outside the columns of the $\ell$-th block, and row $t$ of $P_+G$ is row $\ell-1$ of $G$ (zero for $\ell=1$).
    Since the two blocks of $L_D$ occupy disjoint sets of columns,
    \begin{equation*}
        V_{L_D}(t)=\norm{(L_\ell)_{p,:}}_2^2+\norm{G_{\ell-1,:}}_2^2=V_{L_\ell}(p)+V_G(\ell-1).
    \end{equation*}

    \textbf{(c).} The vector $R_Du$ consists of the vectors $R_{\ell'}u_{I^{\ell'}}$, one for each $\ell'$, and the vector $HP^\top u$, and all of them occupy pairwise disjoint sets of coordinates.
    Its squared norm is therefore the sum of their squared norms.
    For $u=e_t$, we have $u_{I^{\ell'}}=e_p$ if $\ell'=\ell$ and $u_{I^{\ell'}}=0$ otherwise, and $P^\top e_t=e_\ell$.

    \textbf{(d).} Let $\theta_\ell$ and $\theta_H$ be release times for $(L_\ell,R_\ell)$ and for $(G,H)$.
    Release the inner coordinates $i$ of the counter of level $\ell$ and of the aggregator at
    \begin{equation*}
        \theta(i):=T_{\ell-1}+\theta_\ell(i)
        \qquad\text{and}\qquad
        \theta(i):=T_{\theta_H(i)},
    \end{equation*}
    respectively, i.e., the coordinates of the aggregator at the end of the interval $I^{\theta_H(i)}$.
    Let $t'$ have level $\ell'$ and position $p'$.
    For a counter coordinate $i$ of level $\ell$, $(R_D)_{i,t'}\neq0$ implies $\ell'=\ell$ and $p'\leq\theta_\ell(i)$, so $t'\leq\theta(i)$, and $(L_D)_{t',i}\neq0$ implies $\ell'=\ell$ and $p'\geq\theta_\ell(i)$, so $t'\geq\theta(i)$.
    For an aggregator coordinate $i$,
    \begin{align*}
        (HP^\top)_{i,t'}=H_{i,\ell'}\neq0&\ \Rightarrow\ \ell'\leq\theta_H(i)\ \Rightarrow\ t'\leq T_{\ell'}\leq\theta(i),\\
        (P_+G)_{t',i}=G_{\ell'-1,i}\neq0&\ \Rightarrow\ \theta_H(i)\leq\ell'-1\ \Rightarrow\ \theta(i)\leq T_{\ell'-1}<t'.\qedhere
    \end{align*}
\end{proof}
By~(b) and~(c), errors add along rows and privacy costs add along blocks: a change $u$ of the input costs $\norm{R_{\ell'}u_{I^{\ell'}}}_2^2$ at the counter of each level $\ell'$ that it touches, and $\norm{HP^\top u}_2^2$ at the aggregator, which only sees the change of the totals.
All privacy computations in this section go through~(c), once for single participation (\cref{lem:dbl-fact}) and once for $(k,b)$-participation (\cref{thm:short-upper}).
By~(d), the aggregator's estimate of the completed intervals is available when it is needed, since the totals of the intervals before $I^\ell$ are complete at step $T_{\ell-1}$.

\paragraph{The doubling factorization.}
A \emph{budget split} is a non-increasing sequence $\lambda=(\lambda_\ell)_{\ell\in\N}$ with values in $(0,1/2]$; throughout, $\lambda$ denotes a budget split.
Let $\mathcal F = \{(L^{(n)}, R^{(n)})\}_{ n \in \N}$ be a factorization family, and let the \emph{aggregator} $A=(G,H)$ be a normalized, causal factorization of $\Mcount$ with a row-finite $G$ and a column-finite $H$.
For a sequence $\beta \in (0, 1]^\N$, we write $\mathcal F^\beta := \bigl((L^{(n_\ell)}, R^{(n_\ell)})^{\beta_\ell}\bigr)_{\ell \in \N}$ for the rescaled counters.
The \emph{doubling factorization} is
\begin{equation*}
    (L_\infty,R_\infty) := \dbl \bigl[\mathcal F^{1-\lambda};A^\lambda\bigr],
\end{equation*}
which runs the counter of level $\ell$ at the share $1-\lambda_\ell$ of the budget, and every coordinate of the aggregator at the share $\lambda_\ell$ of the level $\ell$ at which it is released.
We refer to its factorization mechanism as $\Minf$.
Our main example is the \emph{naive aggregator} $A=(\Mcount,I)$, input perturbation on the block stream, with $A^\lambda=(\Mcount,I)^\lambda$ (\cref{prop:naive}).
We write $V_\infty:=V_{L_\infty}$ and $E_\infty:=E_{L_\infty}$.

\begin{lemma}[Doubling factorization]\label{lem:dbl-fact}
    \leavevmode
    \begin{enumerate}[label=(\alph*)]
        \item $(L_\infty, R_\infty)$ is a normalized factorization of $\Mcount$, so $\Minf$ is private with noise multiplier $\sigma$ on unbounded streams.
        \item For $t\in I^\ell$ at position $p$, its variance profile is
        \begin{equation}\label{eq:profile}
            V_\infty(t) = \frac{V^{(n_\ell)}(p)}{1-\lambda_\ell}+V_{G^\lambda}(\ell-1)
            \leq\frac{V^{(n_\ell)}(p)}{1-\lambda_\ell}+\frac{V_G(\ell-1)}{\lambda_\ell},
        \end{equation}
        and $V_{G^\lambda}(\ell-1)=\sum_{\ell'<\ell}1/\lambda_{\ell'}$ for the naive aggregator.
        \item If every factorization in $\mathcal F$ is causal, then so is $(L_\infty,R_\infty)$, i.e., $\Minf$ runs online.
    \end{enumerate}
\end{lemma}
\begin{proof}
    The counter of level $\ell$ is $(L^{(n_\ell)},R^{(n_\ell)})^{1-\lambda_\ell}$, whose budget profile is at most $1-\lambda_\ell$ and whose variance profile is $V^{(n_\ell)}/(1-\lambda_\ell)$.
    By \cref{lem:scaling}, $A^\lambda$ is a causal factorization of $\Mcount$ with $B_{H^\lambda}\leq\lambda$ and $V_{G^\lambda}(\ell)\leq V_G(\ell)/\lambda_\ell$ for all $\ell$.
    \textbf{(a).} By \cref{lem:doubling}(a), $L_\infty R_\infty=\Mcount$, and by \cref{lem:doubling}(c), for every $t\in I^\ell$ at position $p$,
    \begin{equation*}
        B_{R_\infty}(t)=(1-\lambda_\ell)B_{R^{(n_\ell)}}(p)+B_{H^\lambda}(\ell)\leq(1-\lambda_\ell)+\lambda_\ell=1.
    \end{equation*}
    Hence $\sens(R_\infty)\leq1$, and privacy follows from \cref{lem:gauss}.
    \textbf{(b).} The equality is \cref{lem:doubling}(b), and for $\ell\geq2$, the inequality follows from
    \begin{equation*}
        V_{G^\lambda}(\ell-1)\leq\frac{V_G(\ell-1)}{\lambda_{\ell-1}}\leq\frac{V_G(\ell-1)}{\lambda_\ell};
    \end{equation*}
    for $\ell=1$, both aggregator terms vanish.
    For the naive aggregator, \cref{prop:naive} gives the aggregator term.

    \textbf{(c)} follows from \cref{lem:doubling}(d).
\end{proof}
The error at every step is thus the error of the bounded mechanism of the active level, run at the share $1-\lambda_\ell$, plus the error of the aggregator after the completed intervals, run at the share $\lambda_\ell$:
\begin{equation*}
    \frac{\text{counter error}}{1-\lambda_\ell}+\frac{\text{aggregator error}}{\lambda_\ell},
\end{equation*}
where both errors are measured at full budget.
Operationally, split $z=(z^{(1)},z^{(2)},\dots,\zeta)$ according to the blocks of $R_\infty$.
The output at a step $t\in I^\ell$ at position $p$ is
\begin{equation}\label{eq:operational}
    \Minf(x)_t
    =\underbrace{\sum_{\ell'<\ell}y_{\ell'}+(G^\lambda\zeta)_{\ell-1}}_{\text{aggregator after $\ell-1$ totals}}
    \;+\;
    \underbrace{\sum_{t'\in I^\ell,\,t'\leq t}x_{t'}+ \frac{\bigl(L^{(n_\ell)}z^{(\ell)}\bigr)_p}{\sqrt{1-\lambda_\ell}}}_{\text{bounded mechanism of horizon $n_\ell$ on }x_{I^\ell}},
\end{equation}
with $(G^\lambda\zeta)_0:=0$.
On each interval $I^\ell$, it thus runs the bounded mechanism of horizon $n_\ell$ with the increased noise multiplier $\sigma/\sqrt{1-\lambda_\ell}$, and adds the output of the unbounded mechanism $y\mapsto G^\lambda(H^\lambda y+\zeta)$ on the block stream after $\ell-1$ totals.
For the naive aggregator, the latter is the sum of the totals $y_{\ell'}$, $\ell'<\ell$, each released with independent noise of variance $\sigma^2/\lambda_{\ell'}$.
With the fixed split $\lambda\equiv\frac12$ and Laplace in place of Gaussian noise, this is the hybrid mechanism of~\cite[Algorithm~4]{chan2011private}, up to the shift of the intervals and except that at the last step of an interval, it uses the output of the counter instead of the noisy total.

\subsection{Accuracy under Single Participation}\label{sec:accuracy}

We compare the doubling mechanism at horizon $n$ with the bounded mechanism of the same family, designed for horizon exactly $n$.
We want the doubling factorization to inflate the error as little as possible.
Since $\sens(R_\infty)\leq1$ and $\sens(R^{(n)})=1$, their normalized errors satisfy $\RMaxSE_n(L_\infty,R_\infty)\leq\sqrt{E_\infty(n)}$ and $\RMaxSE_n(L^{(n)},R^{(n)})=\sqrt{E(n)}$, and we call
\begin{equation*}
    D(n):=\max\bigl\{0,\ \sqrt{E_\infty(n)}-\sqrt{E(n)}\bigr\}\;\geq\;\RMaxSE_n(L_\infty,R_\infty)-\RMaxSE_n(L^{(n)},R^{(n)})
\end{equation*}
the \emph{excess} of the doubling mechanism at horizon $n$: the additive price, in root squared error, of not knowing the horizon.
Throughout, $K:=\ell(n)=\lfloor\log_2 n\rfloor+1$ denotes the level of $n$, so that $n_K\leq n\leq T_K$.

\begin{lemma}[Horizon bound]\label{lem:horizon}
    For every $n\in\N$,
    \begin{equation*}
        E_\infty(n)\leq E(n)+\Psi(n),
        \qquad
        \Psi(n):=2\max_{\ell\leq K}\lambda_\ell E(n_\ell)+\frac{E_G(K-1)}{\lambda_K},
    \end{equation*}
    and hence
    \begin{equation*}
        D(n)\leq\frac{\Psi(n)}{2\sqrt{E(n)}}.
    \end{equation*}
\end{lemma}
\begin{proof}
    Let $t\leq n$ have level $\ell\leq K$ and position $p$.
    Then $V^{(n_\ell)}(p)\leq E(n_\ell)\leq E(n)$, since $E$ is non-decreasing and $n_\ell\leq n_K\leq n$.
    Moreover, $\frac1{1-v}\leq1+2v$ for $v\leq\frac12$, and as $\ell\leq K$,
    \begin{equation*}
        V_G(\ell-1)\leq E_G(K-1)
        \qquad\text{and}\qquad
        \lambda_\ell\geq\lambda_K.
    \end{equation*}
    By \eqref{eq:profile},
    \begin{equation*}
        V_\infty(t)\leq E(n_\ell)+2\lambda_\ell E(n_\ell)+\frac{E_G(K-1)}{\lambda_K}\leq E(n)+2\lambda_\ell E(n_\ell)+\frac{E_G(K-1)}{\lambda_K},
    \end{equation*}
    and taking the maximum over $t\leq n$ proves the first claim.
    The second follows from $\sqrt{a+d}\leq\sqrt a+\frac{d}{2\sqrt a}$ for $a>0$ and $d\geq0$.
\end{proof}
The term with $\lambda$ in $\Psi(n)$ is the cost of running the counters at a reduced share of the budget, and the term with $G$ is the error of the aggregator after $K-1$ totals at full budget, inflated by $1/\lambda_K$.
Since every family has $\sqrt{E(n)}\geq\frac{\ln n}{\pi}$ by \cref{lem:counting-lower}, an excess of $o(\log n)$ preserves the leading constant.

\paragraph{The lower-order term.}

For the rates, we assume that the family satisfies $E(n)=O(\log^2n)$, as the square-root family does.
The excess can then be bounded in terms of $E_G(K-1)$, the maximum error of the aggregator after $K-1$ totals at full budget, which is the error of privately counting the $K-1$ completed interval totals with $A$.

\begin{lemma}[The lower-order term]\label{lem:rates}
    Let $E(n)=O(\log^2n)$, and let $\lambda_\ell\ell^2$ be non-decreasing.
    There is a constant $c_{\mathcal F}\geq1$, depending only on $\mathcal F$, such that for every $K\geq2$ and every $n$ of level $K$,
    \begin{equation*}
        D(n)\leq c_{\mathcal F}\Bigl(\lambda_KK+\frac{E_G(K-1)}{\lambda_KK}\Bigr).
    \end{equation*}
\end{lemma}
\begin{proof}
    Since $\log_2 n_\ell=\ell-1$ and $E(n)=O(\log^2n)$, there is a constant $c_2$ with $E(n_\ell)\leq c_2\ell^2$ for all $\ell$.
    Since $\lambda_\ell\ell^2$ is non-decreasing,
    \begin{equation*}
        \max_{\ell\leq K}\lambda_\ell E(n_\ell)\leq c_2\max_{\ell\leq K}\lambda_\ell\ell^2=c_2\lambda_KK^2,
        \qquad\text{so}\qquad
        \Psi(n)\leq2c_2\lambda_KK^2+\frac{E_G(K-1)}{\lambda_K}.
    \end{equation*}
    Moreover, as $n\geq n_K$ and $\ln n_K=(K-1)\ln 2$, \cref{lem:counting-lower} gives, for $K\geq2$,
    \begin{equation*}
        \sqrt{E(n)}\geq\frac{(K-1)\ln2}\pi\geq c_1K,
        \qquad
        c_1:=\frac{\ln 2}{2\pi}.
    \end{equation*}
    By \cref{lem:horizon},
    \begin{equation*}
        D(n)\leq\frac{2c_2\lambda_KK^2+E_G(K-1)/\lambda_K}{2c_1K}=\frac{c_2}{c_1}\lambda_KK+\frac1{2c_1}\cdot\frac{E_G(K-1)}{\lambda_KK},
    \end{equation*}
    which is the claim with $c_{\mathcal F}:=\max\{c_2,\frac12\}/c_1$.
\end{proof}
The first term is the cost of the counter giving up a $\lambda_K$-share of a budget at which its root squared error is of order $K$.
The second is the error of the aggregator, inflated by $1/\lambda_K$ since it runs at the share $\lambda_K$.
Their sum is minimized at $\lambda_K=\sqrt{E_G(K-1)}/K$, where it is $2\sqrt{E_G(K-1)}$.
So, up to a constant, \emph{the price of an unbounded horizon is the root squared error of privately counting the $K\approx\log_2 n$ interval totals}; in effect, an unbounded stream costs one additional counter that runs over the intervals.
This also suggests the split $\lambda_K\approx\sqrt{E_G(K-1)}/K$, and $E_G$ does not depend on $\lambda$.
In the other direction, every aggregator has $E_G(K-1)\geq(\ln(K-1)/\pi)^2$ by \cref{lem:counting-lower}, so the bound of \cref{lem:rates} is of order at least $\log K\approx\log\log n$, whatever the aggregator and the split.

\paragraph{The naive aggregator.}

With the naive aggregator, the doubling factorization is
\begin{equation*}
    (L_\infty,R_\infty)=\dbl\bigl[\mathcal F^{1-\lambda};\ (\Mcount,I)^\lambda\bigr],
\end{equation*}
and input perturbation has $E_G(K-1)=K-1$: its root squared error on the $K-1$ totals is of order $\sqrt K$.
The balancing split is $\lambda_K\approx K^{-1/2}$.

\begin{theorem}[Naive aggregator]\label{thm:naive}
    Let $E(n)=O(\log^2n)$, and use the naive aggregator $(\Mcount,I)^\lambda$ with $\lambda_\ell=\frac1{2\sqrt\ell}$.
    Then $D(n)=O(\sqrt{\log n})$.
\end{theorem}
\begin{proof}
    The split $\lambda_\ell=\frac1{2\sqrt\ell}$ is a budget split, and $\lambda_\ell\ell^2=\ell^{3/2}/2$ is non-decreasing, so \cref{lem:rates} applies.
    With $\lambda_KK=\sqrt K/2$ and $E_G(K-1)\leq K$, it gives, for $K\geq2$,
    \begin{equation*}
        D(n)\leq c_{\mathcal F}\Bigl(\frac{\sqrt K}2+\frac{K}{\sqrt K/2}\Bigr)=\frac{5c_{\mathcal F}}2\sqrt K.
    \end{equation*}
    Since $K\leq\log_2 n+1\leq2\log_2 n$ for $n\geq2$, this is $O(\sqrt{\log n})$.
\end{proof}

\paragraph{A recursive aggregator.}

The naive aggregator is the bottleneck: input perturbation has $E_G(K)=K$, whereas a good counter on $K$ totals has $E_G(K)=\operatorname{polylog}(K)$.
Since the budget available to the totals decays, the aggregator must be an unbounded counter that can run at decaying shares of the budget.
For a causal family $\mathcal F$, the doubling factorization itself is such a counter: by \cref{lem:dbl-fact}, it is normalized and causal, so it can be rescaled by release time (\cref{lem:scaling}).
The \emph{recursive aggregator} is the doubling factorization with the naive aggregator, on the block stream,
\begin{equation}\label{eq:rec}
    A_{\mathrm{rec}}:=\dbl\bigl[\mathcal F^{1-\mu};\ (\Mcount,I)^\mu\bigr],
    \qquad
    \mu_j:=\frac1{2\sqrt j},
\end{equation}
with the split of \cref{thm:naive} and the release time of \cref{lem:doubling}(d).
The resulting doubling factorization of the input stream is
\begin{equation}\label{eq:rec-mech}
    (L_\infty,R_\infty)=\dbl\bigl[\mathcal F^{1-\lambda};\ A_{\mathrm{rec}}^\lambda\bigr]
    =\dbl\Bigl[\mathcal F^{1-\lambda};\ \dbl\bigl[\mathcal F^{1-\mu};\ (\Mcount,I)^\mu\bigr]^\lambda\Bigr],
\end{equation}
where the outer $\dbl$ acts on the input stream and the inner one on the block stream.
The recursive aggregator groups the levels into the dyadic ranges $I^1,I^2,\dots$ of the block stream, runs a counter of $\mathcal F$ on each range, and releases the range totals with independent noise, just as the doubling mechanism does on the input stream.
Each of its coordinates runs at the share $\lambda_\ell$ of the level $\ell$ in which it is released.
Its error after $K$ totals at full budget is that of a doubling mechanism at horizon $K$, so $E_G(K)=O(\log^2K)$ by \cref{thm:naive}, and the balancing split is $\lambda_K\approx\log K/K$.
Unlike that of input perturbation, its variance profile is not monotone, since it drops whenever the inner counter restarts, and this is why the horizon bound uses the maximum variance $E_G$.

\begin{theorem}[Recursive aggregator]\label{thm:rec}
    Let $\mathcal F$ be causal with $E(n)=O(\log^2n)$, and use the recursive aggregator $A_{\mathrm{rec}}^\lambda$ with $\lambda_\ell=\frac{\log_2(\ell+1)}{2\ell}$.
    Then $D(n)=O(\log\log n)$ for $n\geq4$.
\end{theorem}
\begin{proof}
    Since $v\mapsto\log_2(v+1)/v$ is decreasing on $[1,\infty)$ and equals $1$ at $v=1$, $\lambda$ is a budget split, and $\lambda_\ell\ell^2=\ell\log_2(\ell+1)/2$ is non-decreasing, so \cref{lem:rates} applies.
    By \cref{thm:naive}, applied to $A_{\mathrm{rec}}$ on the block stream, and as $E(n)=O(\log^2n)$, for $K\geq2$,
    \begin{equation*}
        \sqrt{E_G(K-1)}\leq\sqrt{E(K-1)}+O\bigl(\sqrt{\log K}\bigr)=O(\log K).
    \end{equation*}
    With $\lambda_KK=\frac{\log_2(K+1)}2$, \cref{lem:rates} gives
    \begin{equation*}
        D(n)\leq c_{\mathcal F}\Bigl(\frac{\log_2(K+1)}2+\frac{O(\log^2K)}{\log_2(K+1)/2}\Bigr)=O(\log K).
    \end{equation*}
    Since $K\leq2\log_2 n$ for $n\geq2$, we have $\log_2 K\leq1+\log_2\log_2 n\leq2\log_2\log_2 n$ for $n\geq4$.
\end{proof}
Both changes are needed: with the split $\lambda_\ell\propto\ell^{-1/2}$, the recursive aggregator makes the aggregator term negligible, but the budget term $\lambda_KK$ of \cref{lem:rates} is still of order $\sqrt K$.
The split must decay faster once the aggregator is cheap.

For the square-root family as counters, \cref{thm:naive,thm:rec} give the following bounds.
\begin{corollary}[Square-root counters]\label{cor:sqrt}
    Let $\Minf$ be the doubling mechanism with the square-root family as counters.
    It is private with noise multiplier $\sigma$ on unbounded streams, and for all $n\geq4$:
    \begin{enumerate}[label=(\alph*)]
        \item with the naive aggregator $(\Mcount,I)^\lambda$ and $\lambda_\ell=\frac1{2\sqrt\ell}$,
        \begin{equation*}
            \RMaxSE_n(L_\infty,R_\infty)\leq\frac{\ln n}{\pi}+O\bigl(\sqrt{\log n}\bigr);
        \end{equation*}
        \item with the recursive aggregator $A_{\mathrm{rec}}^\lambda$ and $\lambda_\ell=\frac{\log_2(\ell+1)}{2\ell}$,
        \begin{equation*}
            \RMaxSE_n(L_\infty,R_\infty)\leq\frac{\ln n}{\pi}+O(\log\log n).
        \end{equation*}
    \end{enumerate}
    In comparison, every factorization $(L,R)$, of $[\Mcount]_{n'}$ with $n'\geq n$ or of $\Mcount$ with a row-finite $L$, has $\RMaxSE_n(L,R)\geq\RMSE_n(L,R)\geq\frac{\ln n}{\pi}$.
\end{corollary}
\begin{proof}
    Privacy is \cref{lem:dbl-fact}(a).
    By \cref{lem:sqrt}(b), $E(n)=S_n^2=O(\log^2n)$, so \cref{thm:naive,thm:rec} apply, and $\sqrt{E(n)}=S_n\leq\frac{\ln n}{\pi}+1+\frac1\pi$.
    Hence
    \begin{equation*}
        \RMaxSE_n(L_\infty,R_\infty)\leq\sqrt{E_\infty(n)}\leq\sqrt{E(n)}+D(n)\leq\frac{\ln n}{\pi}+O(1)+D(n),
    \end{equation*}
    and $D(n)$ is $O(\sqrt{\log n})$ by \cref{thm:naive} and $O(\log\log n)$ by \cref{thm:rec}.
    The lower bound is \cref{lem:counting-lower} and the discussion after it.
\end{proof}
In contrast, by \cref{lem:single_participation_lower_bound}, no LTToep factorization of $\Mcount$ with finite sensitivity has $\RMaxSE_n=O(\log n)$.
The doubling factorization avoids this because it is not shift-invariant: it restarts its counter at every power of two and spends a decaying share of the budget on the past.

\subsection{Multiple Participation}\label{sec:kb}

We now turn to $(k,b)$-participation.
Besides the facts of \cref{sec:notation}, we use that if $x\simeq_{k,b}x'$ with participations $\mathcal P$ and $I$ is an interval, then the restrictions satisfy $x_I\simeq_{m,b}x'_I$ with $m=\lvert\mathcal P\cap I\rvert$.

\paragraph{Group privacy and asymptotic optimality.}
The simplest way to handle $(k,b)$-participation is group privacy, which multiplies the noise by $k$.
\begin{lemma}[Group privacy]\label{lem:gp}
    For every matrix $M$ and all $m,b\in\N$, $\sens_{m,b}(M)\leq m\sens(M)$.
    Hence, for every normalized factorization $(L,R)$, finite or infinite, the factorization mechanism of $(kL,R/k)$, i.e., the factorization mechanism of $(L,R)$ with $k$ times the noise, is private with noise multiplier $\sigma$ under $(k,b)$-participation, and its variance profile is $k^2V_L$.
\end{lemma}
\begin{proof}
    If $x\simeq_{m,b}x'$ with participations $\mathcal P$, then $x-x'=\sum_{t\in\mathcal P}(x_t-x'_t)e_t$, so by the triangle inequality
    \begin{equation*}
        \norm{M(x-x')}_2\leq\sum_{t\in\mathcal P}\lvert x_t-x'_t\rvert\,\norm{M_{:,t}}_2\leq m\sens(M).
    \end{equation*}
    Hence $\sens_{k,b}(R/k)\leq\sens(R)\leq1$, and privacy follows from \cref{lem:gauss}.
\end{proof}
Group privacy applies to every doubling factorization of \cref{sec:construction,sec:accuracy}, including the one with the recursive aggregator, and multiplies all root squared errors by $k$.
\begin{corollary}[Asymptotic optimality under $(k,b)$-participation]\label{cor:kb}
    Let $(L_\infty,R_\infty)$ be the doubling factorization of \cref{cor:sqrt}(b), and $k,b\in\N$.
    Its factorization mechanism with $k$ times the noise is private with noise multiplier $\sigma$ under $(k,b)$-participation on unbounded streams, and for all $n\geq4$, under $(k,b)$-participation,
    \begin{equation*}
        \RMaxSE_n(L_\infty,R_\infty)\leq k\Bigl(\frac{\ln n}{\pi}+O(\log\log n)\Bigr),
    \end{equation*}
    where the constant in the $O$-term does not depend on $k$ and $b$.
    By \cref{cor:kb-lower}, the leading term $\frac{k\ln n}{\pi}$ is optimal, for both $\RMaxSE_n$ and $\RMSE_n$, whenever $\log(kb)=o(\log n)$.
\end{corollary}
\begin{proof}
    Privacy is \cref{lem:gp}.
    For the upper bound, \cref{lem:gp} gives
    \begin{equation*}
        \RMaxSE_n(L_\infty,R_\infty)=\norm{(L_\infty)_{:n}}_{2\to\infty}\sens_{k,b}(R_\infty)\leq k\sqrt{E_\infty(n)},
    \end{equation*}
    and the proof of \cref{cor:sqrt}(b) shows $\sqrt{E_\infty(n)}\leq\sqrt{E(n)}+D(n)\leq\frac{\ln n}{\pi}+O(\log\log n)$.
\end{proof}
\subsubsection{Short Horizons}\label{sec:calibration}

At a horizon $n\leq kb$, at most $m:=\lceil n/b\rceil\leq k$ participations fit into $[1,n]$, and the bounded optimum is $\Theta(\sqrt m\log n+m)$ (\cref{thm:bisr-optimal}).
Group privacy does not adapt to this, since it multiplies the noise of a factorization with $\sens(R_\infty)\leq1$ by $k$, and by \cref{lem:counting-lower}, its error is at least $\frac{k\ln n}{\pi}$ at every horizon, whatever the counters and the split.
Calibrating the noise to $\sens_{k,b}(R_\infty)$ instead is the same rescaling of $(L_\infty,R_\infty)$ by a single factor, and it does not help either.
A user may place all $k$ participations in one long interval $I^\ell$, so by \cref{lem:doubling}(c) and the proof of \cref{prop:block}, $\sens_{k,b}(R_\infty)^2\geq(1-\lambda_\ell)\sens_{k,b}(R^{(n_\ell)})^2$, which tends to $k^2$ for the square-root family and $\lambda_\ell\to0$.
We show that rescaling each block separately, together with changes to the counters and the split on the levels up to $kb$, gives error $O(\sqrt k(\log n+\sqrt m))$ at every $n\leq kb$, while the asymptotic error stays $k(\frac{\ln n}{\pi}+O(\sqrt{\log n}))$.
By \cref{thm:short}, no unbounded mechanism with this leading constant does better, up to constants.

\paragraph{Calibration per participation.}
Group privacy charges each counter, and the aggregator, for all $k$ participations of a user.
But an interval of length $n_\ell$ contains at most $\bar m_\ell:=\min\{k,\lceil n_\ell/b\rceil\}$ of them, and a counter's sensitivity for $m'$ participations may grow sublinearly in $m'$.
We therefore give each participation of a user a $1/k$-share of the squared sensitivity and rescale each block by its \emph{per-participation sensitivity}:
\begin{equation*}
    \tau(M):=\max_{m'\in[k]}\sqrt{\frac k{m'}}\,\sens_{m',b}(M).
\end{equation*}
By definition, $\sens_{m',b}(M)^2\leq\frac{m'}k\tau(M)^2$ for every $m'\leq k$, and so
\begin{equation*}
    \sens_{m',b}\Bigl(\frac{M}{\tau(M)}\Bigr)^2
    \leq \frac{m'}{k}.
\end{equation*}
$\tau(M)$ thus serves as a normalization constant: it tells us by how much we need to amplify the error contributed by a block to guarantee that $m'$ contributions consume no more than an $m'/k$-share of the squared sensitivity.

This rescaling is useful because the shares add up over blocks, however the participations of a user are split among them.
\begin{lemma}[Shares add up]\label{lem:shares}
    Let $M_1,M_2,\dots$ be nonzero matrices whose columns are indexed by the steps of intervals $J_1,J_2,\dots$, let $\gamma_1,\gamma_2,\dots\geq0$, and let $M$ stack the rescaled blocks $\frac{\sqrt{\gamma_j}}{\tau(M_j)}M_j$ on disjoint sets of rows, each acting on the inputs of its interval.
    If $\sum_{j:t\in J_j}\gamma_j\leq\gamma$ for every step $t$, then $\sens_{k,b}(M)^2\leq\gamma$.
\end{lemma}
\begin{proof}
    Let $x\simeq_{k,b}x'$ with participations $\mathcal P$, let $u:=x-x'$, and let $m_j:=\lvert\mathcal P\cap J_j\rvert\leq k$.
    Since $u_{J_j}$ is the difference of two $(m_j,b)$-neighbors,
    \begin{equation*}
        \norm{Mu}_2^2=\sum_j\frac{\gamma_j}{\tau(M_j)^2}\norm{M_ju_{J_j}}_2^2\leq\sum_j\gamma_j\frac{m_j}k=\frac1k\sum_{t\in\mathcal P}\sum_{j:t\in J_j}\gamma_j\leq\frac{\lvert\mathcal P\rvert}k\,\gamma\leq\gamma.
        \qedhere
    \end{equation*}
\end{proof}
The per-participation sensitivity lies between that of a single participation and that of group privacy, and for a total, it is just the participation count.
\begin{lemma}\label{lem:tau}
    Let $M$ be a matrix with $n$ columns and $\sens(M)=1$.
    Then $\sqrt k\leq\tau(M)\leq k$.
    Moreover, $\tau(\ind_{[n]}^\top)=\sqrt{k\bar m}$ with $\bar m:=\min\{k,\lceil n/b\rceil\}$.
\end{lemma}
\begin{proof}
    The term $m'=1$ gives $\tau(M)\geq\sqrt k\sens(M)=\sqrt k$, and by \cref{lem:gp}, $\frac k{m'}\sens_{m',b}(M)^2\leq km'\leq k^2$.
    A user with $m'$ participations in an interval of length $n$ changes its total by at most $\min\{m',\lceil n/b\rceil\}$, with equality if all of them change their inputs by $1$ in the same direction.
    Hence
    \begin{equation*}
        \frac k{m'}\sens_{m',b}\bigl(\ind_{[n]}^\top\bigr)^2=\frac k{m'}\min\bigl\{m',\lceil n/b\rceil\bigr\}^2=
        \begin{cases}
            km', & m'\leq\lceil n/b\rceil,\\
            k\lceil n/b\rceil^2/m', & m'>\lceil n/b\rceil,
        \end{cases}
    \end{equation*}
    whose maximum over $m'\in[k]$ is $k\bar m$.
\end{proof}
Group privacy corresponds to the coarse bound $\tau(M)\leq k$ of \cref{lem:tau}.
If each total $y_\ell$ is released on its own, it is the row $\ind_{[n_\ell]}^\top$ applied to $x_{I^\ell}$, and calibrating it per participation caps it at the $\bar m_\ell$ participations that fit into $I^\ell$.
For a counter, this cap is not enough, as group privacy within the block would only guarantee $\tau^2\leq k\bar m_\ell$.
The gain comes from counters whose squared sensitivity grows only linearly in the number of participations, such as BISR, for which $\tau=O(\sqrt k)$.
To bound $\tau$ for the counters, we use \cref{lem:op-norms}, which is linear in the number of participations, and combine it with the known errors of the square root and of BISR.
\begin{lemma}[Calibrated counters]\label{lem:tau-counters}
    Let $n\geq2$, let $(L,R)$ be the normalized truncation to horizon $n$ of the square root or of the BISR factorization, and let $\tau:=\tau(R)$ and $E:=\norm{L}_{2\to\infty}^2$.
    With absolute constants,
    \begin{enumerate}[label=(\alph*)]
        \item for the square root,
        \begin{equation*}
            \tau^2E=O\Bigl(k\Bigl(\log^2n+\frac nb\log n\Bigr)\Bigr);
        \end{equation*}
        \item for BISR with bandwidth $p=b(1+\lceil\ln b\rceil)$ and $n\geq p$,
        \begin{equation*}
            \tau^2=O(k)
            \qquad\text{and}\qquad
            \tau^2E=O\Bigl(k\Bigl(\log^2n+\frac nb\Bigr)\Bigr).
        \end{equation*}
    \end{enumerate}
\end{lemma}
\begin{proof}
    Let $R=C/\norm{C}_{1\to2}$.
    In both cases, $C$ is LTToep with non-negative, non-increasing coefficients, by \cref{lem:sqrt-coef}(a) and \cref{lem:bisr}(b).
    Since $\sens_{m',b}(C)$ does not grow beyond $m'=\lceil n/b\rceil$, the maximum in $\tau$ is attained at some $m'\leq\lceil n/b\rceil$, where \cref{lem:op-norms} applies, so
    \begin{equation*}
        \tau^2\leq k\Bigl(1+\frac{\norm{C}_{1\to1}^2}{b\norm{C}_{1\to2}^2}\Bigr).
    \end{equation*}

    \textbf{(a).}
    By \cref{lem:sqrt}, $\norm{C}_{1\to1}\leq3\sqrt n$, $\norm{C}_{1\to2}^2=S_n$, and $E=S_n^2$, where $S_n=\Theta(\log n)$ for $n\geq2$.
    Hence
    \begin{equation*}
        \tau^2E\leq k\Bigl(1+\frac{9n}{bS_n}\Bigr)S_n^2=k\Bigl(S_n^2+\frac{9n}bS_n\Bigr).
    \end{equation*}

    \textbf{(b).}
    If $b=1$, then $p=1$, so $C=I$ and $L=[\Mcount]_n$.
    A user with $m'$ participations changes at most $\min\{m',n\}$ inputs, each by at most $1$, so $\sens_{m',1}(C)^2=\min\{m',n\}$, and hence $\tau^2=k$.
    With $E=n$, this gives both claims.
    Let now $b\geq2$.
    The first $p$ coefficients of $C$ are those of the square root (\cref{lem:bisr}(a)), so $\norm{C}_{1\to2}^2\geq S_p\geq\frac{\ln p}\pi$ by \cref{lem:sqrt}(b), and $\norm{C}_{1\to1}\leq5\sqrt p$ by \cref{cor:bisr-norms}.
    With $p/b\leq2+\ln b$ and $\ln p\geq\ln b+\ln2$,
    \begin{equation*}
        \tau^2\leq k\Bigl(1+\frac{25\pi p}{b\ln p}\Bigr)=O(k).
    \end{equation*}
    By \cref{cor:bisr-norms}, with $L=\norm{C}_{1\to2}B$ for the left factor $B=[B^{(p)}]_n$ and with $\frac n{p-1}\leq\frac{2n}p$,
    \begin{equation*}
        E=\norm{C}_{1\to2}^2\norm{B}_{2\to\infty}^2\leq\Bigl(1+\frac{6+\ln p}\pi\Bigr)\Bigl(1+\frac{1+\ln p}\pi+\frac{2n}{\pi p}\Bigr)=O\Bigl(\log^2p+\frac nb\cdot\frac{b\ln p}p\Bigr).
    \end{equation*}
    Since $p\leq n$ and $\frac{b\ln p}p=\frac{\ln p}{1+\lceil\ln b\rceil}\leq2$, this is $O(\log^2n+\frac nb)$.
\end{proof}
At $n\leq kb$, with $m=\lceil n/b\rceil$, the calibrated root squared errors $\tau\sqrt E$ are thus $O(\sqrt k\log n+\sqrt{km\log n})$ for the square root and, if $n\geq p$, $O(\sqrt k\log n+\sqrt{km})$ for BISR.
At $n=kb$, the latter is the bounded optimum of \cref{thm:bisr-optimal}.

\paragraph{The construction.}
We are now ready to give our improved construction.
\Cref{lem:shares} needs blocks that each act on one interval.
The counters are such blocks, and so is every total $y_\ell$ of the naive aggregator (\cref{prop:naive}), the row $\ind_{[n_\ell]}^\top$ on $I^\ell$.
Other aggregators, such as the recursive one, mix the totals of several intervals in one coordinate, and their per-participation sensitivity would need a separate analysis.
Hence our return to the naive aggregator.
Let $b\in\N$, $p:=b(1+\lceil\ln b\rceil)$, and let $K_b:=\ell(kb)$ be the level of $kb$.
On the levels up to $kb$, we use BISR counters and a constant budget split, and on the later levels the square-root counters and the split of \cref{thm:naive}: let $(L_\ell,R_\ell)$ be the normalized truncation to horizon $n_\ell$ of the BISR factorization with bandwidth $p$ for $\ell\leq K_b$, and of the square root for $\ell>K_b$, and let
\begin{equation*}
    \lambda_\ell:=\frac12\quad\text{for }\ell\leq K_b,
    \qquad
    \lambda_\ell:=\frac1{2\sqrt\ell}\quad\text{for }\ell>K_b.
\end{equation*}
On the levels with $n_\ell\leq p$, the BISR counter is the square root (see after \cref{lem:bisr}), so the counters differ from the square root only on the intervals of length between $p\approx b\ln b$ and $kb$.
For $b=1$, we have $p=1$, and the BISR counters are input perturbation, $(L_\ell,R_\ell)=([\Mcount]_{n_\ell},I)$.
Since $p$ denotes the bandwidth, we write $q$ for positions within an interval in the remainder of this section.
The single-participation doubling factorization $\dbl\bigl[((L_\ell,R_\ell)^{1-\lambda_\ell})_\ell;\ (\Mcount,I)^\lambda\bigr]$ runs the counter of $I^\ell$ at the share $1-\lambda_\ell$ and the total $y_\ell$ at the share $\lambda_\ell$.
The \emph{calibrated doubling factorization} divides every share by the squared per-participation sensitivity of its block:
\begin{equation}\label{eq:calibrated}
    (L_{k,b},R_{k,b}):=\dbl\Bigl[\bigl((L_\ell,R_\ell)^{\alpha_\ell}\bigr)_{\ell\in\N};\ (\Mcount,I)^{\beta}\Bigr],
    \quad
    \alpha_\ell:=\frac{1-\lambda_\ell}{\tau(R_\ell)^2},
    \quad
    \beta_\ell:=\frac{\lambda_\ell}{\tau(\ind_{[n_\ell]}^\top)^2}=\frac{\lambda_\ell}{k\bar m_\ell},
\end{equation}
and $\Mkb$ denotes its factorization mechanism.
For $k=1$, all per-participation sensitivities are $1$, and \eqref{eq:calibrated} is the single-participation doubling factorization.
For every $k$, the group-privacy version is the same rescaling with both sensitivities replaced by $k$, so by \cref{lem:tau}, the shares of $\Mkb$ are at least those of group privacy.
Calibration thus only rescales the blocks of the standard doubling factorization, and no share drops below its value under group privacy.
Operationally (\cref{alg:calibrated}), on every interval $I^\ell$, $\Mkb$ runs the bounded mechanism of horizon $n_\ell$ with noise multiplier $\sigma/\sqrt{\alpha_\ell}$, and at the end of $I^\ell$, it releases $y_\ell$ with noise of variance $\sigma^2/\beta_\ell=\sigma^2k\bar m_\ell/\lambda_\ell$, where group privacy uses $\sigma^2k^2/\lambda_\ell$.

\begin{algorithm}[t]
\caption{Calibrated doubling factorization mechanism $\Mkb$}
\label{alg:calibrated}
\begin{algorithmic}[1]
\Require Stream $x_1,x_2,\dots$; noise multiplier $\sigma>0$; participation parameters $k,b\in\N$
\State $p\gets b(1+\lceil\ln b\rceil)$; $K_b\gets\ell(kb)$; $\hat S\gets0$ \Comment{$\hat S$: sum of the released totals}
\For{$\ell=1,2,\dots$}
    \If{$\ell\leq K_b$}
        \State $(L_\ell,R_\ell)\gets$ normalized truncation to horizon $n_\ell$ of BISR with bandwidth $p$; $\lambda_\ell\gets\frac12$
    \Else
        \State $(L_\ell,R_\ell)\gets$ normalized truncation to horizon $n_\ell$ of the square root; $\lambda_\ell\gets\frac1{2\sqrt\ell}$
    \EndIf
    \State $\bar m_\ell\gets\min\{k,\lceil n_\ell/b\rceil\}$; $\alpha_\ell\gets(1-\lambda_\ell)/\tau(R_\ell)^2$; $\beta_\ell\gets\lambda_\ell/(k\bar m_\ell)$ \Comment{$\tau$ by \cref{lem:toeplitz-sens}}
    \State draw $z^{(\ell)}\sim\mathcal N(0,\sigma^2I_{n_\ell})$ \Comment{can be sampled lazily}
    \State $s\gets0$ \Comment{exact partial sum over the current interval}
    \For{$q=1,\dots,n_\ell$}
        \State $t\gets T_{\ell-1}+q$; receive $x_t$; $s\gets s+x_t$
        \State output $\hat S+s+\bigl(L_\ell z^{(\ell)}\bigr)_q/\sqrt{\alpha_\ell}$
    \EndFor
    \State $\hat S\gets\hat S+s+\zeta_\ell$, where $\zeta_\ell\sim\mathcal N\bigl(0,\sigma^2/\beta_\ell\bigr)$
\EndFor
\end{algorithmic}
\end{algorithm}

\begin{theorem}[Accuracy]\label{thm:short-upper}
    $\Mkb$ is private with noise multiplier $\sigma$ under $(k,b)$-participation on unbounded streams, and the following hold.
    \begin{enumerate}[label=(\alph*)]
        \item (Short time horizons). For all $2\leq n\leq kb$, with $m=\lceil n/b\rceil$ and an absolute constant,
        \begin{equation*}
            \RMaxSE_n(L_{k,b},R_{k,b})=O\bigl(\sqrt k(\log n+\sqrt m)\bigr).
        \end{equation*}
        \item (Long time horizons). For all $n\geq n^\star$, where $n^\star$ depends only on $k$ and $b$, and with an absolute constant in the $O$-term,
        \begin{equation*}
            \RMaxSE_n(L_{k,b},R_{k,b})\leq k\Bigl(\frac{\ln n}{\pi}+O\bigl(\sqrt{\log n}\bigr)\Bigr).
        \end{equation*}
    \end{enumerate}
\end{theorem}
\begin{proof}
    \emph{Privacy.}
    By \cref{lem:doubling}(a) and~(d) and \cref{prop:naive}, $(L_{k,b},R_{k,b})$ is a causal factorization of $\Mcount$.
    By \cref{lem:doubling}(c) and \cref{prop:naive}, $R_{k,b}$ stacks, on disjoint sets of rows, the blocks $\sqrt{\alpha_\ell}R_\ell=\frac{\sqrt{1-\lambda_\ell}}{\tau(R_\ell)}R_\ell$ and $\sqrt{\beta_\ell}\ind_{[n_\ell]}^\top=\frac{\sqrt{\lambda_\ell}}{\tau(\ind_{[n_\ell]}^\top)}\ind_{[n_\ell]}^\top$, both acting on the inputs of $I^\ell$.
    Every step lies in a single interval $I^\ell$, whose two blocks have the shares $(1-\lambda_\ell)+\lambda_\ell=1$, so $\sens_{k,b}(R_{k,b})\leq1$ by \cref{lem:shares}, and privacy follows from \cref{lem:gauss}.

    \emph{Variance profile.}
    By \cref{lem:doubling}(b) and \cref{prop:naive}, for $t\in I^\ell$ at position $q$,
    \begin{equation}\label{eq:kb-profile}
        V_{L_{k,b}}(t)=\frac{\tau_\ell^2\,V_{L_\ell}(q)}{1-\lambda_\ell}+k\sum_{\ell'<\ell}\frac{\bar m_{\ell'}}{\lambda_{\ell'}},
        \qquad
        \tau_\ell:=\tau(R_\ell),
    \end{equation}
    and its first term is at most $\tau_\ell^2E_\ell/(1-\lambda_\ell)$, where $E_\ell:=\norm{L_\ell}_{2\to\infty}^2$ is the maximum variance of the counter.

    \textbf{(a).}
    Let $2\leq n\leq kb$, and let $t\leq n$ have level $\ell$.
    Then $\ell\leq\ell(n)\leq K_b$, so $\lambda_\ell=\frac12$, and the interval of $t$ has length $n_\ell\leq t\leq n$, so $\frac{n_\ell}b\leq\frac nb\leq m$.

    \emph{Counters.}
    If $n_\ell\geq\max\{2,p\}$, the counter is BISR, and \cref{lem:tau-counters}(b) gives
    \begin{equation*}
        \tau_\ell^2E_\ell=O\Bigl(k\Bigl(\log^2n_\ell+\frac{n_\ell}b\Bigr)\Bigr)=O\bigl(k(\log^2n+m)\bigr).
    \end{equation*}
    If $2\leq n_\ell<p$, the counter is the square root, and \cref{lem:tau-counters}(a) gives
    \begin{equation*}
        \tau_\ell^2E_\ell=O\Bigl(k\Bigl(\log^2n_\ell+\frac{n_\ell}b\log n_\ell\Bigr)\Bigr)=O\bigl(k\log^2n\bigr),
    \end{equation*}
    since $\frac{n_\ell}b\leq\frac nb<1$ if $n<b$, and $\frac{n_\ell}b<\frac pb\leq2+\ln b\leq2+\ln n$ otherwise.
    If $n_\ell=1$, then $R_\ell=(1)$, so $\tau_\ell^2=k$ and $E_\ell=1$.
    In all cases, as $\lambda_\ell=\frac12$, the first term of \eqref{eq:kb-profile} is at most $2\tau_\ell^2E_\ell=O\bigl(k(\log^2n+m)\bigr)$.

    \emph{Totals.}
    Since $\lambda_{\ell'}=\frac12$ for $\ell'\leq K_b$ and $\bar m_{\ell'}\leq\frac{n_{\ell'}}b+1$, the second term of \eqref{eq:kb-profile} is
    \begin{equation*}
        2k\sum_{\ell'<\ell}\bar m_{\ell'}\leq2k\sum_{\ell'<\ell(n)}\Bigl(\frac{n_{\ell'}}b+1\Bigr)\leq2k\Bigl(\frac nb+\log_2 n\Bigr)=O\bigl(k(m+\log n)\bigr).
    \end{equation*}

    Together, $V_{L_{k,b}}(t)=O\bigl(k(\log^2n+m)\bigr)$ for all $t\leq n$, and as $\sens_{k,b}(R_{k,b})\leq1$,
    \begin{equation*}
        \RMaxSE_n(L_{k,b},R_{k,b})\leq\sqrt{E_{L_{k,b}}(n)}=O\bigl(\sqrt k(\log n+\sqrt m)\bigr).
    \end{equation*}

    \textbf{(b).}
    The shares of $\Mkb$ are at least those of group privacy, so by \eqref{eq:kb-profile} and \cref{lem:tau}, $V_{L_{k,b}}\leq k^2V'$, where $V'$ is the variance profile of the single-participation doubling factorization
    \begin{equation*}
        \dbl\bigl[((L_\ell,R_\ell)^{1-\lambda_\ell})_\ell;\ (\Mcount,I)^\lambda\bigr].
    \end{equation*}
    Let $V_\infty$ and $E_\infty$ be the variance profile and the maximum variance of the doubling factorization of \cref{cor:sqrt}(a), with square-root counters, the naive aggregator, and the split $\lambda^\circ_\ell:=\frac1{2\sqrt\ell}$ on all levels.
    On the levels $\ell>K_b$, both factorizations have the square-root counter and the share $\lambda_\ell=\lambda^\circ_\ell$, and the earlier totals of $V'$ have the larger shares $\lambda_{\ell'}\geq\lambda^\circ_{\ell'}$, so $V'(t)\leq V_\infty(t)$ by \eqref{eq:profile} and \cref{prop:naive}.
    The finitely many steps of the levels $\ell\leq K_b$ do not matter for large $n$, since $E_\infty(n)\to\infty$, so
    \begin{equation*}
        E_{L_{k,b}}(n)\leq k^2E_\infty(n)\qquad\text{for all }n\geq n^\star,
    \end{equation*}
    and (b) follows, as the proof of \cref{cor:sqrt}(a) shows $\sqrt{E_\infty(n)}\leq\frac{\ln n}{\pi}+O(\sqrt{\log n})$ for $n\geq4$.
\end{proof}
If we drop both changes and use square-root counters and $\lambda_\ell=\frac1{2\sqrt\ell}$ on all levels, the calibrated factorization still satisfies~(b), since its shares are at least those of group privacy.
The computation of~(a), with \cref{lem:tau-counters}(a) and $n_\ell/b\leq m$ for the counters and $1/\lambda_{\ell'}\leq2\sqrt{\log_2 n+1}$ for the totals, then gives $\RMaxSE_n=O(\sqrt k\log n+\sqrt{km\log n})$ for $n\leq kb$.
The first term is still optimal, but the bound on the second term grows by a factor $\sqrt{\log n}$; BISR removes this factor from the counters, and the constant split removes it from the totals.

At short horizons, calibration per participation thus improves on group privacy by a factor of order $\sqrt k$ in the leading term.
It remains a factor of order $\sqrt{k/m}$ above the bounded mechanism designed for horizon $n$, because every participation is charged only its $1/k$-share: as $\tau(R_\ell)^2\geq k$, the counter of a short interval reserves budget for the participations of the user that fall outside it.
By \cref{thm:short}, this is unavoidable for an unbounded mechanism with the leading constant $\frac{k\ln n}{\pi}$.

\section{Lower Bounds}

In this section, we prove the lower bounds stated in
\cref{thm:general-lower-bound,lem:single_participation_lower_bound,cor:toeplitz-single}.
We first establish the optimal leading constant $k/\pi$
under $b$-min-separated participation with at most $k$
participations per user (\cref{sec:long-horizons}).
We then show that, at short horizons $n\leq kb$,
any infinite factorization attaining this constant
incurs RMSE of order at least $\sqrt{k/m}$ times
the optimal bounded RMSE, where $m=\lceil n/b\rceil$
(\cref{sec:short-horizons}).
We also show that infinite lower-triangular Toeplitz
factorizations with finite sensitivity cannot attain
$O(\log n)$ RMSE, even under single participation.

\subsection{Long Horizons}\label{sec:long-horizons}

A user who places all participations into one short block changes the block total by $k$.
The following bound shows that this forces a factor $k$ over single participation, even for bounded mechanisms.

\begin{proposition}[Lower bound at long horizons]
\label{prop:block}
Let $LR=[\Mcount]_n$ be a factorization and let
$m:=\lfloor n/(kb)\rfloor\geq 2$.
Under $b$-min-separated participation with at most $k$
participations per user, we have
\begin{equation}
    \RMSE_n(L,R)\geq
    \sqrt{1-\frac{kb}{n}}\,\frac{k\ln(m-1)}{\pi}.
\end{equation}
\end{proposition}
\begin{proof}
By rescaling, we may assume $\sens_{k,b}(R)=1$.
Fix an offset $q\in\{0,\dots,kb-1\}$ and let
$m_q:=\lfloor(n-q)/(kb)\rfloor\geq m-1$.
Consider the $m_q$ consecutive blocks of length $kb$
starting at $q+1$.
Let $L_q$ consist of the rows of $L$ at the block ends
$q+ikb$, and define $R_q$ by
\begin{equation*}
    (R_q)_{:,i}:=
    \sum_{j=0}^{k-1}R_{:,q+(i-1)kb+1+jb},
    \qquad i\in[m_q].
\end{equation*}
Each column of $R_q$ corresponds to $k$ admissible
participations within a single block, so
$\norm{R_q}_{1\to 2}\leq 1$.
Since each completed block contributes $k$ to the
prefix sum, we have
\begin{equation*}
    (L_q/k)R_q=[\Mcount]_{m_q}.
\end{equation*}
Hence, by \cref{lem:counting-lower},
\begin{equation*}
    \norm{L_q}_F^2
    \geq m_q k^2\left(\frac{\ln m_q}{\pi}\right)^2.
\end{equation*}
As $q$ varies, the sets of block ends partition
$\{kb,\dots,n\}$, so $\sum_q m_q=n-kb+1$.
Using $m_q\geq m-1$, we obtain
\begin{equation*}
    \RMSE_n(L,R)^2
    =\frac{1}{n}\norm{L}_F^2
    \geq\frac{1}{n}\sum_q\norm{L_q}_F^2
    \geq\frac{n-kb+1}{n}\,
    k^2\left(\frac{\ln(m-1)}{\pi}\right)^2.
    \qedhere
\end{equation*}
\end{proof}

\begin{corollary}[Long-horizon lower bound]
\label{cor:kb-lower}
Let $(L,R)$ be a factorization of $[\Mcount]_n$ or of
$\Mcount$ with row-finite $L$.
Under $b$-min-separated participation with at most $k$
participations per user, for every $n\geq 4kb$, we have
\begin{equation}
    \RMSE_n(L,R)
    \geq k\left(\frac{\ln n}{\pi}-O(\ln(2kb))\right).
\end{equation}
\end{corollary}

\begin{proof}
By restricting $(L,R)$ to the first $n$ rows of $L$
and the first $n$ columns of $R$, as described after
\cref{lem:counting-lower}, we obtain a finite
factorization of $[\Mcount]_n$ without increasing
the sensitivity.
Let $m:=\lfloor n/(kb)\rfloor\geq 4$, so that
$m-1\geq n/(kb)-2\geq n/(2kb)$.
By \cref{prop:block} and $\sqrt{1-v}\geq 1-v$
for $v\in[0,1]$, we obtain
\begin{equation}
\begin{aligned}
    \RMSE_n(L,R)
    &\geq \left(1-\frac{kb}{n}\right)
    \frac{k}{\pi}\bigl(\ln n-\ln(2kb)\bigr) \geq \frac{k}{\pi}
    \left(\ln n-\ln(2kb)-\frac{kb}{n}\ln n\right).
\end{aligned}
\end{equation}
Finally, since $\ln n/n$ is decreasing for $n\geq 3$,
we have
\begin{equation}
    \frac{kb}{n}\ln n\leq\frac14\ln(4kb)
    =O(\ln(2kb)),
\end{equation}
which proves the claim.
\end{proof}
Infinite LTToep factorizations do not even attain the order of this bound. 

\toeplitzsinglecorollary*
\begin{proof}
Let $(a_j)_{j\geq 0}$ and $(b_j)_{j\geq 0}$ denote
the diagonal coefficients of $R$ and $L$, respectively.
Since $LR=\Mcount$ and
$\sum_{j\geq 0}a_j^2=\sens_{1,1}(R)^2<\infty$,
\cref{lem:single_participation_lower_bound} implies
\begin{equation}
    \limsup_{n\to\infty}
    \frac{1}{(\log n)^2}\sum_{j=0}^n b_j^2
    =\infty.
\end{equation}
By the Toeplitz structure of $L$ and \cref{eq:rmse},
\begin{equation}
    \RMSE_{2n}(L,R)^2
    \geq \frac{\sens_{1,1}(R)^2}{2}
    \sum_{j=0}^n b_j^2.
\end{equation}
The claim follows since $\sens_{1,1}(R)>0$ and
$\log(2n)/\log n\to 1$.
\end{proof}

\subsection{Short Horizons}\label{sec:short-horizons}
By \cref{cor:kb-lower}, for fixed $k$ and $b$, every
matrix factorization mechanism has asymptotic RMSE at least
$(1-o(1))k\ln n/\pi$.
We now consider short horizons $n\leq kb$, at which at most
$m:=\lceil n/b\rceil\leq k$ participations per user are
possible within the first $n$ steps.
Let
\begin{equation}
    \mathrm{OPT}_n
    :=\inf\bigl\{\RMSE_n(L,R):LR=[\Mcount]_n\bigr\}
\end{equation}
denote the optimal RMSE among factorizations designed
for horizon $n$.
By \cref{thm:bisr-optimal}, we have
\begin{equation}
    \mathrm{OPT}_n=\Theta(\sqrt{m}\log n+m),
\end{equation}
and this rate is attained by the BISR factorization
of Kalinin et al.~\cite{kalinin2025back}.

We investigate how closely an infinite factorization
can match this bounded optimum while maintaining
a small asymptotic leading constant.
For an infinite factorization $LR=\Mcount$ with
row-finite $L$, we define
\begin{equation}
    c(L,R):=\liminf_{n\to\infty}
    \frac{\RMSE_n(L,R)}{k\ln n/\pi}.
\end{equation}
By \cref{cor:kb-lower}, we have $c(L,R)\geq 1$,
with equality corresponding to the optimal leading
constant.
For $S\subseteq\N$, we write $R_S:=R\diag(\ind_S)$
for the matrix obtained from $R$ by setting all columns
outside $S$ to zero.

The following two lemmas show how the asymptotic
constant constrains the sensitivity of every finite
prefix by requiring sufficient sensitivity to be
reserved for future participations.
\begin{lemma}[Splitting sensitivity]
\label{lem:split}
Let $S,S'\subseteq\N$ satisfy $|t-t'|\geq b$ for
all $t\in S$ and $t'\in S'$, and let $j,j'\in\N$.
Then, for every matrix $R$ with columns indexed by time,
\begin{equation}
    \sens_{j,b}(R_S)^2+\sens_{j',b}(R_{S'})^2
    \leq \sens_{j+j',b}(R)^2.
\end{equation}
\end{lemma}
\begin{proof}
Let $u$ and $u'$ be differences of neighboring streams
under $b$-min-separated participation with at most $j$
and $j'$ participations per user, supported in $S$
and $S'$, respectively.
By the separation between $S$ and $S'$, both $u+u'$
and $u-u'$ are admissible differences with at most
$j+j'$ participations.
Hence, by the parallelogram law,
\begin{equation}
    2\norm{Ru}_2^2+2\norm{Ru'}_2^2
    =\norm{R(u+u')}_2^2+\norm{R(u-u')}_2^2
    \leq 2\sens_{j+j',b}(R)^2.
\end{equation}
Taking the supremum over $u$ and $u'$ proves the claim.
\end{proof}

\begin{lemma}[Sensitivity of the tail]
\label{lem:tail}
Let $LR=\Mcount$ be an infinite factorization with
row-finite $L$, $\sens_{k,b}(R)=1$, and $c(L,R)\leq c<\infty$.
Then, for every integer $n_0\geq 0$ and $j\in[k]$,
\begin{equation}
    \sens_{j,b}\bigl(R_{(n_0,\infty)}\bigr)
    \geq \frac{j}{ck}.
\end{equation}
\end{lemma}
\begin{proof}
Let $s:=\sens_{j,b}(R_{(n_0,\infty)})$.
For any $n>n_0$, restrict $L$ to the rows and $R$ to
the columns indexed by $\{n_0+1,\ldots,n\}$.
Restricting further to the finitely many inner coordinates
used by these rows of $L$ yields a finite factorization
$\tilde L\tilde R=[\Mcount]_{n-n_0}$ satisfying
$\sens_{j,b}(\tilde R)\leq s$.
In particular, $s>0$.

Applying \cref{cor:kb-lower} to this factorization
under $b$-min-separated participation with at most
$j$ participations per user, for $n-n_0\geq 4jb$,
gives
\begin{equation}
    \frac{s}{\sqrt{n-n_0}}\|\tilde L\|_F
    \geq j\left(\frac{\ln(n-n_0)}{\pi}
    -O(\ln(2jb))\right).
\end{equation}
Since $\sens_{k,b}(R)=1$ and
$\|L_{:n}\|_F\geq\|\tilde L\|_F$, we obtain
\begin{equation}
    \RMSE_n(L,R)
    \geq \sqrt{\frac{n-n_0}{n}}\,
    \frac{j}{s}\left(\frac{\ln(n-n_0)}{\pi}
    -O(\ln(2jb))\right).
\end{equation}
Dividing by $k\ln n/\pi$ and taking the limit inferior
as $n\to\infty$ yields
\begin{equation}
    c\geq c(L,R)\geq\frac{j}{sk}.
\end{equation}
Rearranging proves the claim.
\end{proof}
\begin{theorem}[Short-horizon lower bounds]
\label{thm:short}
Let $LR=\Mcount$ be an infinite factorization with
row-finite $L$ and asymptotic constant $c(L,R)\leq c<\infty$.
Let $1\leq n\leq kb$ and $m:=\lceil n/b\rceil$.
Then the following hold.
\begin{enumerate}[label=(\alph*)]
    \item \emph{Prefix sensitivity.}
    \begin{equation}
        \sens_{m,b}(R_{[1,n]})^2
        \leq \eta_m\sens_{k,b}(R)^2,
        \qquad
        \eta_m:=1-\frac{(1-m/k)^2}{c^2}.
    \end{equation}

    \item \emph{Short-horizon error.}
    \begin{equation}
        \RMSE_n(L,R)\geq\frac{\mathrm{OPT}_n}{\sqrt{\eta_m}}.
    \end{equation}
    More explicitly,
    \begin{equation}
        \RMSE_n(L,R)\geq\frac{1}{\sqrt{\eta_m}}
        \max\left\{
            \sqrt{\max\{1,n/b\}}\frac{\ln n}{\pi},
            \frac{n}{\sqrt{3}\,b}
        \right\}.
    \end{equation}

    \item \emph{Optimal leading constant.}
    If $c=1$, then $\eta_m=m(2k-m)/k^2$, and for
    $3\leq n\leq kb$,
    \begin{equation}
        \RMSE_n(L,R)
        \geq\frac{\sqrt{k}}{4\pi}
        \left(\ln n+\sqrt{m}\right).
    \end{equation}
\end{enumerate}
\end{theorem}

\begin{proof}
All claims are invariant under rescaling, so we may
assume $\sens_{k,b}(R)=1$.

\textbf{(a).}
For $m=k$, the claim follows immediately from
$\sens_{k,b}(R_{[1,n]})\leq\sens_{k,b}(R)$.
Otherwise, applying \cref{lem:split} with
$S=[1,n]$, $S'=[n+b,\infty)$, $j=m$, and $j'=k-m$,
and using \cref{lem:tail}, gives
\begin{equation}
\begin{aligned}
    \sens_{m,b}(R_{[1,n]})^2
    &\leq 1-\sens_{k-m,b}(R_{[n+b,\infty)})^2\\
    &\leq 1-\left(\frac{k-m}{ck}\right)^2
    =\eta_m.
\end{aligned}
\end{equation}

\textbf{(b).}
Let $s:=\sens_{m,b}(R_{[1,n]})\leq\sqrt{\eta_m}$.
Restricting $L$ to its first $n$ rows and $R$ to its
first $n$ columns, and retaining only the inner
coordinates on which these rows of $L$ are nonzero,
yields a finite factorization
$\tilde L\tilde R=[\Mcount]_n$ with
$\|\tilde L\|_F=\|L_{:n}\|_F$.
Since at most $m$ participations fit into the first
$n$ steps, we have
$\sens_{k,b}(\tilde R)=\sens_{m,b}(\tilde R)\leq s$.
Consequently,
\begin{equation}
    \mathrm{OPT}_n
    \leq\RMSE_n(\tilde L,\tilde R)
    \leq s\,\RMSE_n(L,R)
    \leq\sqrt{\eta_m}\,\RMSE_n(L,R).
\end{equation}

For the explicit bound, \cref{lem:sign-avg} gives
$\|\tilde R\|_F^2\leq\min\{b,n\}s^2$.
By \cref{lem:counting-lower} and H\"older's inequality,
\begin{equation}
    \frac{n\ln n}{\pi}
    \leq\|[\Mcount]_n\|_*
    \leq\|\tilde L\|_F\|\tilde R\|_F
    \leq\|L_{:n}\|_F\sqrt{\min\{b,n\}}\,s.
\end{equation}
Since $\RMSE_n(L,R)=\|L_{:n}\|_F/\sqrt n$, we obtain
\begin{equation}
    \RMSE_n(L,R)
    \geq\frac{1}{s}\sqrt{\max\{1,n/b\}}
    \frac{\ln n}{\pi}.
\end{equation}
For the second term, consider the admissible difference
$u:=\ind_{\mathcal P}$, where
$\mathcal P:=\{1,1+b,1+2b,\ldots\}\cap[1,n]$.
Since
$([\Mcount]_nu)_t=\lfloor(t-1)/b\rfloor+1\geq t/b$,
we have
\begin{equation}
    \frac{n^3}{3b^2}
    \leq\|[\Mcount]_nu\|_2^2
    =\|\tilde L\tilde Ru\|_2^2
    \leq\|L_{:n}\|_F^2s^2.
\end{equation}
Rearranging gives
\begin{equation}
    \RMSE_n(L,R)\geq\frac{1}{s}\frac{n}{\sqrt{3}\,b}.
\end{equation}
Combining the two bounds and using $s\leq\sqrt{\eta_m}$
proves the claim.

\textbf{(c).}
For $c=1$, we have
\begin{equation}
    \eta_m=\frac{m(2k-m)}{k^2}\leq\frac{2m}{k},
    \qquad
    \frac{1}{\sqrt{\eta_m}}\geq\sqrt{\frac{k}{2m}}.
\end{equation}
Since $\max\{1,n/b\}\geq m/2$ and, for $m\geq 2$,
$n/b>m-1\geq m/2$, part~(b) gives
\begin{equation}
    \RMSE_n(L,R)\geq
    \max\left\{
        \frac{\sqrt{k}\ln n}{2\pi},
        \frac{\sqrt{km}}{2\sqrt{6}}
    \right\}.
\end{equation}
Bounding the maximum by the arithmetic mean of
its two arguments and using $\sqrt{6}\leq\pi$ yields
\begin{equation}
    \RMSE_n(L,R)\geq
    \frac{\sqrt{k}}{4\pi}\left(\ln n+\sqrt{m}\right).
\end{equation}
For $m=1$, the first bound alone suffices, since
$\sqrt{m}=1\leq\ln n$ for $n\geq 3$.
\end{proof}
As $c\to\infty$, the factor $1/\sqrt{\eta_m}$ in
\cref{thm:short}(b) tends to one, and the lower bound
reduces to that of the bounded setting.
In contrast, for $c=1$, the factor
$1/\sqrt{\eta_m}=k/\sqrt{m(2k-m)}$ lies between
$\sqrt{k/(2m)}$ and $\sqrt{k/m}$.
Thus, an infinite factorization attaining the optimal
leading constant incurs at least a factor $\sqrt{k/(2m)}$
more RMSE than the optimal bounded factorization for
horizon $n$, for every $n\leq kb$.
This cost arises because the factorization must reserve
at least a $(1-m/k)^2$ fraction of its squared sensitivity
budget for the remaining $k-m$ possible participations
of a user.

\generallowerboundtheorem*
\begin{proof}
The first claim follows from \cref{cor:kb-lower}.
Under the assumption of the second claim, the asymptotic
constant $c(L,R)$ defined above equals one.
The result then follows from \cref{thm:short}(c).
\end{proof}

\singleparticipationlowerboundlemma*
\begin{proof}
    Let us assume for the sake of contradiction that there exists a constant $C\ge 1$ such that 
    \begin{align}\label{eq:defC}
         \sum_{j=0}^n b_j^2 \le C (\ln n)^2
    \end{align}
    for all $n \ge 2$. 
    We let $e(\alpha) = e^{2 \pi i \alpha}$ for $\alpha \in (0,1)$, and let $r, t \in (0,1)$. By Cauchy's inequality, we have 
    \begin{equation}\label{eq:cs_bound}
        \int_{0}^t \frac{1}{|1-re(\alpha)|} \mathrm{d} \alpha  \le 
        \left( 
        \int_0^t
        |a(re(\alpha))|^2 \mathrm{d} \alpha 
        \right)^{1/2} 
         \left( 
          \int_0^t 
          |b(re(\alpha))|^2 \mathrm{d} \alpha 
        \right)^{1/2}.
    \end{equation}

    \medskip

    We start by bounding the contribution from the $a$-integral from above. To this end, we observe that 
    \begin{align}\label{eq:bound_int_a}
        \sup_{r \in (0,1)} \left( 
        \int_0^t
        |a(re(\alpha))|^2 \mathrm{d} \alpha 
        \right)^{1/2}  \to 0 
        \quad \text{ as } \quad  t \to 0.
    \end{align}
    Indeed, for any fixed $\varepsilon >0$, there exists $N$ such that $\sum_{n \ge N} a_n^2 < \varepsilon^2/4$. Moreover, the polynomial $\sum_{n < N} a_nx^n$ is bounded by some  constant $A_N > 0$ on the closed unit disc. Choosing $t < \varepsilon^2/(2 A_N)^2$ yields by Minkowski's inequality that 
    \begin{align*}
    \bigg( 
         \int_0^t 
        |a(r & e(\alpha))|^2 \mathrm{d} \alpha 
        \bigg)^{1/2} \\ 
        &\le \bigg( 
        \int_0^t
        \Big|\sum_{n < N} a_n r^n e(\alpha  n)\Big|^2 \mathrm{d} \alpha 
        \bigg)^{1/2} + \bigg( 
        \int_0^t
        \Big|\sum_{n \ge N} a_n r^n e(\alpha  n)\Big|^2 \mathrm{d} \alpha 
        \bigg)^{1/2} \\
         &\le \bigg( 
        \int_0^t
        \Big|\sum_{n < N} a_n r^n e(\alpha n)\Big|^2 \mathrm{d} \alpha 
        \bigg)^{1/2} + \bigg( 
        \int_0^1 
        \Big|\sum_{n \ge N} a_n r^n e(\alpha  n)\Big|^2 \mathrm{d} \alpha 
        \bigg)^{1/2} \\
        &\le t^{1/2} A_N + \bigg(\sum_{n \ge N} a_n^2\bigg)^{1/2} \\
        &\le \varepsilon;
    \end{align*}
    in the third line, we used Parseval's identity. This completes the proof of our claim in \eqref{eq:bound_int_a}.
    Hence, we may fix $t_0 \in (0,1)$ such that 
    \begin{align}\label{eq:final_bound_a}
    \bigg( 
         \int_0^{t_0} 
        |a(re(\alpha))|^2 \mathrm{d} \alpha 
        \bigg)^{1/2} \le \frac{1}{32C^{1/2}(1+2b_0^2+b_1^2)^{1/2}}, 
    \end{align}
    with $C$ as given in \eqref{eq:defC},
    for all $r \in (0,1)$. 

    \medskip
    Next, we bound the contribution from the $b$-integral from above. As the integrand is non-negative of all of $(0,1)$, we may extend the integral and then apply Parseval's identity, leading to 
    \begin{align}\label{eq:parseval_b}
        \int_0^{t_0} 
          |b(re(\alpha))|^2 \mathrm{d} \alpha \le \int_0^1 
          |b(re(\alpha))|^2 \mathrm{d} \alpha  = \sum_{n \ge 0} b_n^2 r^{2n};
    \end{align}
    note that the final sum converges absolutely as $|r|<1$ and, a fortiori, $b_n^2 \le C (\ln n)^2$ by \eqref{eq:defC}. 
    Applying partial summation yields 
    \begin{align*}
        \sum_{n \ge 0} b_n^2 r^{2n} 
        = b_0^2 + \sum_{n \ge 1} \left( 
        \sum_{k=0}^{n}b_k^2  -  \sum_{k=0}^{n-1}b_k^2 
        \right) r^{2n} 
        &=  \sum_{n \ge 0} \sum_{k=0}^n b_k^2 (r^{2n}-r^{2(n+1)}) \\
        &= (1 - r^2) \sum_{n \ge 0} \sum_{k=0}^n b_k^2 r^{2n} .
    \end{align*}
    By \eqref{eq:defC} and the standard sum-integral bound, this is  
    \begin{align*}
        (1 - r^2) \sum_{n \ge 0} \sum_{k=0}^n b_k^2 r^{2n}
        &\le 
     (1 - r^2)\bigg(  
        2 b_0^2 + b_1^2 + C \sum_{n \ge 2} (\ln n)^2 r^{2n}
        \bigg) \\
        &\le 
     (1 - r^2)\bigg(  
        B + C \int_0^\infty (\ln x)^2 e^{2\ln(r)(x-1)} \mathrm{d}x
        \bigg),
    \end{align*}
    where we set $B = 2 b_0^2 + b_1^2$.
    By standard identities for the Gamma function $\Gamma$ and its first and second derivates, we have  
    \begin{align*}
        \int_0^\infty (\ln x)^2 e^{2\ln(r)(x-1)} \mathrm{d}x 
        &= \frac{-1}{2r^2\ln r} 
        \int_0^\infty (\ln x - \ln(-2\ln r))^2 e^{-x} \mathrm{d}x \\
        &= \frac{
        -\Gamma''(1) + 2\ln(-2 \ln r) \Gamma'(1) - \ln(-2 \ln r)^2 \Gamma(1) 
        }{2r^2\ln (r)}
        \\
        &= 
        \frac{
    \left(\ln(2\ln (1/r))+\gamma\right)^2+\frac{\pi^2}{6}
    }{2r^2\ln(1/r)},
    \end{align*}
    where $\gamma$ denotes the Euler--Mascheroni constant. For $r \in (3/4, 1)$, we may further bound 
    
    \begin{equation*}
        \left(\ln(2\ln (1/r))+\gamma\right)^2+\frac{\pi^2}{6} \le (\ln(1-r))^2 \quad \text{and} \quad 2r^2\ln(1/r) \ge 1 -r,
    \end{equation*}
    so that
    \begin{align*}
        \frac{
    \left(\ln(2\ln (1/r))+\gamma\right)^2+\frac{\pi^2}{6}
    }{2r^2\ln(1/r)} \le \frac{(\ln(1-r))^2}{1-r}.
    \end{align*}
    In conclusion, we have that 
    \begin{align}\label{eq:bound_b_contribution}
    \left( 
          \int_0^{t_0} 
          |b(re(\alpha))|^2 \mathrm{d} \alpha 
        \right)^{1/2}  
        &\le (1-r^2)^{1/2} \bigg(  
        B + C\frac{(\ln(1-r))^2}{1-r}
        \bigg)^{1/2} \\
        & \le  
        B^{1/2} + 2C^{1/2}|\ln(1-r)|
        \label{eq:final_bound_b}
    \end{align}
    for $r \in (3/4,1)$.

    \medskip

    Finally, we give a lower bound for the left hand side of \eqref{eq:cs_bound}. We have that 
    \begin{align*}
        |1 - re(\alpha)|^2 = (1-r)^2 + 4 r \sin^2 (\pi \alpha) \le (1-r)^2 + 4 r (\pi \alpha)^2, 
    \end{align*}
    and therefore 
    \begin{align*}
        \int_{0}^{t_0} \frac{1}{|1-re(\alpha)|} \mathrm{d} \alpha 
        &\ge  
        \int_{0}^{t_0} \frac{1}{ ((1-r)^2 + 4 r (\pi \alpha)^2)^{1/2}} \mathrm{d} \alpha \\
        &= \frac{1}{2 \pi \sqrt{r}} 
        \ln 
        \left( 
        \frac{2\pi \sqrt{r}t_0 +\sqrt{(1-r)^2+4\pi^2rt_0^2}}{|1-r|}
        \right) \\
        &\ge 
        \frac{1}{2 \pi} 
        \ln 
        \left( 
        \frac{2\pi \sqrt{r}t_0}{|1-r|}
        \right) \\
        &= \frac{1}{2\pi} |\ln(|1-r|)| + \frac{1}{2\pi} \ln(2 \pi \sqrt{r}t_0).
    \end{align*}
    As the second term stays bounded as $r$ approaches 1 from below, while the first term diverges to infinity, we have
     for  $r \in (1-\delta, 1)$, where $\delta \in (0,1/4)$ is chosen sufficiently small (depending on $t_0$),
     that
     \begin{align}\label{eq:lowerbound}
          \int_{0}^{t_0} \frac{1}{|1-re(\alpha)|} \mathrm{d} \alpha \ge 
          \frac{1}{8} |\ln(1-r)|
     \end{align}

    \medskip 

    Combining \eqref{eq:final_bound_a}, \eqref{eq:final_bound_b} and \eqref{eq:lowerbound} gives for $r\in (1-\delta,1)$ that 
    \begin{align*}
         \frac{1}{8} |\ln(1-r)|  \le 
        \frac{1}{16} + \frac{1}{16}|\ln(1-r)|,
    \end{align*}
    i.e. 
    \begin{align*}
         \frac{1}{16}|\ln(1-r)|  \le 
        \frac{1}{16}.
    \end{align*}
    This is a contradiction, as
    \[
   \frac{1}{16}|\ln(1-r)|  >
        \frac{1}{16}
    \]
    for all $r \in (3/4,1)$.     
\end{proof}

\section{Experimental Details}\label{sec:eval-details}

In this section, we describe the mechanisms evaluated in \Cref{sec:eval} in greater detail.

The Toeplitz $\gamma=-1/2$ factorization uses $\delta \approx -0.606$, the most extreme value for which we can prove that $J=2$. We calibrate noise to the upper bound on sensitivity given by \eqref{eq:toeplitz-sens-ub}.

The Toeplitz $\gamma = -3/2$ factorization numerically optimizes $\delta$ within the range for which we can prove that $J=0$. Since the true input size is unknown, we optimize RMSE at time $2^{20}$ as a heuristic proxy for performance on large inputs. The obtained value of $\delta$ ranges from roughly 1.22 (for $k=64, b=100$) to 2.04 (for $k=4, b=1$).

For both Toeplitz factorizations, we compute $\lVert f \rVert_2$ using the publicly available implementation of \citet{jacobsen2026private}, and evaluate the $k-1$ integrals from \eqref{eq:numerical-correction} using SciPy's cosine-weighted quadrature. 

The Doubling trick (Chan et al.) factorization uses input perturbation as an aggregator with square root factorization counters, along with a fixed privacy split of $\lambda_\ell = 1/2$.
It uses group privacy (noise scaled up by $k$ compared to single participation).

The Doubling trick (calibrated) factorization uses input perturbation as an aggregator. For intervals with size below $kb$, it uses the BISR factorization as a counter with a fixed privacy budget split of $\lambda_\ell = 1/2$. For larger intervals, it uses the square root factorization with $\lambda_\ell = 1/(2\sqrt{\ell})$.
See \Cref{alg:calibrated}.

The Doubling trick (recursive) factorization uses the doubling trick twice with square-root factorization counters (see \Cref{thm:rec}).
The aggregator corresponds to the doubling trick with input perturbation and optimized budget split (\Cref{thm:naive}), together
with a privacy budget split of $\lambda_\ell = \log_2(\ell+1)/(2\ell)$.
It uses group privacy (noise scaled up by $k$ compared to single participation).

To compute the bounded BISR baseline at each time $t$, we numerically optimize the bandwidth parameter $p$ over an exponential grid of candidate values $1, 2, 4, \ldots, t$ and report the obtained RMSE. In particular, this means that the black line in \autoref{fig:rmse-comparison} does not correspond to the RMSE growth of any single bounded mechanism; rather, it gives the pointwise minimum RMSE of the set of BISR factorizations with the given bandwidths and input sizes. We remark that this set includes the square-root factorization of ~\citep{fichtenberger2022constant,henzinger2023almost} as a special case when the bandwith parameter equals the input size.

\end{document}